\documentclass{aa}

\usepackage{tikz}
\usetikzlibrary{arrows.meta,positioning}

\PassOptionsToPackage{dvipsnames}{xcolor}

\usepackage{hyperref}
\usepackage{stfloats}   
\hypersetup{colorlinks, citecolor=blue, linkcolor=blue, urlcolor=blue, filecolor=blue}
\usepackage{txfonts}
\usepackage{xcolor}
\usepackage{graphicx}
\usepackage{array}      
\usepackage{float}

\newcommand{\kms}{\mbox{km\,s$^{-1}$}}
\newcommand{\kmskpc}{\mbox{km\,s$^{-1}$\,kpc$^{-1}$}}
\newcommand{\Omb}{\ensuremath{\Omega_{\rm b}}}
\newcommand{\Rcr}{\ensuremath{R_{\rm cr}}}
\newcommand{\Rbar}{\ensuremath{R_{\rm bar}}}
\newcommand{\Ro}{\ensuremath{R_0}}
\newcommand{\Usun}{\ensuremath{U_\odot}}
\newcommand{\Wsun}{\ensuremath{W_\odot}}
\newcommand{\Vtot}{\ensuremath{V_{\rm tot}}}
\newcommand{\plx}{\ensuremath{\varpi}}
\newcommand{\restot}{\ensuremath{\mathrm{res}_{\rm total}}}

\providecommand{\aap}{A\&A}

\providecommand{\apjl}{ApJ}

\providecommand{\res}[3]{\ifcsname sos@#1@#2@#3\endcsname\csname sos@#1@#2@#3\endcsname\else\textbf{\textcolor{red}{[?#1:#2:#3]}}\fi}
\providecommand{\resdash}{\ifmmode\mbox{--}\else--\fi}\providecommand{\resto}{\ifmmode\mbox{ to }\else\ to\ \fi}
\expandafter\def\csname sos@all@tau@val\endcsname{0.225}
\expandafter\def\csname sos@all@good@val\endcsname{0.5}
\expandafter\def\csname sos@all@near@mult\endcsname{2}
\expandafter\def\csname sos@all@near@val\endcsname{0.45}
\expandafter\def\csname sos@slow@model@res\endcsname{15.087}
\expandafter\def\csname sos@slow@model@nbest\endcsname{71}
\expandafter\def\csname sos@slow@model@n\endcsname{987}
\expandafter\def\csname sos@slow@model@neff\endcsname{88}
\expandafter\def\csname sos@slow@model@run\endcsname{dr4c\_slow}
\expandafter\def\csname sos@slow@model@ntau\endcsname{19}
\expandafter\def\csname sos@slow@model@nhalf\endcsname{86}
\expandafter\def\csname sos@fast@model@res\endcsname{14.951}
\expandafter\def\csname sos@fast@model@nbest\endcsname{42}
\expandafter\def\csname sos@fast@model@n\endcsname{826}
\expandafter\def\csname sos@fast@model@neff\endcsname{56}
\expandafter\def\csname sos@fast@model@run\endcsname{dr4c\_fast}
\expandafter\def\csname sos@fast@model@ntau\endcsname{9}
\expandafter\def\csname sos@fast@model@nhalf\endcsname{51}
\expandafter\def\csname sos@slow@omega@best\endcsname{35.4}
\expandafter\def\csname sos@slow@omega@bestmodel\endcsname{36.2}
\expandafter\def\csname sos@slow@omega@lo\endcsname{33.0}
\expandafter\def\csname sos@slow@omega@hi\endcsname{37.2}
\expandafter\def\csname sos@slow@omega@range\endcsname{33.0\resdash 37.2}
\expandafter\def\csname sos@slow@omega@goodmin\endcsname{31.5}
\expandafter\def\csname sos@slow@omega@goodmax\endcsname{40.9}
\expandafter\def\csname sos@slow@omega@priorlo\endcsname{26.0}
\expandafter\def\csname sos@slow@omega@priorhi\endcsname{56.0}
\expandafter\def\csname sos@slow@omega@sigP17\endcsname{1.0}
\expandafter\def\csname sos@slow@omega@dirP17\endcsname{below}
\expandafter\def\csname sos@slow@omega@sigS19\endcsname{1.9}
\expandafter\def\csname sos@slow@omega@dirS19\endcsname{below}
\expandafter\def\csname sos@slow@omega@sigB19\endcsname{1.9}
\expandafter\def\csname sos@slow@omega@dirB19\endcsname{below}
\expandafter\def\csname sos@slow@omega@sigCG22\endcsname{1.2}
\expandafter\def\csname sos@slow@omega@dirCG22\endcsname{above}
\expandafter\def\csname sos@slow@omega@sigZ24\endcsname{0.5}
\expandafter\def\csname sos@slow@omega@dirZ24\endcsname{above}
\expandafter\def\csname sos@slow@omega@sigBG16\endcsname{0.8}
\expandafter\def\csname sos@slow@omega@dirBG16\endcsname{below}
\expandafter\def\csname sos@fast@omega@best\endcsname{48.2}
\expandafter\def\csname sos@fast@omega@bestmodel\endcsname{49.7}
\expandafter\def\csname sos@fast@omega@lo\endcsname{46.7}
\expandafter\def\csname sos@fast@omega@hi\endcsname{50.5}
\expandafter\def\csname sos@fast@omega@range\endcsname{46.7\resdash 50.5}
\expandafter\def\csname sos@fast@omega@goodmin\endcsname{45.4}
\expandafter\def\csname sos@fast@omega@goodmax\endcsname{51.5}
\expandafter\def\csname sos@fast@omega@priorlo\endcsname{26.0}
\expandafter\def\csname sos@fast@omega@priorhi\endcsname{56.0}
\expandafter\def\csname sos@fast@omega@sigP17\endcsname{2.6}
\expandafter\def\csname sos@fast@omega@dirP17\endcsname{above}
\expandafter\def\csname sos@fast@omega@sigS19\endcsname{2.4}
\expandafter\def\csname sos@fast@omega@dirS19\endcsname{above}
\expandafter\def\csname sos@fast@omega@sigB19\endcsname{2.4}
\expandafter\def\csname sos@fast@omega@dirB19\endcsname{above}
\expandafter\def\csname sos@fast@omega@sigCG22\endcsname{8.3}
\expandafter\def\csname sos@fast@omega@dirCG22\endcsname{above}
\expandafter\def\csname sos@fast@omega@sigZ24\endcsname{5.9}
\expandafter\def\csname sos@fast@omega@dirZ24\endcsname{above}
\expandafter\def\csname sos@fast@omega@sigBG16\endcsname{0.6}
\expandafter\def\csname sos@fast@omega@dirBG16\endcsname{above}
\expandafter\def\csname sos@both@omega@range\endcsname{33.0\resdash 50.5}
\expandafter\def\csname sos@both@omega@bestrange\endcsname{35.4\resdash 48.2}
\expandafter\def\csname sos@both@omega@sigP17\endcsname{1.0\resdash 2.6}
\expandafter\def\csname sos@both@omega@dirP17\endcsname{on both sides of}
\expandafter\def\csname sos@both@omega@sigS19\endcsname{1.9\resdash 2.4}
\expandafter\def\csname sos@both@omega@dirS19\endcsname{on both sides of}
\expandafter\def\csname sos@both@omega@sigB19\endcsname{1.9\resdash 2.4}
\expandafter\def\csname sos@both@omega@dirB19\endcsname{on both sides of}
\expandafter\def\csname sos@both@omega@sigCG22\endcsname{1.2\resdash 8.3}
\expandafter\def\csname sos@both@omega@dirCG22\endcsname{above}
\expandafter\def\csname sos@both@omega@sigZ24\endcsname{0.5\resdash 5.9}
\expandafter\def\csname sos@both@omega@dirZ24\endcsname{above}
\expandafter\def\csname sos@both@omega@sigBG16\endcsname{0.6\resdash 0.8}
\expandafter\def\csname sos@both@omega@dirBG16\endcsname{on both sides of}
\expandafter\def\csname sos@slow@phib@best\endcsname{23.8}
\expandafter\def\csname sos@slow@phib@bestmodel\endcsname{22.7}
\expandafter\def\csname sos@slow@phib@lo\endcsname{22.4}
\expandafter\def\csname sos@slow@phib@hi\endcsname{25.2}
\expandafter\def\csname sos@slow@phib@range\endcsname{22.4\resdash 25.2}
\expandafter\def\csname sos@slow@phib@goodmin\endcsname{21.6}
\expandafter\def\csname sos@slow@phib@goodmax\endcsname{26.1}
\expandafter\def\csname sos@slow@phib@priorlo\endcsname{20.0}
\expandafter\def\csname sos@slow@phib@priorhi\endcsname{35.0}
\expandafter\def\csname sos@slow@phib@sigW15\endcsname{2.7}
\expandafter\def\csname sos@slow@phib@dirW15\endcsname{below}
\expandafter\def\csname sos@slow@phib@sigBG16\endcsname{1.6}
\expandafter\def\csname sos@slow@phib@dirBG16\endcsname{below}
\expandafter\def\csname sos@fast@phib@best\endcsname{28.6}
\expandafter\def\csname sos@fast@phib@bestmodel\endcsname{30.5}
\expandafter\def\csname sos@fast@phib@lo\endcsname{26.5}
\expandafter\def\csname sos@fast@phib@hi\endcsname{30.3}
\expandafter\def\csname sos@fast@phib@range\endcsname{26.5\resdash 30.3}
\expandafter\def\csname sos@fast@phib@goodmin\endcsname{25.4}
\expandafter\def\csname sos@fast@phib@goodmax\endcsname{31.4}
\expandafter\def\csname sos@fast@phib@priorlo\endcsname{20.0}
\expandafter\def\csname sos@fast@phib@priorhi\endcsname{35.0}
\expandafter\def\csname sos@fast@phib@sigW15\endcsname{0.8}
\expandafter\def\csname sos@fast@phib@dirW15\endcsname{below}
\expandafter\def\csname sos@fast@phib@sigBG16\endcsname{0.8}
\expandafter\def\csname sos@fast@phib@dirBG16\endcsname{above}
\expandafter\def\csname sos@both@phib@range\endcsname{22.4\resdash 30.3}
\expandafter\def\csname sos@both@phib@bestrange\endcsname{23.8\resdash 28.6}
\expandafter\def\csname sos@both@phib@sigW15\endcsname{0.8\resdash 2.7}
\expandafter\def\csname sos@both@phib@dirW15\endcsname{below}
\expandafter\def\csname sos@both@phib@sigBG16\endcsname{0.8\resdash 1.6}
\expandafter\def\csname sos@both@phib@dirBG16\endcsname{on both sides of}
\expandafter\def\csname sos@slow@Rbar@best\endcsname{4.60}
\expandafter\def\csname sos@slow@Rbar@bestmodel\endcsname{4.54}
\expandafter\def\csname sos@slow@Rbar@lo\endcsname{4.23}
\expandafter\def\csname sos@slow@Rbar@hi\endcsname{4.97}
\expandafter\def\csname sos@slow@Rbar@range\endcsname{4.23\resdash 4.97}
\expandafter\def\csname sos@slow@Rbar@goodmin\endcsname{4.15}
\expandafter\def\csname sos@slow@Rbar@goodmax\endcsname{5.19}
\expandafter\def\csname sos@slow@Rbar@priorlo\endcsname{2.50}
\expandafter\def\csname sos@slow@Rbar@priorhi\endcsname{6.00}
\expandafter\def\csname sos@slow@Rbar@sigW15\endcsname{2.0}
\expandafter\def\csname sos@slow@Rbar@dirW15\endcsname{below}
\expandafter\def\csname sos@fast@Rbar@best\endcsname{3.90}
\expandafter\def\csname sos@fast@Rbar@bestmodel\endcsname{3.97}
\expandafter\def\csname sos@fast@Rbar@lo\endcsname{3.50}
\expandafter\def\csname sos@fast@Rbar@hi\endcsname{4.37}
\expandafter\def\csname sos@fast@Rbar@range\endcsname{3.50\resdash 4.37}
\expandafter\def\csname sos@fast@Rbar@goodmin\endcsname{3.20}
\expandafter\def\csname sos@fast@Rbar@goodmax\endcsname{4.69}
\expandafter\def\csname sos@fast@Rbar@priorlo\endcsname{2.50}
\expandafter\def\csname sos@fast@Rbar@priorhi\endcsname{6.00}
\expandafter\def\csname sos@fast@Rbar@sigW15\endcsname{5.5}
\expandafter\def\csname sos@fast@Rbar@dirW15\endcsname{below}
\expandafter\def\csname sos@both@Rbar@range\endcsname{3.50\resdash 4.97}
\expandafter\def\csname sos@both@Rbar@bestrange\endcsname{3.90\resdash 4.60}
\expandafter\def\csname sos@both@Rbar@sigW15\endcsname{2.0\resdash 5.5}
\expandafter\def\csname sos@both@Rbar@dirW15\endcsname{below}
\expandafter\def\csname sos@slow@fLB@best\endcsname{0.100}
\expandafter\def\csname sos@slow@fLB@bestmodel\endcsname{0.072}
\expandafter\def\csname sos@slow@fLB@lo\endcsname{0.054}
\expandafter\def\csname sos@slow@fLB@hi\endcsname{0.142}
\expandafter\def\csname sos@slow@fLB@range\endcsname{0.054\resdash 0.142}
\expandafter\def\csname sos@slow@fLB@goodmin\endcsname{0.047}
\expandafter\def\csname sos@slow@fLB@goodmax\endcsname{0.279}
\expandafter\def\csname sos@slow@fLB@priorlo\endcsname{0.003}
\expandafter\def\csname sos@slow@fLB@priorhi\endcsname{1.000}
\expandafter\def\csname sos@fast@fLB@best\endcsname{0.039}
\expandafter\def\csname sos@fast@fLB@bestmodel\endcsname{0.021}
\expandafter\def\csname sos@fast@fLB@lo\endcsname{0.011}
\expandafter\def\csname sos@fast@fLB@hi\endcsname{0.043}
\expandafter\def\csname sos@fast@fLB@range\endcsname{0.011\resdash 0.043}
\expandafter\def\csname sos@fast@fLB@goodmin\endcsname{0.013}
\expandafter\def\csname sos@fast@fLB@goodmax\endcsname{0.125}
\expandafter\def\csname sos@fast@fLB@priorlo\endcsname{0.003}
\expandafter\def\csname sos@fast@fLB@priorhi\endcsname{1.000}
\expandafter\def\csname sos@both@fLB@range\endcsname{0.011\resdash 0.142}
\expandafter\def\csname sos@both@fLB@bestrange\endcsname{0.039\resdash 0.100}
\expandafter\def\csname sos@slow@Mbox@best\endcsname{1.96}
\expandafter\def\csname sos@slow@Mbox@bestmodel\endcsname{1.97}
\expandafter\def\csname sos@slow@Mbox@lo\endcsname{1.92}
\expandafter\def\csname sos@slow@Mbox@hi\endcsname{2.02}
\expandafter\def\csname sos@slow@Mbox@range\endcsname{1.92\resdash 2.02}
\expandafter\def\csname sos@slow@Mbox@goodmin\endcsname{1.88}
\expandafter\def\csname sos@slow@Mbox@goodmax\endcsname{2.06}
\expandafter\def\csname sos@slow@Mbox@sigP17\endcsname{1.8}
\expandafter\def\csname sos@slow@Mbox@dirP17\endcsname{above}
\expandafter\def\csname sos@fast@Mbox@best\endcsname{1.91}
\expandafter\def\csname sos@fast@Mbox@bestmodel\endcsname{1.87}
\expandafter\def\csname sos@fast@Mbox@lo\endcsname{1.87}
\expandafter\def\csname sos@fast@Mbox@hi\endcsname{1.96}
\expandafter\def\csname sos@fast@Mbox@range\endcsname{1.87\resdash 1.96}
\expandafter\def\csname sos@fast@Mbox@goodmin\endcsname{1.85}
\expandafter\def\csname sos@fast@Mbox@goodmax\endcsname{2.00}
\expandafter\def\csname sos@fast@Mbox@sigP17\endcsname{1.0}
\expandafter\def\csname sos@fast@Mbox@dirP17\endcsname{above}
\expandafter\def\csname sos@both@Mbox@range\endcsname{1.87\resdash 2.02}
\expandafter\def\csname sos@both@Mbox@bestrange\endcsname{1.91\resdash 1.96}
\expandafter\def\csname sos@both@Mbox@sigP17\endcsname{1.0\resdash 1.8}
\expandafter\def\csname sos@both@Mbox@dirP17\endcsname{above}
\expandafter\def\csname sos@slow@Rcr@best\endcsname{6.66}
\expandafter\def\csname sos@slow@Rcr@bestmodel\endcsname{6.54}
\expandafter\def\csname sos@slow@Rcr@lo\endcsname{6.40}
\expandafter\def\csname sos@slow@Rcr@hi\endcsname{7.17}
\expandafter\def\csname sos@slow@Rcr@range\endcsname{6.40\resdash 7.17}
\expandafter\def\csname sos@slow@Rcr@goodmin\endcsname{5.58}
\expandafter\def\csname sos@slow@Rcr@goodmax\endcsname{7.52}
\expandafter\def\csname sos@fast@Rcr@best\endcsname{4.72}
\expandafter\def\csname sos@fast@Rcr@bestmodel\endcsname{4.55}
\expandafter\def\csname sos@fast@Rcr@lo\endcsname{4.49}
\expandafter\def\csname sos@fast@Rcr@hi\endcsname{4.90}
\expandafter\def\csname sos@fast@Rcr@range\endcsname{4.49\resdash 4.90}
\expandafter\def\csname sos@fast@Rcr@goodmin\endcsname{4.34}
\expandafter\def\csname sos@fast@Rcr@goodmax\endcsname{5.04}
\expandafter\def\csname sos@both@Rcr@range\endcsname{4.49\resdash 7.17}
\expandafter\def\csname sos@both@Rcr@bestrange\endcsname{4.72\resdash 6.66}
\expandafter\def\csname sos@slow@RcrRbar@best\endcsname{1.46}
\expandafter\def\csname sos@slow@RcrRbar@bestmodel\endcsname{1.44}
\expandafter\def\csname sos@slow@RcrRbar@lo\endcsname{1.36}
\expandafter\def\csname sos@slow@RcrRbar@hi\endcsname{1.61}
\expandafter\def\csname sos@slow@RcrRbar@range\endcsname{1.36\resdash 1.61}
\expandafter\def\csname sos@slow@RcrRbar@goodmin\endcsname{1.14}
\expandafter\def\csname sos@slow@RcrRbar@goodmax\endcsname{1.76}
\expandafter\def\csname sos@fast@RcrRbar@best\endcsname{1.22}
\expandafter\def\csname sos@fast@RcrRbar@bestmodel\endcsname{1.15}
\expandafter\def\csname sos@fast@RcrRbar@lo\endcsname{1.03}
\expandafter\def\csname sos@fast@RcrRbar@hi\endcsname{1.41}
\expandafter\def\csname sos@fast@RcrRbar@range\endcsname{1.03\resdash 1.41}
\expandafter\def\csname sos@fast@RcrRbar@goodmin\endcsname{1.00}
\expandafter\def\csname sos@fast@RcrRbar@goodmax\endcsname{1.50}
\expandafter\def\csname sos@both@RcrRbar@range\endcsname{1.03\resdash 1.61}
\expandafter\def\csname sos@both@RcrRbar@bestrange\endcsname{1.22\resdash 1.46}
\expandafter\def\csname sos@slow@ROLR@best\endcsname{11.16}
\expandafter\def\csname sos@slow@ROLR@bestmodel\endcsname{10.91}
\expandafter\def\csname sos@slow@ROLR@lo\endcsname{10.73}
\expandafter\def\csname sos@slow@ROLR@hi\endcsname{12.09}
\expandafter\def\csname sos@slow@ROLR@range\endcsname{10.73\resdash 12.09}
\expandafter\def\csname sos@slow@ROLR@goodmin\endcsname{9.68}
\expandafter\def\csname sos@slow@ROLR@goodmax\endcsname{12.45}
\expandafter\def\csname sos@fast@ROLR@best\endcsname{8.38}
\expandafter\def\csname sos@fast@ROLR@bestmodel\endcsname{8.11}
\expandafter\def\csname sos@fast@ROLR@lo\endcsname{8.03}
\expandafter\def\csname sos@fast@ROLR@hi\endcsname{8.65}
\expandafter\def\csname sos@fast@ROLR@range\endcsname{8.03\resdash 8.65}
\expandafter\def\csname sos@fast@ROLR@goodmin\endcsname{7.91}
\expandafter\def\csname sos@fast@ROLR@goodmax\endcsname{8.82}
\expandafter\def\csname sos@both@ROLR@range\endcsname{8.03\resdash 12.09}
\expandafter\def\csname sos@both@ROLR@bestrange\endcsname{8.38\resdash 11.16}
\expandafter\def\csname sos@slow@R0@best\endcsname{8.158}
\expandafter\def\csname sos@slow@R0@bestmodel\endcsname{8.179}
\expandafter\def\csname sos@slow@R0@lo\endcsname{8.120}
\expandafter\def\csname sos@slow@R0@hi\endcsname{8.181}
\expandafter\def\csname sos@slow@R0@range\endcsname{8.120\resdash 8.181}
\expandafter\def\csname sos@slow@R0@goodmin\endcsname{8.121}
\expandafter\def\csname sos@slow@R0@goodmax\endcsname{8.192}
\expandafter\def\csname sos@slow@R0@priorlo\endcsname{8.120}
\expandafter\def\csname sos@slow@R0@priorhi\endcsname{8.350}
\expandafter\def\csname sos@slow@R0@sigG19\endcsname{0.8}
\expandafter\def\csname sos@slow@R0@dirG19\endcsname{below}
\expandafter\def\csname sos@slow@R0@sigG21\endcsname{3.4}
\expandafter\def\csname sos@slow@R0@dirG21\endcsname{below}
\expandafter\def\csname sos@fast@R0@best\endcsname{8.186}
\expandafter\def\csname sos@fast@R0@bestmodel\endcsname{8.174}
\expandafter\def\csname sos@fast@R0@lo\endcsname{8.157}
\expandafter\def\csname sos@fast@R0@hi\endcsname{8.198}
\expandafter\def\csname sos@fast@R0@range\endcsname{8.157\resdash 8.198}
\expandafter\def\csname sos@fast@R0@goodmin\endcsname{8.141}
\expandafter\def\csname sos@fast@R0@goodmax\endcsname{8.240}
\expandafter\def\csname sos@fast@R0@priorlo\endcsname{8.120}
\expandafter\def\csname sos@fast@R0@priorhi\endcsname{8.350}
\expandafter\def\csname sos@fast@R0@sigG19\endcsname{0.3}
\expandafter\def\csname sos@fast@R0@dirG19\endcsname{above}
\expandafter\def\csname sos@fast@R0@sigG21\endcsname{2.6}
\expandafter\def\csname sos@fast@R0@dirG21\endcsname{below}
\expandafter\def\csname sos@both@R0@range\endcsname{8.120\resdash 8.198}
\expandafter\def\csname sos@both@R0@bestrange\endcsname{8.158\resdash 8.186}
\expandafter\def\csname sos@both@R0@sigG19\endcsname{0.3\resdash 0.8}
\expandafter\def\csname sos@both@R0@dirG19\endcsname{on both sides of}
\expandafter\def\csname sos@both@R0@sigG21\endcsname{2.6\resdash 3.4}
\expandafter\def\csname sos@both@R0@dirG21\endcsname{below}
\expandafter\def\csname sos@slow@Usun@best\endcsname{10.4}
\expandafter\def\csname sos@slow@Usun@bestmodel\endcsname{10.7}
\expandafter\def\csname sos@slow@Usun@lo\endcsname{9.4}
\expandafter\def\csname sos@slow@Usun@hi\endcsname{11.3}
\expandafter\def\csname sos@slow@Usun@range\endcsname{9.4\resdash 11.3}
\expandafter\def\csname sos@slow@Usun@goodmin\endcsname{8.9}
\expandafter\def\csname sos@slow@Usun@goodmax\endcsname{11.6}
\expandafter\def\csname sos@slow@Usun@priorlo\endcsname{5.0}
\expandafter\def\csname sos@slow@Usun@priorhi\endcsname{16.0}
\expandafter\def\csname sos@slow@Usun@sigS10\endcsname{0.6}
\expandafter\def\csname sos@slow@Usun@dirS10\endcsname{below}
\expandafter\def\csname sos@fast@Usun@best\endcsname{11.1}
\expandafter\def\csname sos@fast@Usun@bestmodel\endcsname{11.3}
\expandafter\def\csname sos@fast@Usun@lo\endcsname{9.9}
\expandafter\def\csname sos@fast@Usun@hi\endcsname{12.5}
\expandafter\def\csname sos@fast@Usun@range\endcsname{9.9\resdash 12.5}
\expandafter\def\csname sos@fast@Usun@goodmin\endcsname{9.6}
\expandafter\def\csname sos@fast@Usun@goodmax\endcsname{12.4}
\expandafter\def\csname sos@fast@Usun@priorlo\endcsname{5.0}
\expandafter\def\csname sos@fast@Usun@priorhi\endcsname{16.0}
\expandafter\def\csname sos@fast@Usun@sigS10\endcsname{0.0}
\expandafter\def\csname sos@fast@Usun@dirS10\endcsname{below}
\expandafter\def\csname sos@both@Usun@range\endcsname{9.4\resdash 12.5}
\expandafter\def\csname sos@both@Usun@bestrange\endcsname{10.4\resdash 11.1}
\expandafter\def\csname sos@both@Usun@sigS10\endcsname{0.0\resdash 0.6}
\expandafter\def\csname sos@both@Usun@dirS10\endcsname{below}
\expandafter\def\csname sos@slow@Vsun@best\endcsname{11.6}
\expandafter\def\csname sos@slow@Vsun@bestmodel\endcsname{10.6}
\expandafter\def\csname sos@slow@Vsun@lo\endcsname{9.8}
\expandafter\def\csname sos@slow@Vsun@hi\endcsname{13.2}
\expandafter\def\csname sos@slow@Vsun@range\endcsname{9.8\resdash 13.2}
\expandafter\def\csname sos@slow@Vsun@goodmin\endcsname{9.5}
\expandafter\def\csname sos@slow@Vsun@goodmax\endcsname{14.7}
\expandafter\def\csname sos@slow@Vsun@sigS10\endcsname{0.3}
\expandafter\def\csname sos@slow@Vsun@dirS10\endcsname{below}
\expandafter\def\csname sos@fast@Vsun@best\endcsname{11.6}
\expandafter\def\csname sos@fast@Vsun@bestmodel\endcsname{11.6}
\expandafter\def\csname sos@fast@Vsun@lo\endcsname{9.8}
\expandafter\def\csname sos@fast@Vsun@hi\endcsname{13.1}
\expandafter\def\csname sos@fast@Vsun@range\endcsname{9.8\resdash 13.1}
\expandafter\def\csname sos@fast@Vsun@goodmin\endcsname{8.4}
\expandafter\def\csname sos@fast@Vsun@goodmax\endcsname{13.5}
\expandafter\def\csname sos@fast@Vsun@sigS10\endcsname{0.3}
\expandafter\def\csname sos@fast@Vsun@dirS10\endcsname{below}
\expandafter\def\csname sos@both@Vsun@range\endcsname{9.8\resdash 13.2}
\expandafter\def\csname sos@both@Vsun@bestrange\endcsname{11.6}
\expandafter\def\csname sos@both@Vsun@sigS10\endcsname{0.3}
\expandafter\def\csname sos@both@Vsun@dirS10\endcsname{below}
\expandafter\def\csname sos@slow@Sigstar@best\endcsname{28.3}
\expandafter\def\csname sos@slow@Sigstar@bestmodel\endcsname{32.3}
\expandafter\def\csname sos@slow@Sigstar@lo\endcsname{23.7}
\expandafter\def\csname sos@slow@Sigstar@hi\endcsname{31.5}
\expandafter\def\csname sos@slow@Sigstar@range\endcsname{23.7\resdash 31.5}
\expandafter\def\csname sos@slow@Sigstar@goodmin\endcsname{23.1}
\expandafter\def\csname sos@slow@Sigstar@goodmax\endcsname{34.6}
\expandafter\def\csname sos@slow@Sigstar@priorlo\endcsname{15.0}
\expandafter\def\csname sos@slow@Sigstar@priorhi\endcsname{53.0}
\expandafter\def\csname sos@slow@Sigstar@sigBR13\endcsname{2.4}
\expandafter\def\csname sos@slow@Sigstar@dirBR13\endcsname{below}
\expandafter\def\csname sos@slow@Sigstar@sigMK15\endcsname{1.7}
\expandafter\def\csname sos@slow@Sigstar@dirMK15\endcsname{below}
\expandafter\def\csname sos@fast@Sigstar@best\endcsname{32.6}
\expandafter\def\csname sos@fast@Sigstar@bestmodel\endcsname{35.8}
\expandafter\def\csname sos@fast@Sigstar@lo\endcsname{29.3}
\expandafter\def\csname sos@fast@Sigstar@hi\endcsname{35.9}
\expandafter\def\csname sos@fast@Sigstar@range\endcsname{29.3\resdash 35.9}
\expandafter\def\csname sos@fast@Sigstar@goodmin\endcsname{27.0}
\expandafter\def\csname sos@fast@Sigstar@goodmax\endcsname{36.9}
\expandafter\def\csname sos@fast@Sigstar@priorlo\endcsname{15.0}
\expandafter\def\csname sos@fast@Sigstar@priorhi\endcsname{53.0}
\expandafter\def\csname sos@fast@Sigstar@sigBR13\endcsname{1.3}
\expandafter\def\csname sos@fast@Sigstar@dirBR13\endcsname{below}
\expandafter\def\csname sos@fast@Sigstar@sigMK15\endcsname{0.3}
\expandafter\def\csname sos@fast@Sigstar@dirMK15\endcsname{below}
\expandafter\def\csname sos@both@Sigstar@range\endcsname{23.7\resdash 35.9}
\expandafter\def\csname sos@both@Sigstar@bestrange\endcsname{28.3\resdash 32.6}
\expandafter\def\csname sos@both@Sigstar@sigBR13\endcsname{1.3\resdash 2.4}
\expandafter\def\csname sos@both@Sigstar@dirBR13\endcsname{below}
\expandafter\def\csname sos@both@Sigstar@sigMK15\endcsname{0.3\resdash 1.7}
\expandafter\def\csname sos@both@Sigstar@dirMK15\endcsname{below}
\expandafter\def\csname sos@slow@fthick@best\endcsname{0.21}
\expandafter\def\csname sos@slow@fthick@bestmodel\endcsname{0.19}
\expandafter\def\csname sos@slow@fthick@lo\endcsname{0.17}
\expandafter\def\csname sos@slow@fthick@hi\endcsname{0.25}
\expandafter\def\csname sos@slow@fthick@range\endcsname{0.17\resdash 0.25}
\expandafter\def\csname sos@slow@fthick@goodmin\endcsname{0.15}
\expandafter\def\csname sos@slow@fthick@goodmax\endcsname{0.30}
\expandafter\def\csname sos@slow@fthick@priorlo\endcsname{0.02}
\expandafter\def\csname sos@slow@fthick@priorhi\endcsname{0.45}
\expandafter\def\csname sos@fast@fthick@best\endcsname{0.20}
\expandafter\def\csname sos@fast@fthick@bestmodel\endcsname{0.16}
\expandafter\def\csname sos@fast@fthick@lo\endcsname{0.15}
\expandafter\def\csname sos@fast@fthick@hi\endcsname{0.23}
\expandafter\def\csname sos@fast@fthick@range\endcsname{0.15\resdash 0.23}
\expandafter\def\csname sos@fast@fthick@goodmin\endcsname{0.14}
\expandafter\def\csname sos@fast@fthick@goodmax\endcsname{0.31}
\expandafter\def\csname sos@fast@fthick@priorlo\endcsname{0.02}
\expandafter\def\csname sos@fast@fthick@priorhi\endcsname{0.45}
\expandafter\def\csname sos@both@fthick@range\endcsname{0.15\resdash 0.25}
\expandafter\def\csname sos@both@fthick@bestrange\endcsname{0.20\resdash 0.21}
\expandafter\def\csname sos@slow@fthicktot@best\endcsname{0.180}
\expandafter\def\csname sos@slow@fthicktot@bestmodel\endcsname{0.162}
\expandafter\def\csname sos@slow@fthicktot@lo\endcsname{0.141}
\expandafter\def\csname sos@slow@fthicktot@hi\endcsname{0.217}
\expandafter\def\csname sos@slow@fthicktot@range\endcsname{0.141\resdash 0.217}
\expandafter\def\csname sos@slow@fthicktot@goodmin\endcsname{0.125}
\expandafter\def\csname sos@slow@fthicktot@goodmax\endcsname{0.259}
\expandafter\def\csname sos@fast@fthicktot@best\endcsname{0.164}
\expandafter\def\csname sos@fast@fthicktot@bestmodel\endcsname{0.135}
\expandafter\def\csname sos@fast@fthicktot@lo\endcsname{0.125}
\expandafter\def\csname sos@fast@fthicktot@hi\endcsname{0.200}
\expandafter\def\csname sos@fast@fthicktot@range\endcsname{0.125\resdash 0.200}
\expandafter\def\csname sos@fast@fthicktot@goodmin\endcsname{0.110}
\expandafter\def\csname sos@fast@fthicktot@goodmax\endcsname{0.261}
\expandafter\def\csname sos@both@fthicktot@range\endcsname{0.125\resdash 0.217}
\expandafter\def\csname sos@both@fthicktot@bestrange\endcsname{0.164\resdash 0.180}
\expandafter\def\csname sos@slow@Rd@best\endcsname{2.10}
\expandafter\def\csname sos@slow@Rd@bestmodel\endcsname{2.15}
\expandafter\def\csname sos@slow@Rd@lo\endcsname{1.99}
\expandafter\def\csname sos@slow@Rd@hi\endcsname{2.19}
\expandafter\def\csname sos@slow@Rd@range\endcsname{1.99\resdash 2.19}
\expandafter\def\csname sos@slow@Rd@goodmin\endcsname{1.93}
\expandafter\def\csname sos@slow@Rd@goodmax\endcsname{2.30}
\expandafter\def\csname sos@slow@Rd@priorlo\endcsname{1.70}
\expandafter\def\csname sos@slow@Rd@priorhi\endcsname{2.80}
\expandafter\def\csname sos@slow@Rd@sigBR13\endcsname{0.4}
\expandafter\def\csname sos@slow@Rd@dirBR13\endcsname{below}
\expandafter\def\csname sos@slow@Rd@sigBG16\endcsname{1.0}
\expandafter\def\csname sos@slow@Rd@dirBG16\endcsname{below}
\expandafter\def\csname sos@fast@Rd@best\endcsname{2.12}
\expandafter\def\csname sos@fast@Rd@bestmodel\endcsname{2.10}
\expandafter\def\csname sos@fast@Rd@lo\endcsname{2.03}
\expandafter\def\csname sos@fast@Rd@hi\endcsname{2.21}
\expandafter\def\csname sos@fast@Rd@range\endcsname{2.03\resdash 2.21}
\expandafter\def\csname sos@fast@Rd@goodmin\endcsname{1.91}
\expandafter\def\csname sos@fast@Rd@goodmax\endcsname{2.27}
\expandafter\def\csname sos@fast@Rd@priorlo\endcsname{1.70}
\expandafter\def\csname sos@fast@Rd@priorhi\endcsname{2.80}
\expandafter\def\csname sos@fast@Rd@sigBR13\endcsname{0.2}
\expandafter\def\csname sos@fast@Rd@dirBR13\endcsname{below}
\expandafter\def\csname sos@fast@Rd@sigBG16\endcsname{1.0}
\expandafter\def\csname sos@fast@Rd@dirBG16\endcsname{below}
\expandafter\def\csname sos@both@Rd@range\endcsname{1.99\resdash 2.21}
\expandafter\def\csname sos@both@Rd@bestrange\endcsname{2.10\resdash 2.12}
\expandafter\def\csname sos@both@Rd@sigBR13\endcsname{0.2\resdash 0.4}
\expandafter\def\csname sos@both@Rd@dirBR13\endcsname{below}
\expandafter\def\csname sos@both@Rd@sigBG16\endcsname{1.0}
\expandafter\def\csname sos@both@Rd@dirBG16\endcsname{below}
\expandafter\def\csname sos@slow@RdRatio@best\endcsname{1.28}
\expandafter\def\csname sos@slow@RdRatio@bestmodel\endcsname{1.26}
\expandafter\def\csname sos@slow@RdRatio@lo\endcsname{1.15}
\expandafter\def\csname sos@slow@RdRatio@hi\endcsname{1.41}
\expandafter\def\csname sos@slow@RdRatio@range\endcsname{1.15\resdash 1.41}
\expandafter\def\csname sos@slow@RdRatio@goodmin\endcsname{1.04}
\expandafter\def\csname sos@slow@RdRatio@goodmax\endcsname{1.52}
\expandafter\def\csname sos@slow@RdRatio@priorlo\endcsname{0.60}
\expandafter\def\csname sos@slow@RdRatio@priorhi\endcsname{2.00}
\expandafter\def\csname sos@fast@RdRatio@best\endcsname{1.30}
\expandafter\def\csname sos@fast@RdRatio@bestmodel\endcsname{1.21}
\expandafter\def\csname sos@fast@RdRatio@lo\endcsname{1.11}
\expandafter\def\csname sos@fast@RdRatio@hi\endcsname{1.45}
\expandafter\def\csname sos@fast@RdRatio@range\endcsname{1.11\resdash 1.45}
\expandafter\def\csname sos@fast@RdRatio@goodmin\endcsname{0.94}
\expandafter\def\csname sos@fast@RdRatio@goodmax\endcsname{1.49}
\expandafter\def\csname sos@fast@RdRatio@priorlo\endcsname{0.60}
\expandafter\def\csname sos@fast@RdRatio@priorhi\endcsname{2.00}
\expandafter\def\csname sos@both@RdRatio@range\endcsname{1.11\resdash 1.45}
\expandafter\def\csname sos@both@RdRatio@bestrange\endcsname{1.28\resdash 1.30}
\expandafter\def\csname sos@slow@Rdthick@best\endcsname{2.69}
\expandafter\def\csname sos@slow@Rdthick@bestmodel\endcsname{2.72}
\expandafter\def\csname sos@slow@Rdthick@lo\endcsname{2.40}
\expandafter\def\csname sos@slow@Rdthick@hi\endcsname{3.00}
\expandafter\def\csname sos@slow@Rdthick@range\endcsname{2.40\resdash 3.00}
\expandafter\def\csname sos@slow@Rdthick@goodmin\endcsname{2.21}
\expandafter\def\csname sos@slow@Rdthick@goodmax\endcsname{3.32}
\expandafter\def\csname sos@slow@Rdthick@sigBG16\endcsname{3.5}
\expandafter\def\csname sos@slow@Rdthick@dirBG16\endcsname{above}
\expandafter\def\csname sos@slow@Rdthick@sigJ08\endcsname{1.3}
\expandafter\def\csname sos@slow@Rdthick@dirJ08\endcsname{below}
\expandafter\def\csname sos@fast@Rdthick@best\endcsname{2.75}
\expandafter\def\csname sos@fast@Rdthick@bestmodel\endcsname{2.53}
\expandafter\def\csname sos@fast@Rdthick@lo\endcsname{2.32}
\expandafter\def\csname sos@fast@Rdthick@hi\endcsname{3.07}
\expandafter\def\csname sos@fast@Rdthick@range\endcsname{2.32\resdash 3.07}
\expandafter\def\csname sos@fast@Rdthick@goodmin\endcsname{2.02}
\expandafter\def\csname sos@fast@Rdthick@goodmax\endcsname{3.19}
\expandafter\def\csname sos@fast@Rdthick@sigBG16\endcsname{3.8}
\expandafter\def\csname sos@fast@Rdthick@dirBG16\endcsname{above}
\expandafter\def\csname sos@fast@Rdthick@sigJ08\endcsname{1.2}
\expandafter\def\csname sos@fast@Rdthick@dirJ08\endcsname{below}
\expandafter\def\csname sos@both@Rdthick@range\endcsname{2.32\resdash 3.07}
\expandafter\def\csname sos@both@Rdthick@bestrange\endcsname{2.69\resdash 2.75}
\expandafter\def\csname sos@both@Rdthick@sigBG16\endcsname{3.5\resdash 3.8}
\expandafter\def\csname sos@both@Rdthick@dirBG16\endcsname{above}
\expandafter\def\csname sos@both@Rdthick@sigJ08\endcsname{1.2\resdash 1.3}
\expandafter\def\csname sos@both@Rdthick@dirJ08\endcsname{below}
\expandafter\def\csname sos@slow@hthin@best\endcsname{0.262}
\expandafter\def\csname sos@slow@hthin@bestmodel\endcsname{0.249}
\expandafter\def\csname sos@slow@hthin@lo\endcsname{0.242}
\expandafter\def\csname sos@slow@hthin@hi\endcsname{0.277}
\expandafter\def\csname sos@slow@hthin@range\endcsname{0.242\resdash 0.277}
\expandafter\def\csname sos@slow@hthin@goodmin\endcsname{0.234}
\expandafter\def\csname sos@slow@hthin@goodmax\endcsname{0.308}
\expandafter\def\csname sos@slow@hthin@priorlo\endcsname{0.200}
\expandafter\def\csname sos@slow@hthin@priorhi\endcsname{0.400}
\expandafter\def\csname sos@slow@hthin@sigBG16\endcsname{0.8}
\expandafter\def\csname sos@slow@hthin@dirBG16\endcsname{below}
\expandafter\def\csname sos@slow@hthin@sigJ08\endcsname{0.6}
\expandafter\def\csname sos@slow@hthin@dirJ08\endcsname{below}
\expandafter\def\csname sos@slow@hthin@sigE22\endcsname{0.1}
\expandafter\def\csname sos@slow@hthin@dirE22\endcsname{above}
\expandafter\def\csname sos@fast@hthin@best\endcsname{0.254}
\expandafter\def\csname sos@fast@hthin@bestmodel\endcsname{0.253}
\expandafter\def\csname sos@fast@hthin@lo\endcsname{0.236}
\expandafter\def\csname sos@fast@hthin@hi\endcsname{0.275}
\expandafter\def\csname sos@fast@hthin@range\endcsname{0.236\resdash 0.275}
\expandafter\def\csname sos@fast@hthin@goodmin\endcsname{0.224}
\expandafter\def\csname sos@fast@hthin@goodmax\endcsname{0.290}
\expandafter\def\csname sos@fast@hthin@priorlo\endcsname{0.200}
\expandafter\def\csname sos@fast@hthin@priorhi\endcsname{0.400}
\expandafter\def\csname sos@fast@hthin@sigBG16\endcsname{0.9}
\expandafter\def\csname sos@fast@hthin@dirBG16\endcsname{below}
\expandafter\def\csname sos@fast@hthin@sigJ08\endcsname{0.8}
\expandafter\def\csname sos@fast@hthin@dirJ08\endcsname{below}
\expandafter\def\csname sos@fast@hthin@sigE22\endcsname{0.2}
\expandafter\def\csname sos@fast@hthin@dirE22\endcsname{below}
\expandafter\def\csname sos@both@hthin@range\endcsname{0.236\resdash 0.277}
\expandafter\def\csname sos@both@hthin@bestrange\endcsname{0.254\resdash 0.262}
\expandafter\def\csname sos@both@hthin@sigBG16\endcsname{0.8\resdash 0.9}
\expandafter\def\csname sos@both@hthin@dirBG16\endcsname{below}
\expandafter\def\csname sos@both@hthin@sigJ08\endcsname{0.6\resdash 0.8}
\expandafter\def\csname sos@both@hthin@dirJ08\endcsname{below}
\expandafter\def\csname sos@both@hthin@sigE22\endcsname{0.1\resdash 0.2}
\expandafter\def\csname sos@both@hthin@dirE22\endcsname{on both sides of}
\expandafter\def\csname sos@slow@hthick@best\endcsname{0.95}
\expandafter\def\csname sos@slow@hthick@bestmodel\endcsname{0.95}
\expandafter\def\csname sos@slow@hthick@lo\endcsname{0.87}
\expandafter\def\csname sos@slow@hthick@hi\endcsname{1.02}
\expandafter\def\csname sos@slow@hthick@range\endcsname{0.87\resdash 1.02}
\expandafter\def\csname sos@slow@hthick@goodmin\endcsname{0.79}
\expandafter\def\csname sos@slow@hthick@goodmax\endcsname{1.09}
\expandafter\def\csname sos@slow@hthick@priorlo\endcsname{0.60}
\expandafter\def\csname sos@slow@hthick@priorhi\endcsname{1.40}
\expandafter\def\csname sos@slow@hthick@sigBG16\endcsname{0.3}
\expandafter\def\csname sos@slow@hthick@dirBG16\endcsname{above}
\expandafter\def\csname sos@slow@hthick@sigJ08\endcsname{0.3}
\expandafter\def\csname sos@slow@hthick@dirJ08\endcsname{above}
\expandafter\def\csname sos@slow@hthick@sigE22\endcsname{2.1}
\expandafter\def\csname sos@slow@hthick@dirE22\endcsname{above}
\expandafter\def\csname sos@fast@hthick@best\endcsname{1.05}
\expandafter\def\csname sos@fast@hthick@bestmodel\endcsname{1.00}
\expandafter\def\csname sos@fast@hthick@lo\endcsname{0.94}
\expandafter\def\csname sos@fast@hthick@hi\endcsname{1.15}
\expandafter\def\csname sos@fast@hthick@range\endcsname{0.94\resdash 1.15}
\expandafter\def\csname sos@fast@hthick@goodmin\endcsname{0.91}
\expandafter\def\csname sos@fast@hthick@goodmax\endcsname{1.24}
\expandafter\def\csname sos@fast@hthick@priorlo\endcsname{0.60}
\expandafter\def\csname sos@fast@hthick@priorhi\endcsname{1.40}
\expandafter\def\csname sos@fast@hthick@sigBG16\endcsname{0.8}
\expandafter\def\csname sos@fast@hthick@dirBG16\endcsname{above}
\expandafter\def\csname sos@fast@hthick@sigJ08\endcsname{0.8}
\expandafter\def\csname sos@fast@hthick@dirJ08\endcsname{above}
\expandafter\def\csname sos@fast@hthick@sigE22\endcsname{2.9}
\expandafter\def\csname sos@fast@hthick@dirE22\endcsname{above}
\expandafter\def\csname sos@both@hthick@range\endcsname{0.87\resdash 1.15}
\expandafter\def\csname sos@both@hthick@bestrange\endcsname{0.95\resdash 1.05}
\expandafter\def\csname sos@both@hthick@sigBG16\endcsname{0.3\resdash 0.8}
\expandafter\def\csname sos@both@hthick@dirBG16\endcsname{above}
\expandafter\def\csname sos@both@hthick@sigJ08\endcsname{0.3\resdash 0.8}
\expandafter\def\csname sos@both@hthick@dirJ08\endcsname{above}
\expandafter\def\csname sos@both@hthick@sigE22\endcsname{2.1\resdash 2.9}
\expandafter\def\csname sos@both@hthick@dirE22\endcsname{above}
\expandafter\def\csname sos@slow@rhoDM@best\endcsname{0.0118}
\expandafter\def\csname sos@slow@rhoDM@bestmodel\endcsname{0.0114}
\expandafter\def\csname sos@slow@rhoDM@lo\endcsname{0.0112}
\expandafter\def\csname sos@slow@rhoDM@hi\endcsname{0.0125}
\expandafter\def\csname sos@slow@rhoDM@range\endcsname{0.0112\resdash 0.0125}
\expandafter\def\csname sos@slow@rhoDM@goodmin\endcsname{0.0105}
\expandafter\def\csname sos@slow@rhoDM@goodmax\endcsname{0.0127}
\expandafter\def\csname sos@slow@rhoDM@priorlo\endcsname{0.0060}
\expandafter\def\csname sos@slow@rhoDM@priorhi\endcsname{0.0170}
\expandafter\def\csname sos@slow@rhoDM@sigMK15\endcsname{0.4}
\expandafter\def\csname sos@slow@rhoDM@dirMK15\endcsname{below}
\expandafter\def\csname sos@fast@rhoDM@best\endcsname{0.0116}
\expandafter\def\csname sos@fast@rhoDM@bestmodel\endcsname{0.0109}
\expandafter\def\csname sos@fast@rhoDM@lo\endcsname{0.0109}
\expandafter\def\csname sos@fast@rhoDM@hi\endcsname{0.0123}
\expandafter\def\csname sos@fast@rhoDM@range\endcsname{0.0109\resdash 0.0123}
\expandafter\def\csname sos@fast@rhoDM@goodmin\endcsname{0.0107}
\expandafter\def\csname sos@fast@rhoDM@goodmax\endcsname{0.0127}
\expandafter\def\csname sos@fast@rhoDM@priorlo\endcsname{0.0060}
\expandafter\def\csname sos@fast@rhoDM@priorhi\endcsname{0.0170}
\expandafter\def\csname sos@fast@rhoDM@sigMK15\endcsname{0.5}
\expandafter\def\csname sos@fast@rhoDM@dirMK15\endcsname{below}
\expandafter\def\csname sos@both@rhoDM@range\endcsname{0.0109\resdash 0.0125}
\expandafter\def\csname sos@both@rhoDM@bestrange\endcsname{0.0116\resdash 0.0118}
\expandafter\def\csname sos@both@rhoDM@sigMK15\endcsname{0.4\resdash 0.5}
\expandafter\def\csname sos@both@rhoDM@dirMK15\endcsname{below}
\expandafter\def\csname sos@slow@rm2@best\endcsname{11.3}
\expandafter\def\csname sos@slow@rm2@bestmodel\endcsname{10.6}
\expandafter\def\csname sos@slow@rm2@lo\endcsname{9.3}
\expandafter\def\csname sos@slow@rm2@hi\endcsname{13.2}
\expandafter\def\csname sos@slow@rm2@range\endcsname{9.3\resdash 13.2}
\expandafter\def\csname sos@slow@rm2@goodmin\endcsname{8.4}
\expandafter\def\csname sos@slow@rm2@goodmax\endcsname{14.0}
\expandafter\def\csname sos@slow@rm2@priorlo\endcsname{4.0}
\expandafter\def\csname sos@slow@rm2@priorhi\endcsname{30.0}
\expandafter\def\csname sos@fast@rm2@best\endcsname{14.6}
\expandafter\def\csname sos@fast@rm2@bestmodel\endcsname{15.9}
\expandafter\def\csname sos@fast@rm2@lo\endcsname{12.0}
\expandafter\def\csname sos@fast@rm2@hi\endcsname{18.1}
\expandafter\def\csname sos@fast@rm2@range\endcsname{12.0\resdash 18.1}
\expandafter\def\csname sos@fast@rm2@goodmin\endcsname{11.2}
\expandafter\def\csname sos@fast@rm2@goodmax\endcsname{19.6}
\expandafter\def\csname sos@fast@rm2@priorlo\endcsname{4.0}
\expandafter\def\csname sos@fast@rm2@priorhi\endcsname{30.0}
\expandafter\def\csname sos@both@rm2@range\endcsname{9.3\resdash 18.1}
\expandafter\def\csname sos@both@rm2@bestrange\endcsname{11.3\resdash 14.6}
\expandafter\def\csname sos@slow@dplx@best\endcsname{0.0021}
\expandafter\def\csname sos@slow@dplx@bestmodel\endcsname{0.0027}
\expandafter\def\csname sos@slow@dplx@lo\endcsname{\ensuremath{-0.0032}}
\expandafter\def\csname sos@slow@dplx@hi\endcsname{0.0066}
\expandafter\def\csname sos@slow@dplx@range\endcsname{\ensuremath{-0.0032}\resto 0.0066}
\expandafter\def\csname sos@slow@dplx@goodmin\endcsname{\ensuremath{-0.0056}}
\expandafter\def\csname sos@slow@dplx@goodmax\endcsname{0.0089}
\expandafter\def\csname sos@slow@dplx@priorlo\endcsname{\ensuremath{-0.0300}}
\expandafter\def\csname sos@slow@dplx@priorhi\endcsname{0.0300}
\expandafter\def\csname sos@fast@dplx@best\endcsname{0.0036}
\expandafter\def\csname sos@fast@dplx@bestmodel\endcsname{0.0053}
\expandafter\def\csname sos@fast@dplx@lo\endcsname{\ensuremath{-0.0011}}
\expandafter\def\csname sos@fast@dplx@hi\endcsname{0.0088}
\expandafter\def\csname sos@fast@dplx@range\endcsname{\ensuremath{-0.0011}\resto 0.0088}
\expandafter\def\csname sos@fast@dplx@goodmin\endcsname{\ensuremath{-0.0053}}
\expandafter\def\csname sos@fast@dplx@goodmax\endcsname{0.0124}
\expandafter\def\csname sos@fast@dplx@priorlo\endcsname{\ensuremath{-0.0300}}
\expandafter\def\csname sos@fast@dplx@priorhi\endcsname{0.0300}
\expandafter\def\csname sos@both@dplx@range\endcsname{\ensuremath{-0.0032}\resto 0.0088}
\expandafter\def\csname sos@both@dplx@bestrange\endcsname{0.0021\resdash 0.0036}
\expandafter\def\csname sos@slow@ssig@best\endcsname{1.225}
\expandafter\def\csname sos@slow@ssig@bestmodel\endcsname{1.255}
\expandafter\def\csname sos@slow@ssig@lo\endcsname{1.182}
\expandafter\def\csname sos@slow@ssig@hi\endcsname{1.281}
\expandafter\def\csname sos@slow@ssig@range\endcsname{1.182\resdash 1.281}
\expandafter\def\csname sos@slow@ssig@goodmin\endcsname{1.124}
\expandafter\def\csname sos@slow@ssig@goodmax\endcsname{1.285}
\expandafter\def\csname sos@slow@ssig@priorlo\endcsname{1.000}
\expandafter\def\csname sos@slow@ssig@priorhi\endcsname{1.500}
\expandafter\def\csname sos@fast@ssig@best\endcsname{1.154}
\expandafter\def\csname sos@fast@ssig@bestmodel\endcsname{1.108}
\expandafter\def\csname sos@fast@ssig@lo\endcsname{1.103}
\expandafter\def\csname sos@fast@ssig@hi\endcsname{1.207}
\expandafter\def\csname sos@fast@ssig@range\endcsname{1.103\resdash 1.207}
\expandafter\def\csname sos@fast@ssig@goodmin\endcsname{1.067}
\expandafter\def\csname sos@fast@ssig@goodmax\endcsname{1.239}
\expandafter\def\csname sos@fast@ssig@priorlo\endcsname{1.000}
\expandafter\def\csname sos@fast@ssig@priorhi\endcsname{1.500}
\expandafter\def\csname sos@both@ssig@range\endcsname{1.103\resdash 1.281}
\expandafter\def\csname sos@both@ssig@bestrange\endcsname{1.154\resdash 1.225}
\expandafter\def\csname sos@slow@vc@best\endcsname{236.3}
\expandafter\def\csname sos@slow@vc@bestmodel\endcsname{238.0}
\expandafter\def\csname sos@slow@vc@lo\endcsname{234.7}
\expandafter\def\csname sos@slow@vc@hi\endcsname{238.1}
\expandafter\def\csname sos@slow@vc@range\endcsname{234.7\resdash 238.1}
\expandafter\def\csname sos@slow@vc@goodmin\endcsname{233.2}
\expandafter\def\csname sos@slow@vc@goodmax\endcsname{238.6}
\expandafter\def\csname sos@slow@vc@sigR19\endcsname{0.0}
\expandafter\def\csname sos@slow@vc@dirR19\endcsname{above}
\expandafter\def\csname sos@slow@vc@sigE19\endcsname{36.4}
\expandafter\def\csname sos@slow@vc@dirE19\endcsname{above}
\expandafter\def\csname sos@fast@vc@best\endcsname{237.2}
\expandafter\def\csname sos@fast@vc@bestmodel\endcsname{236.8}
\expandafter\def\csname sos@fast@vc@lo\endcsname{235.3}
\expandafter\def\csname sos@fast@vc@hi\endcsname{238.9}
\expandafter\def\csname sos@fast@vc@range\endcsname{235.3\resdash 238.9}
\expandafter\def\csname sos@fast@vc@goodmin\endcsname{234.0}
\expandafter\def\csname sos@fast@vc@goodmax\endcsname{240.3}
\expandafter\def\csname sos@fast@vc@sigR19\endcsname{0.2}
\expandafter\def\csname sos@fast@vc@dirR19\endcsname{above}
\expandafter\def\csname sos@fast@vc@sigE19\endcsname{40.8}
\expandafter\def\csname sos@fast@vc@dirE19\endcsname{above}
\expandafter\def\csname sos@both@vc@range\endcsname{234.7\resdash 238.9}
\expandafter\def\csname sos@both@vc@bestrange\endcsname{236.3\resdash 237.2}
\expandafter\def\csname sos@both@vc@sigR19\endcsname{0.0\resdash 0.2}
\expandafter\def\csname sos@both@vc@dirR19\endcsname{above}
\expandafter\def\csname sos@both@vc@sigE19\endcsname{36.4\resdash 40.8}
\expandafter\def\csname sos@both@vc@dirE19\endcsname{above}
\expandafter\def\csname sos@slow@dvcdR@best\endcsname{\ensuremath{-0.14}}
\expandafter\def\csname sos@slow@dvcdR@bestmodel\endcsname{\ensuremath{-0.30}}
\expandafter\def\csname sos@slow@dvcdR@lo\endcsname{\ensuremath{-0.73}}
\expandafter\def\csname sos@slow@dvcdR@hi\endcsname{0.40}
\expandafter\def\csname sos@slow@dvcdR@range\endcsname{\ensuremath{-0.73}\resto 0.40}
\expandafter\def\csname sos@slow@dvcdR@goodmin\endcsname{\ensuremath{-1.05}}
\expandafter\def\csname sos@slow@dvcdR@goodmax\endcsname{0.82}
\expandafter\def\csname sos@slow@dvcdR@sigR19\endcsname{0.2}
\expandafter\def\csname sos@slow@dvcdR@dirR19\endcsname{above}
\expandafter\def\csname sos@slow@dvcdR@sigE19\endcsname{3.3}
\expandafter\def\csname sos@slow@dvcdR@dirE19\endcsname{above}
\expandafter\def\csname sos@fast@dvcdR@best\endcsname{\ensuremath{-0.14}}
\expandafter\def\csname sos@fast@dvcdR@bestmodel\endcsname{\ensuremath{-0.55}}
\expandafter\def\csname sos@fast@dvcdR@lo\endcsname{\ensuremath{-0.81}}
\expandafter\def\csname sos@fast@dvcdR@hi\endcsname{0.38}
\expandafter\def\csname sos@fast@dvcdR@range\endcsname{\ensuremath{-0.81}\resto 0.38}
\expandafter\def\csname sos@fast@dvcdR@goodmin\endcsname{\ensuremath{-1.01}}
\expandafter\def\csname sos@fast@dvcdR@goodmax\endcsname{0.62}
\expandafter\def\csname sos@fast@dvcdR@sigR19\endcsname{0.1}
\expandafter\def\csname sos@fast@dvcdR@dirR19\endcsname{above}
\expandafter\def\csname sos@fast@dvcdR@sigE19\endcsname{3.3}
\expandafter\def\csname sos@fast@dvcdR@dirE19\endcsname{above}
\expandafter\def\csname sos@both@dvcdR@range\endcsname{\ensuremath{-0.81}\resto 0.40}
\expandafter\def\csname sos@both@dvcdR@bestrange\endcsname{\ensuremath{-0.14}}
\expandafter\def\csname sos@both@dvcdR@sigR19\endcsname{0.1\resdash 0.2}
\expandafter\def\csname sos@both@dvcdR@dirR19\endcsname{above}
\expandafter\def\csname sos@both@dvcdR@sigE19\endcsname{3.3}
\expandafter\def\csname sos@both@dvcdR@dirE19\endcsname{above}
\expandafter\def\csname sos@slow@fdisc@best\endcsname{0.24}
\expandafter\def\csname sos@slow@fdisc@bestmodel\endcsname{0.26}
\expandafter\def\csname sos@slow@fdisc@lo\endcsname{0.21}
\expandafter\def\csname sos@slow@fdisc@hi\endcsname{0.27}
\expandafter\def\csname sos@slow@fdisc@range\endcsname{0.21\resdash 0.27}
\expandafter\def\csname sos@slow@fdisc@goodmin\endcsname{0.19}
\expandafter\def\csname sos@slow@fdisc@goodmax\endcsname{0.30}
\expandafter\def\csname sos@fast@fdisc@best\endcsname{0.29}
\expandafter\def\csname sos@fast@fdisc@bestmodel\endcsname{0.33}
\expandafter\def\csname sos@fast@fdisc@lo\endcsname{0.25}
\expandafter\def\csname sos@fast@fdisc@hi\endcsname{0.32}
\expandafter\def\csname sos@fast@fdisc@range\endcsname{0.25\resdash 0.32}
\expandafter\def\csname sos@fast@fdisc@goodmin\endcsname{0.23}
\expandafter\def\csname sos@fast@fdisc@goodmax\endcsname{0.33}
\expandafter\def\csname sos@both@fdisc@range\endcsname{0.21\resdash 0.32}
\expandafter\def\csname sos@both@fdisc@bestrange\endcsname{0.24\resdash 0.29}
\expandafter\def\csname sos@slow@rho0@best\endcsname{0.105}
\expandafter\def\csname sos@slow@rho0@bestmodel\endcsname{0.114}
\expandafter\def\csname sos@slow@rho0@lo\endcsname{0.097}
\expandafter\def\csname sos@slow@rho0@hi\endcsname{0.110}
\expandafter\def\csname sos@slow@rho0@range\endcsname{0.097\resdash 0.110}
\expandafter\def\csname sos@slow@rho0@goodmin\endcsname{0.095}
\expandafter\def\csname sos@slow@rho0@goodmax\endcsname{0.119}
\expandafter\def\csname sos@slow@rho0@sigHF00\endcsname{0.3}
\expandafter\def\csname sos@slow@rho0@dirHF00\endcsname{above}
\expandafter\def\csname sos@slow@rho0@sigMK15\endcsname{0.6}
\expandafter\def\csname sos@slow@rho0@dirMK15\endcsname{above}
\expandafter\def\csname sos@fast@rho0@best\endcsname{0.113}
\expandafter\def\csname sos@fast@rho0@bestmodel\endcsname{0.120}
\expandafter\def\csname sos@fast@rho0@lo\endcsname{0.107}
\expandafter\def\csname sos@fast@rho0@hi\endcsname{0.121}
\expandafter\def\csname sos@fast@rho0@range\endcsname{0.107\resdash 0.121}
\expandafter\def\csname sos@fast@rho0@goodmin\endcsname{0.099}
\expandafter\def\csname sos@fast@rho0@goodmax\endcsname{0.123}
\expandafter\def\csname sos@fast@rho0@sigHF00\endcsname{1.1}
\expandafter\def\csname sos@fast@rho0@dirHF00\endcsname{above}
\expandafter\def\csname sos@fast@rho0@sigMK15\endcsname{1.3}
\expandafter\def\csname sos@fast@rho0@dirMK15\endcsname{above}
\expandafter\def\csname sos@both@rho0@range\endcsname{0.097\resdash 0.121}
\expandafter\def\csname sos@both@rho0@bestrange\endcsname{0.105\resdash 0.113}
\expandafter\def\csname sos@both@rho0@sigHF00\endcsname{0.3\resdash 1.1}
\expandafter\def\csname sos@both@rho0@dirHF00\endcsname{above}
\expandafter\def\csname sos@both@rho0@sigMK15\endcsname{0.6\resdash 1.3}
\expandafter\def\csname sos@both@rho0@dirMK15\endcsname{above}
\expandafter\def\csname sos@slow@Sig11@best\endcsname{64.5}
\expandafter\def\csname sos@slow@Sig11@bestmodel\endcsname{68.1}
\expandafter\def\csname sos@slow@Sig11@lo\endcsname{61.5}
\expandafter\def\csname sos@slow@Sig11@hi\endcsname{67.0}
\expandafter\def\csname sos@slow@Sig11@range\endcsname{61.5\resdash 67.0}
\expandafter\def\csname sos@slow@Sig11@goodmin\endcsname{60.5}
\expandafter\def\csname sos@slow@Sig11@goodmax\endcsname{69.1}
\expandafter\def\csname sos@slow@Sig11@sigBR13\endcsname{0.9}
\expandafter\def\csname sos@slow@Sig11@dirBR13\endcsname{below}
\expandafter\def\csname sos@slow@Sig11@sigKG91\endcsname{1.1}
\expandafter\def\csname sos@slow@Sig11@dirKG91\endcsname{below}
\expandafter\def\csname sos@fast@Sig11@best\endcsname{68.0}
\expandafter\def\csname sos@fast@Sig11@bestmodel\endcsname{70.7}
\expandafter\def\csname sos@fast@Sig11@lo\endcsname{65.4}
\expandafter\def\csname sos@fast@Sig11@hi\endcsname{70.5}
\expandafter\def\csname sos@fast@Sig11@range\endcsname{65.4\resdash 70.5}
\expandafter\def\csname sos@fast@Sig11@goodmin\endcsname{63.3}
\expandafter\def\csname sos@fast@Sig11@goodmax\endcsname{71.2}
\expandafter\def\csname sos@fast@Sig11@sigBR13\endcsname{0.0}
\expandafter\def\csname sos@fast@Sig11@dirBR13\endcsname{below}
\expandafter\def\csname sos@fast@Sig11@sigKG91\endcsname{0.5}
\expandafter\def\csname sos@fast@Sig11@dirKG91\endcsname{below}
\expandafter\def\csname sos@both@Sig11@range\endcsname{61.5\resdash 70.5}
\expandafter\def\csname sos@both@Sig11@bestrange\endcsname{64.5\resdash 68.0}
\expandafter\def\csname sos@both@Sig11@sigBR13\endcsname{0.0\resdash 0.9}
\expandafter\def\csname sos@both@Sig11@dirBR13\endcsname{below}
\expandafter\def\csname sos@both@Sig11@sigKG91\endcsname{0.5\resdash 1.1}
\expandafter\def\csname sos@both@Sig11@dirKG91\endcsname{below}
\expandafter\def\csname sos@slow@M20@best\endcsname{2.27}
\expandafter\def\csname sos@slow@M20@bestmodel\endcsname{2.24}
\expandafter\def\csname sos@slow@M20@lo\endcsname{2.19}
\expandafter\def\csname sos@slow@M20@hi\endcsname{2.36}
\expandafter\def\csname sos@slow@M20@range\endcsname{2.19\resdash 2.36}
\expandafter\def\csname sos@slow@M20@goodmin\endcsname{2.11}
\expandafter\def\csname sos@slow@M20@goodmax\endcsname{2.40}
\expandafter\def\csname sos@slow@M20@sigPH19\endcsname{2.0}
\expandafter\def\csname sos@slow@M20@dirPH19\endcsname{above}
\expandafter\def\csname sos@fast@M20@best\endcsname{2.30}
\expandafter\def\csname sos@fast@M20@bestmodel\endcsname{2.24}
\expandafter\def\csname sos@fast@M20@lo\endcsname{2.22}
\expandafter\def\csname sos@fast@M20@hi\endcsname{2.39}
\expandafter\def\csname sos@fast@M20@range\endcsname{2.22\resdash 2.39}
\expandafter\def\csname sos@fast@M20@goodmin\endcsname{2.17}
\expandafter\def\csname sos@fast@M20@goodmax\endcsname{2.45}
\expandafter\def\csname sos@fast@M20@sigPH19\endcsname{2.2}
\expandafter\def\csname sos@fast@M20@dirPH19\endcsname{above}
\expandafter\def\csname sos@both@M20@range\endcsname{2.19\resdash 2.39}
\expandafter\def\csname sos@both@M20@bestrange\endcsname{2.27\resdash 2.30}
\expandafter\def\csname sos@both@M20@sigPH19\endcsname{2.0\resdash 2.2}
\expandafter\def\csname sos@both@M20@dirPH19\endcsname{above}
\expandafter\def\csname sos@slow@M40@best\endcsname{4.00}
\expandafter\def\csname sos@slow@M40@bestmodel\endcsname{3.87}
\expandafter\def\csname sos@slow@M40@lo\endcsname{3.76}
\expandafter\def\csname sos@slow@M40@hi\endcsname{4.32}
\expandafter\def\csname sos@slow@M40@range\endcsname{3.76\resdash 4.32}
\expandafter\def\csname sos@slow@M40@goodmin\endcsname{3.54}
\expandafter\def\csname sos@slow@M40@goodmax\endcsname{4.43}
\expandafter\def\csname sos@slow@M40@sigW19\endcsname{0.3}
\expandafter\def\csname sos@slow@M40@dirW19\endcsname{below}
\expandafter\def\csname sos@fast@M40@best\endcsname{4.21}
\expandafter\def\csname sos@fast@M40@bestmodel\endcsname{4.11}
\expandafter\def\csname sos@fast@M40@lo\endcsname{3.96}
\expandafter\def\csname sos@fast@M40@hi\endcsname{4.48}
\expandafter\def\csname sos@fast@M40@range\endcsname{3.96\resdash 4.48}
\expandafter\def\csname sos@fast@M40@goodmin\endcsname{3.84}
\expandafter\def\csname sos@fast@M40@goodmax\endcsname{4.75}
\expandafter\def\csname sos@fast@M40@sigW19\endcsname{0.0}
\expandafter\def\csname sos@fast@M40@dirW19\endcsname{above}
\expandafter\def\csname sos@both@M40@range\endcsname{3.76\resdash 4.48}
\expandafter\def\csname sos@both@M40@bestrange\endcsname{4.00\resdash 4.21}
\expandafter\def\csname sos@both@M40@sigW19\endcsname{0.0\resdash 0.3}
\expandafter\def\csname sos@both@M40@dirW19\endcsname{on both sides of}
\expandafter\def\csname sos@slow@M200@best\endcsname{1.03}
\expandafter\def\csname sos@slow@M200@bestmodel\endcsname{0.95}
\expandafter\def\csname sos@slow@M200@lo\endcsname{0.88}
\expandafter\def\csname sos@slow@M200@hi\endcsname{1.25}
\expandafter\def\csname sos@slow@M200@range\endcsname{0.88\resdash 1.25}
\expandafter\def\csname sos@slow@M200@goodmin\endcsname{0.79}
\expandafter\def\csname sos@slow@M200@goodmax\endcsname{1.31}
\expandafter\def\csname sos@fast@M200@best\endcsname{1.26}
\expandafter\def\csname sos@fast@M200@bestmodel\endcsname{1.26}
\expandafter\def\csname sos@fast@M200@lo\endcsname{1.11}
\expandafter\def\csname sos@fast@M200@hi\endcsname{1.45}
\expandafter\def\csname sos@fast@M200@range\endcsname{1.11\resdash 1.45}
\expandafter\def\csname sos@fast@M200@goodmin\endcsname{0.99}
\expandafter\def\csname sos@fast@M200@goodmax\endcsname{1.74}
\expandafter\def\csname sos@both@M200@range\endcsname{0.88\resdash 1.45}
\expandafter\def\csname sos@both@M200@bestrange\endcsname{1.03\resdash 1.26}
\expandafter\def\csname sos@slow@vesc@best\endcsname{565}
\expandafter\def\csname sos@slow@vesc@bestmodel\endcsname{556}
\expandafter\def\csname sos@slow@vesc@lo\endcsname{545}
\expandafter\def\csname sos@slow@vesc@hi\endcsname{591}
\expandafter\def\csname sos@slow@vesc@range\endcsname{545\resdash 591}
\expandafter\def\csname sos@slow@vesc@goodmin\endcsname{530}
\expandafter\def\csname sos@slow@vesc@goodmax\endcsname{600}
\expandafter\def\csname sos@slow@vesc@sigD19\endcsname{1.6}
\expandafter\def\csname sos@slow@vesc@dirD19\endcsname{above}
\expandafter\def\csname sos@fast@vesc@best\endcsname{589}
\expandafter\def\csname sos@fast@vesc@bestmodel\endcsname{586}
\expandafter\def\csname sos@fast@vesc@lo\endcsname{570}
\expandafter\def\csname sos@fast@vesc@hi\endcsname{611}
\expandafter\def\csname sos@fast@vesc@range\endcsname{570\resdash 611}
\expandafter\def\csname sos@fast@vesc@goodmin\endcsname{558}
\expandafter\def\csname sos@fast@vesc@goodmax\endcsname{638}
\expandafter\def\csname sos@fast@vesc@sigD19\endcsname{2.5}
\expandafter\def\csname sos@fast@vesc@dirD19\endcsname{above}
\expandafter\def\csname sos@both@vesc@range\endcsname{545\resdash 611}
\expandafter\def\csname sos@both@vesc@bestrange\endcsname{565\resdash 589}
\expandafter\def\csname sos@both@vesc@sigD19\endcsname{1.6\resdash 2.5}
\expandafter\def\csname sos@both@vesc@dirD19\endcsname{above}
\expandafter\def\csname sos@both@model@disjoint\endcsname{$\Omega_{\rm b}$, $\phi_{\rm b}$, $f_{\rm LB}$}
\expandafter\def\csname sos@both@model@ndisjoint\endcsname{3}
\expandafter\def\csname sos@both@model@ndisjointword\endcsname{three}
\expandafter\def\csname sos@slowcheck@model@run\endcsname{dr4\_slow}
\expandafter\def\csname sos@slowcheck@model@n\endcsname{423}
\expandafter\def\csname sos@slowcheck@model@dtau\endcsname{1.7}
\expandafter\def\csname sos@slowcheck@model@dres\endcsname{0.39}
\expandafter\def\csname sos@slowcheck@omega@best\endcsname{33.5}
\expandafter\def\csname sos@slowcheck@phib@best\endcsname{31.2}
\expandafter\def\csname sos@slowcheck@Rbar@best\endcsname{3.58}
\expandafter\def\csname sos@slowcheck@fLB@best\endcsname{0.031}
\expandafter\def\csname sos@slowcheck@Mbox@best\endcsname{1.96}
\expandafter\def\csname sos@slowcheck@Rcr@best\endcsname{7.04}
\expandafter\def\csname sos@slowcheck@RcrRbar@best\endcsname{1.97}
\expandafter\def\csname sos@slowcheck@ROLR@best\endcsname{11.55}
\expandafter\def\csname sos@slowcheck@R0@best\endcsname{8.166}
\expandafter\def\csname sos@slowcheck@Usun@best\endcsname{10.2}
\expandafter\def\csname sos@slowcheck@Vsun@best\endcsname{11.8}
\expandafter\def\csname sos@slowcheck@Sigstar@best\endcsname{38.2}
\expandafter\def\csname sos@slowcheck@fthick@best\endcsname{0.12}
\expandafter\def\csname sos@slowcheck@fthicktot@best\endcsname{0.134}
\expandafter\def\csname sos@slowcheck@Rd@best\endcsname{2.43}
\expandafter\def\csname sos@slowcheck@RdRatio@best\endcsname{0.89}
\expandafter\def\csname sos@slowcheck@Rdthick@best\endcsname{2.15}
\expandafter\def\csname sos@slowcheck@hthin@best\endcsname{0.290}
\expandafter\def\csname sos@slowcheck@hthick@best\endcsname{1.26}
\expandafter\def\csname sos@slowcheck@rhoDM@best\endcsname{0.0104}
\expandafter\def\csname sos@slowcheck@rm2@best\endcsname{10.0}
\expandafter\def\csname sos@slowcheck@dplx@best\endcsname{\ensuremath{-0.0005}}
\expandafter\def\csname sos@slowcheck@ssig@best\endcsname{1.267}
\expandafter\def\csname sos@slowcheck@vc@best\endcsname{236.4}
\expandafter\def\csname sos@slowcheck@dvcdR@best\endcsname{\ensuremath{-0.36}}
\expandafter\def\csname sos@slowcheck@fdisc@best\endcsname{0.30}
\expandafter\def\csname sos@slowcheck@rho0@best\endcsname{0.117}
\expandafter\def\csname sos@slowcheck@Sig11@best\endcsname{71.6}
\expandafter\def\csname sos@slowcheck@M20@best\endcsname{2.12}
\expandafter\def\csname sos@slowcheck@M40@best\endcsname{3.59}
\expandafter\def\csname sos@slowcheck@M200@best\endcsname{0.84}
\expandafter\def\csname sos@slowcheck@vesc@best\endcsname{537}
\expandafter\def\csname sos@slowcheck@model@outside\endcsname{$\phi_{\rm b}$, \Rbar, $f_{\rm LB}$, $\Sigma_*$, $f_{\rm thick}$, $R_{\rm d}$, $R_{\rm d,thick}/R_{\rm d}$, $h_{\rm thin}$, $h_{\rm thick}$, $\rho_{\rm DM}$}
\expandafter\def\csname sos@slowcheck@model@noutside\endcsname{10}
\expandafter\def\csname sos@fastcheck@model@run\endcsname{dr4\_fast}
\expandafter\def\csname sos@fastcheck@model@n\endcsname{593}
\expandafter\def\csname sos@fastcheck@model@dtau\endcsname{1.2}
\expandafter\def\csname sos@fastcheck@model@dres\endcsname{0.26}
\expandafter\def\csname sos@fastcheck@omega@best\endcsname{48.2}
\expandafter\def\csname sos@fastcheck@phib@best\endcsname{32.5}
\expandafter\def\csname sos@fastcheck@Rbar@best\endcsname{3.70}
\expandafter\def\csname sos@fastcheck@fLB@best\endcsname{0.492}
\expandafter\def\csname sos@fastcheck@Mbox@best\endcsname{2.05}
\expandafter\def\csname sos@fastcheck@Rcr@best\endcsname{4.83}
\expandafter\def\csname sos@fastcheck@RcrRbar@best\endcsname{1.31}
\expandafter\def\csname sos@fastcheck@ROLR@best\endcsname{8.47}
\expandafter\def\csname sos@fastcheck@R0@best\endcsname{8.305}
\expandafter\def\csname sos@fastcheck@Usun@best\endcsname{9.9}
\expandafter\def\csname sos@fastcheck@Vsun@best\endcsname{12.4}
\expandafter\def\csname sos@fastcheck@Sigstar@best\endcsname{39.8}
\expandafter\def\csname sos@fastcheck@fthick@best\endcsname{0.17}
\expandafter\def\csname sos@fastcheck@fthicktot@best\endcsname{0.144}
\expandafter\def\csname sos@fastcheck@Rd@best\endcsname{2.28}
\expandafter\def\csname sos@fastcheck@RdRatio@best\endcsname{1.32}
\expandafter\def\csname sos@fastcheck@Rdthick@best\endcsname{3.02}
\expandafter\def\csname sos@fastcheck@hthin@best\endcsname{0.254}
\expandafter\def\csname sos@fastcheck@hthick@best\endcsname{1.13}
\expandafter\def\csname sos@fastcheck@rhoDM@best\endcsname{0.0110}
\expandafter\def\csname sos@fastcheck@rm2@best\endcsname{15.0}
\expandafter\def\csname sos@fastcheck@dplx@best\endcsname{0.0050}
\expandafter\def\csname sos@fastcheck@ssig@best\endcsname{1.141}
\expandafter\def\csname sos@fastcheck@vc@best\endcsname{240.0}
\expandafter\def\csname sos@fastcheck@dvcdR@best\endcsname{\ensuremath{-0.34}}
\expandafter\def\csname sos@fastcheck@fdisc@best\endcsname{0.31}
\expandafter\def\csname sos@fastcheck@rho0@best\endcsname{0.126}
\expandafter\def\csname sos@fastcheck@Sig11@best\endcsname{73.8}
\expandafter\def\csname sos@fastcheck@M20@best\endcsname{2.28}
\expandafter\def\csname sos@fastcheck@M40@best\endcsname{4.12}
\expandafter\def\csname sos@fastcheck@M200@best\endcsname{1.22}
\expandafter\def\csname sos@fastcheck@vesc@best\endcsname{585}
\expandafter\def\csname sos@fastcheck@model@outside\endcsname{$\phi_{\rm b}$, $f_{\rm LB}$, $R_0$, $\Sigma_*$, $R_{\rm d}$}
\expandafter\def\csname sos@fastcheck@model@noutside\endcsname{5}
\expandafter\def\csname sos@slow@model@atedge\endcsname{}
\expandafter\def\csname sos@slow@model@natedge\endcsname{0}
\expandafter\def\csname sos@fast@model@atedge\endcsname{}
\expandafter\def\csname sos@fast@model@natedge\endcsname{0}

\providecommand{\res}[3]{\ifcsname sos@#1@#2@#3\endcsname\csname sos@#1@#2@#3\endcsname\else\textbf{\textcolor{red}{[?#1:#2:#3]}}\fi}
\providecommand{\resdash}{\ifmmode\mbox{--}\else--\fi}
\expandafter\def\csname sos@design@slowmin@omega\endcsname{34.5}
\expandafter\def\csname sos@design@slowmin@dres\endcsname{2.15}
\expandafter\def\csname sos@design@slowmin@dresown\endcsname{1.21}
\expandafter\def\csname sos@design@slowmin@n\endcsname{225}
\expandafter\def\csname sos@design@slowmin@bandlo\endcsname{2.00}
\expandafter\def\csname sos@design@slowmin@bandhi\endcsname{2.34}
\expandafter\def\csname sos@design@slowmin@rv\endcsname{0.20}
\expandafter\def\csname sos@design@slowmin@pm\endcsname{0.51}
\expandafter\def\csname sos@design@slowmin@density\endcsname{0.12}
\expandafter\def\csname sos@design@slowmin@depth\endcsname{0.97}
\expandafter\def\csname sos@design@slowmin@depthsig\endcsname{14}
\expandafter\def\csname sos@design@fastmin@omega\endcsname{49.5}
\expandafter\def\csname sos@design@fastmin@dres\endcsname{1.81}
\expandafter\def\csname sos@design@fastmin@dresown\endcsname{0.88}
\expandafter\def\csname sos@design@fastmin@n\endcsname{136}
\expandafter\def\csname sos@design@fastmin@bandlo\endcsname{1.62}
\expandafter\def\csname sos@design@fastmin@bandhi\endcsname{2.09}
\expandafter\def\csname sos@design@fastmin@rv\endcsname{0.01}
\expandafter\def\csname sos@design@fastmin@pm\endcsname{0.00}
\expandafter\def\csname sos@design@fastmin@density\endcsname{0.48}
\expandafter\def\csname sos@design@fastmin@depth\endcsname{1.31}
\expandafter\def\csname sos@design@fastmin@depthsig\endcsname{18}
\expandafter\def\csname sos@design@saddle@omega\endcsname{39.5}
\expandafter\def\csname sos@design@saddle@dres\endcsname{3.12}
\expandafter\def\csname sos@design@saddle@dresown\endcsname{2.19}
\expandafter\def\csname sos@design@saddle@n\endcsname{233}
\expandafter\def\csname sos@design@saddle@bandlo\endcsname{3.02}
\expandafter\def\csname sos@design@saddle@bandhi\endcsname{3.25}
\expandafter\def\csname sos@design@saddle@rv\endcsname{0.61}
\expandafter\def\csname sos@design@saddle@pm\endcsname{0.86}
\expandafter\def\csname sos@design@saddle@density\endcsname{0.33}
\expandafter\def\csname sos@design@model@n\endcsname{1226}
\expandafter\def\csname sos@design@start@ntop\endcsname{20}
\expandafter\def\csname sos@design@start@ntopword\endcsname{20}
\expandafter\def\csname sos@design@start@omlo\endcsname{41.6}
\expandafter\def\csname sos@design@start@omhi\endcsname{43.4}
\expandafter\def\csname sos@design@start@nslowlo\endcsname{9}
\expandafter\def\csname sos@design@start@nslowhi\endcsname{10}
\expandafter\def\csname sos@design@start@bestlo\endcsname{43.4}
\expandafter\def\csname sos@design@start@besthi\endcsname{54.3}
\expandafter\def\csname sos@design@model@nruns\endcsname{5}
\expandafter\def\csname sos@design@model@nrunsword\endcsname{five}
\expandafter\def\csname sos@design@model@runs\endcsname{dr4\_full, dr4\_full2, dr4\_full3, dr4\_full4, dr4\_full5}
\expandafter\def\csname sos@design@model@best\endcsname{15.883}
\expandafter\def\csname sos@design@model@winmin\endcsname{99}
\expandafter\def\csname sos@design@model@winmax\endcsname{251}
\expandafter\def\csname sos@design@model@winminomega\endcsname{54.0}
\expandafter\def\csname sos@design@model@winmaxomega\endcsname{37.5}
\expandafter\def\csname sos@design@model@nmin\endcsname{20}
\expandafter\def\csname sos@design@model@kav\endcsname{10}
\expandafter\def\csname sos@design@model@noisemean\endcsname{0.07}
\expandafter\def\csname sos@design@model@k\endcsname{10}
\expandafter\def\csname sos@design@saddle@depth\endcsname{0.97\resdash 1.31}
\expandafter\def\csname sos@design@saddle@depthtau\endcsname{4}
\expandafter\def\csname sos@design@model@step\endcsname{0.5}
\expandafter\def\csname sos@design@model@stat\endcsname{10 best}
\expandafter\def\csname sos@design@model@half\endcsname{2}
\expandafter\def\csname sos@design@model@noise\endcsname{0.07}
\expandafter\def\csname sos@pooled@slowmin@omega\endcsname{35.2}
\expandafter\def\csname sos@pooled@slowmin@dres\endcsname{0.38}
\expandafter\def\csname sos@pooled@slowmin@dresown\endcsname{0.38}
\expandafter\def\csname sos@pooled@slowmin@n\endcsname{357}
\expandafter\def\csname sos@pooled@slowmin@bandlo\endcsname{0.35}
\expandafter\def\csname sos@pooled@slowmin@bandhi\endcsname{0.42}
\expandafter\def\csname sos@pooled@slowmin@rv\endcsname{0.13}
\expandafter\def\csname sos@pooled@slowmin@pm\endcsname{0.16}
\expandafter\def\csname sos@pooled@slowmin@density\endcsname{0.01}
\expandafter\def\csname sos@pooled@slowmin@depth\endcsname{1.70}
\expandafter\def\csname sos@pooled@slowmin@deepen\endcsname{1.9}
\expandafter\def\csname sos@pooled@fastmin@omega\endcsname{48.0}
\expandafter\def\csname sos@pooled@fastmin@dres\endcsname{0.35}
\expandafter\def\csname sos@pooled@fastmin@dresown\endcsname{0.35}
\expandafter\def\csname sos@pooled@fastmin@n\endcsname{330}
\expandafter\def\csname sos@pooled@fastmin@bandlo\endcsname{0.32}
\expandafter\def\csname sos@pooled@fastmin@bandhi\endcsname{0.39}
\expandafter\def\csname sos@pooled@fastmin@rv\endcsname{0.02}
\expandafter\def\csname sos@pooled@fastmin@pm\endcsname{0.02}
\expandafter\def\csname sos@pooled@fastmin@density\endcsname{0.23}
\expandafter\def\csname sos@pooled@fastmin@depth\endcsname{1.74}
\expandafter\def\csname sos@pooled@fastmin@deepen\endcsname{1.8}
\expandafter\def\csname sos@pooled@saddle@omega\endcsname{43.0}
\expandafter\def\csname sos@pooled@saddle@dres\endcsname{2.09}
\expandafter\def\csname sos@pooled@saddle@dresown\endcsname{2.09}
\expandafter\def\csname sos@pooled@saddle@n\endcsname{127}
\expandafter\def\csname sos@pooled@saddle@bandlo\endcsname{1.92}
\expandafter\def\csname sos@pooled@saddle@bandhi\endcsname{2.31}
\expandafter\def\csname sos@pooled@saddle@rv\endcsname{0.80}
\expandafter\def\csname sos@pooled@saddle@pm\endcsname{0.84}
\expandafter\def\csname sos@pooled@saddle@density\endcsname{0.37}
\expandafter\def\csname sos@pooled@model@n\endcsname{2593}
\expandafter\def\csname sos@pooled@model@best\endcsname{14.951}
\expandafter\def\csname sos@pooled@model@winmin\endcsname{20}
\expandafter\def\csname sos@pooled@model@winmax\endcsname{362}
\expandafter\def\csname sos@pooled@model@winminomega\endcsname{27.5}
\expandafter\def\csname sos@pooled@model@winmaxomega\endcsname{36.0}
\expandafter\def\csname sos@pooled@model@nmin\endcsname{20}
\expandafter\def\csname sos@pooled@model@kav\endcsname{16}
\expandafter\def\csname sos@pooled@model@noisemean\endcsname{0.06}
\expandafter\def\csname sos@pooled@saddle@depth\endcsname{1.70\resdash 1.74}
\expandafter\def\csname sos@pooled@saddle@depthtau\endcsname{8}
\expandafter\def\csname sos@pooled@model@step\endcsname{0.25}
\expandafter\def\csname sos@pooled@model@stat\endcsname{best 10\%}
\expandafter\def\csname sos@pooled@model@half\endcsname{1}
\expandafter\def\csname sos@best@slow@res\endcsname{15.087}
\expandafter\def\csname sos@best@slow@omega\endcsname{36.2}
\expandafter\def\csname sos@best@slow@Rcr\endcsname{6.54}
\expandafter\def\csname sos@best@slow@ROLR\endcsname{10.91}
\expandafter\def\csname sos@best@slow@R0\endcsname{8.179}
\expandafter\def\csname sos@best@slow@rv\endcsname{6.507}
\expandafter\def\csname sos@best@slow@pm\endcsname{7.880}
\expandafter\def\csname sos@best@slow@density\endcsname{0.700}
\expandafter\def\csname sos@best@slow@Rcrin\endcsname{1.6}
\expandafter\def\csname sos@best@slow@ROLRin\endcsname{\ensuremath{-2.7}}
\expandafter\def\csname sos@best@fast@res\endcsname{14.951}
\expandafter\def\csname sos@best@fast@omega\endcsname{49.7}
\expandafter\def\csname sos@best@fast@Rcr\endcsname{4.55}
\expandafter\def\csname sos@best@fast@ROLR\endcsname{8.11}
\expandafter\def\csname sos@best@fast@R0\endcsname{8.174}
\expandafter\def\csname sos@best@fast@rv\endcsname{6.276}
\expandafter\def\csname sos@best@fast@pm\endcsname{7.908}
\expandafter\def\csname sos@best@fast@density\endcsname{0.767}
\expandafter\def\csname sos@best@fast@Rcrin\endcsname{3.6}
\expandafter\def\csname sos@best@fast@ROLRin\endcsname{0.1}
\expandafter\def\csname sos@best@diff@res\endcsname{0.14}
\expandafter\def\csname sos@best@absdiff@res\endcsname{0.14}
\expandafter\def\csname sos@best@diff@rv\endcsname{0.23}
\expandafter\def\csname sos@best@absdiff@rv\endcsname{0.23}
\expandafter\def\csname sos@best@diff@pm\endcsname{\ensuremath{-0.03}}
\expandafter\def\csname sos@best@absdiff@pm\endcsname{0.03}
\expandafter\def\csname sos@best@diff@density\endcsname{\ensuremath{-0.07}}
\expandafter\def\csname sos@best@absdiff@density\endcsname{0.07}
\expandafter\def\csname sos@pooled@rcrat@30\endcsname{7.9}
\expandafter\def\csname sos@pooled@rcrat@35\endcsname{6.7}
\expandafter\def\csname sos@pooled@rcrat@40\endcsname{5.8}
\expandafter\def\csname sos@pooled@rcrat@45\endcsname{5.1}
\expandafter\def\csname sos@pooled@rcrat@50\endcsname{4.6}
\expandafter\def\csname sos@pooled@rcrat@55\endcsname{4.1}
\expandafter\def\csname sos@best@diff@restau\endcsname{0.6}

\begin{document}

\title{A joint dynamical solution for the Galactic potential, \\ bar pattern speed and solar parameters \\ from Gaia DR4}
\subtitle{}
\titlerunning{An orbit-superposition model of the Milky Way}

\author{Sergey Khoperskov\inst{1}, Georges Kordopatis\inst{2}, Glenn van de Ven\inst{3}, Matthias Steinmetz\inst{1}}
\authorrunning{S. Khoperskov,  et al.}
\institute{$^1$ Leibniz Institute for Astrophysics Potsdam (AIP), An der Sternwarte 16, D-14482 Potsdam, Germany \\ $^2$ Université Côte d'Azur, Observatoire de la Côte d'Azur, CNRS, Laboratoire Lagrange, Nice, France \\ $^3$ Department of Astrophysics, University of Vienna, Türkenschanzstrasse 17, 1180 Wien, Austria}


\abstract{
  We present a global, self-consistent Schwarzschild orbit-superposition model of the Milky Way fitted directly to the Gaia DR4 astrometry and radial velocity data. With orbits integrated in a barred potential, our approach predicts the counts in the proper-motion and line-of-sight-velocity space across the sky and as a function of parallax. Since stars of different magnitudes are treated as magnitude `flavours' of the same orbits, each with its own Gaia error kernels, no stellar population-dependent selection function is needed. Searching 16 parameters of the potential, the bar, the Sun and the astrometry, we place the Sun at 
  $\Ro=8.17^{+0.03}_{-0.05}$~kpc and find a flat rotation curve with $v_c=236.8\pm2.1$~\kms, a local stellar surface density of $30.5^{+5.4}_{-6.8}$~M$_\odot$\,pc$^{-2}$, a thin disc with a scale length of $2.11^{+0.10}_{-0.12}$~kpc, a local dark-matter density of $0.0117\pm0.0008$~M$_\odot$\,pc$^{-3}$~($0.44\pm0.03$~GeV\,cm$^{-3}$) and $(2.29\pm0.10)\times10^{11}$~M$_\odot$ within 20~kpc, with 68\% statistical intervals that include the difference between the two bar solutions described below. The one quantity that the data leave open is the pattern speed of the bar, for which a slow ($\Omb=35.4^{+1.8}_{-2.4}$~\kmskpc) and a fast ($48.2^{+2.3}_{-1.5}$~\kmskpc) solution fit equally well within the orbit-sampling noise. Since our model assumes a bar that rotates with a constant pattern speed, the coexistence of the two solutions may reflect the suggested deceleration of the Galactic bar, and models with a time-dependent pattern speed, fitted to the same Gaia DR4 data together with spectroscopic information, will help to establish whether the bar slows down gradually or changes its pattern speed in a sequence of rapid transitions driven by internal or external perturbations.
  }


\maketitle
\nolinenumbers
 
\section{Introduction}\label{sec:intro}

After several impactful data releases from the Gaia~(ESA) mission, the Milky Way galaxy seems to be rediscovered in many aspects. The disc has been found to be out of equilibrium \citep{2018Natur.561..360A, 2018MNRAS.479L.108K}, the halo is dominated by the debris of past mergers~\citep{2018MNRAS.478..611B, 2018Natur.563...85H, 2020ARA&A..58..205H} and in-situ material~\citep{2019A&A...632A...4D, 2020MNRAS.494.3880B}, the spiral structure progressively sharpens with better statistics and improvements in our methods~\citep{2020ApJ...900..186E, 2020A&A...634L...8K, 2021A&A...650A.112Z, 2021A&A...651A.104P, 2023A&A...674A..37G}. The Galaxy can be studied from its inner region to the outer halo, with a star-by-star approach~\citep[see][for a review]{2025NewAR.10001721H}. The recent Gaia DR4, with 66 months of data, will extend all of this. A joint solution for the density distribution inferred from the motion of hundreds of millions of stars was missing. This work aims to close this gap.

So far, many models of the Milky Way disc have been built~\citep[see][for a review]{2013A&ARv..21...61R}, including those based on previous Gaia data releases~\citep{2025NewAR.10001721H}. Population-synthesis models describe its present-day structure \citep{2001ApJ...556..181D, 2003A&A...409..523R, 2014A&A...564A.102C}. Distribution-function models based on actions fit the disc and halo kinematics in a self-consistent potential \citep{2012MNRAS.426.1328B, 2016ApJ...830...97T, 2023MNRAS.520.1832B, 2024MNRAS.527.1915B}, and applied to mono-abundance populations they measured the surface density and scale length of the disc and the dark-matter profile around the Sun~\citep{2013ApJ...779..115B}, while orbital torus imaging uses element abundances to map orbits and mass \citep{2021ApJ...910...17P}. Jeans anisotropic models \citep[JAM;][]{2020MNRAS.494.4819C}, which fit the mean velocities and the full velocity-dispersion tensor, have been applied to the Gaia and APOGEE kinematics of the disc \citep{2021ApJ...916..112N}. Made-to-measure models have been fitted to the bulge and bar \citep{2017MNRAS.465.1621P}. Each of these covers part of the Galaxy. Action-based models assume an axisymmetric potential, in which actions are conserved, so they cannot describe the bar region; the bar models, in turn, fit only the inner few kiloparsecs.

Orbit-superposition models \citep{1979ApJ...232..236S} can do this, because they need neither a parametrised distribution function nor axisymmetry. The potential is a trial: a library of orbits is integrated in it, and non-negative orbit weights are fitted to the data and to the stellar density implied by the potential. The potential parameters are searched in an outer loop. The method is standard for external galaxies, where it constrains stellar mass-to-light ratios, dark matter, bars and central black holes \citep[e.g.][]{1997ApJ...488..702R,2006MNRAS.366.1126C,2008MNRAS.385..647V,2015MNRAS.450.2842V,2020ApJ...889...39V}. The orbit-superposition models were applied to the Galactic bulge with pre-Gaia data \citep{1996MNRAS.283..149Z, 2000MNRAS.314..433H}. We recently adapted the method to the Milky Way~\citep{2025A&A...700A..90K, 2025A&A...700A..89K, 2025A&A...695A.220K, 2026A&A...706A.103R}, but there the potential was assumed fixed, and only the APOGEE stars were used to seed the orbit library, whose weights were fitted to the adopted 3D stellar density.

In this paper, we present the first self-consistent orbit-superposition model of the Milky Way in the Gaia era, fitted to the astrometric and radial-velocity DR4 data~(66 months of data; released 2 December 2026~\citep{2026arXiv261206191G}) across the Galaxy. In Section~\ref{sec:data} we provide the Gaia DR4 data selection. In Section~\ref{sec:model} we explain our orbit superposition model. In Section~\ref{sec:results} we demonstrate the main results. Finally, in Sects.~\ref{sec:discussion} and \ref{sec:conclusions} we discuss and summarise our findings.

\section{Data}\label{sec:data}

\subsection{Sample}\label{sec:sample}

The data come from the Gaia DR4 \texttt{gaia\_source} table~\citep{2026arXiv261206191G}, from which a single query selects the six-parameter single-star solutions of the core astrometric pipeline that are not flagged as unreliable~\citep{2026arXiv261203167H}, with a reliable $G$ magnitude and a parallax signal-to-noise ratio above about 5, and returns $273\,171\,344$ stars; the query, the individual cuts and the number of stars after each of them are given in Appendix~\ref{app:sample}. Each parallax is corrected for the tentative parallax bias of DR4, $\plx_{\rm c}=\plx-Z$ with $Z=$~\texttt{tentative\_parallax\_bias}~\citep{Lindegren2026}, and we keep the stars with $\plx_{\rm c}/\sigma_\plx>5$ and $0.1087\le\plx_{\rm c}<8$~mas, the range of the parallax shells (Sect.~\ref{sec:histograms}), while a residual offset $\Delta\plx$ is fitted on the model side. Spurious and blended solutions are removed by RUWE~$<1.15$ and by five quality cuts (A1--A5) on duplicated sources, double-peaked images, truncated or conflicting windows, the goodness of fit of the astrometric solution, and faint stars with $18\le G<20$ in the crowded inner plane ($|l|<30\degr$, $|b|<10\degr$), where the fraction of spurious parallaxes rises to about 2\%, and these cuts remove 9.5\% of the stars, mostly faint ones and those with close neighbours. A random sample of the same table with the same conditions except the parallax cut, $1.2\times10^7$ stars, is used to model the parallax selection (Sect.~\ref{sec:errmodel}), and every cut that involves neither the parallax nor the radial velocity is applied to it as well, while the cut in the inner plane depends only on position and magnitude and is therefore part of the selection that the model reproduces. A star keeps its radial velocity if $\sigma_{v_{\rm los}}<20$~\kms, if $G_{\rm RVS}^{\rm ext}\le15$ and if its velocity is not variable, and the stars that fail these conditions stay in the sample without a radial velocity, so that the final sample has $217\,919\,909$ stars, of which $48\,313\,274$ have a radial velocity.

\subsection{Measurement errors}\label{sec:errors}

\begin{figure*}[t]
\centering
\includegraphics[width=\textwidth]{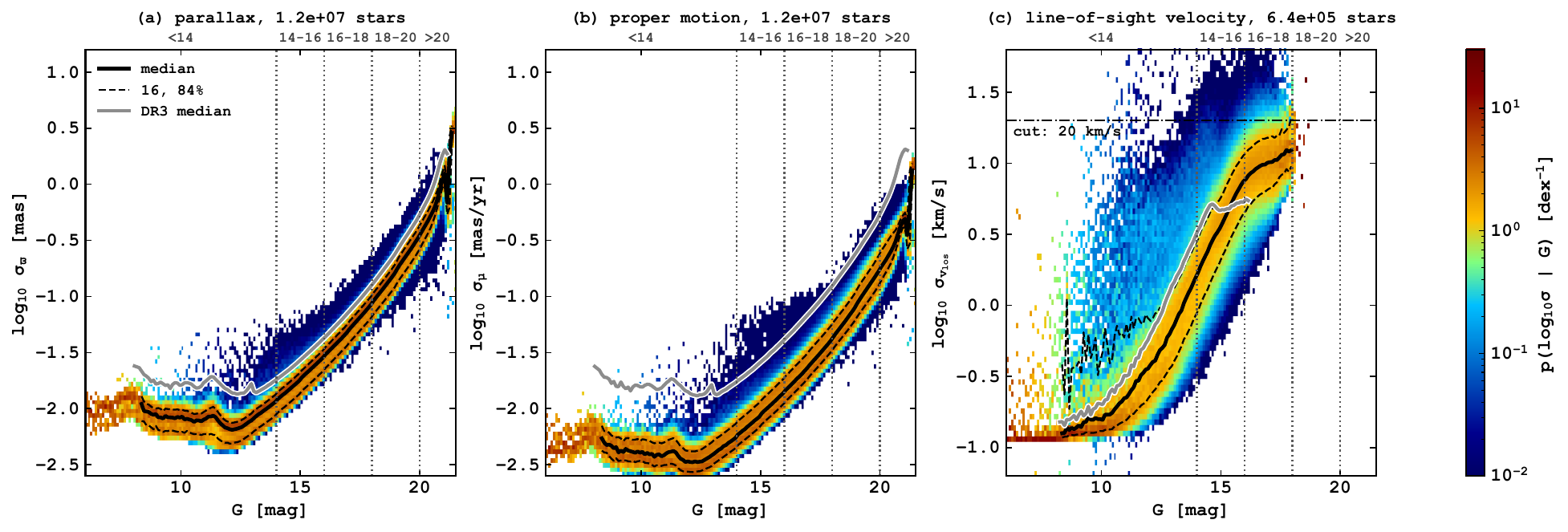}
\caption{Gaia DR4 errors against magnitude, from the random sample of Sect.~\ref{sec:sample} ($1.2\times10^7$ sources with ${\rm RUWE}<1.15$ and no parallax cut, before the cuts A1--A5; $6.4\times10^5$ of them with radial velocities): parallax (a), proper-motion (b) and line-of-sight velocity (c) errors against $G$. Colours give the distribution of $\log_{10}\sigma$ in each magnitude bin; black lines are its median (solid) and 16th and 84th percentiles (dashed). Grey line: the median in Gaia DR3, from a random sample of similar size with the same cut, ${\rm RUWE}<1.15$. Dotted vertical lines: edges of the five magnitude flavours (Sect.~\ref{sec:flavours}), labelled at the top. Dash-dotted line in (c): the cut $\sigma_{v_{\rm los}}=20$~km\,s$^{-1}$. Proper-motion errors are the quadratic mean of the two components, $\sigma_\mu=[(\sigma^2_{\mu_{\alpha*}}+\sigma^2_{\mu_\delta})/2]^{1/2}$; see also \citet{2026arXiv261206191G}, their Fig.~5.}\label{fig:errors}
\end{figure*}

Figure~\ref{fig:errors} shows the measurement errors against $G$ in the random sample without the parallax cut (Sect.~\ref{sec:sample}). The parallax and proper-motion errors are almost constant at $G\lesssim13$, at about 0.008~mas and 0.004~mas\,yr$^{-1}$, and grow steeply towards fainter stars: the medians are 0.03~mas and 0.015~mas\,yr$^{-1}$ at $G=16$, 0.09 and 0.04 at $G=18$, and 0.36 and 0.18 at $G=20$. At a given magnitude, they scatter by only about 0.1~dex (16th to 84th percentile), so the magnitude alone fixes the error of a star to within about 25\%; this is the basis of the error model (Sect.~\ref{sec:errmodel}). Radial velocities are available for nearly all stars with $G<15$ and for half of those at $G=16$. Their errors grow from 0.1--0.2~\kms\ at $G\lesssim10$ to 1.7~\kms\ at $G=14$ and 8--10~\kms\ at $G=16$--17; the cut R1 removes the faintest of them.

\subsection{Velocity distributions across magnitudes}\label{sec:magkin}

\begin{figure*}[t]
\centering
\includegraphics[width=0.9\textwidth]{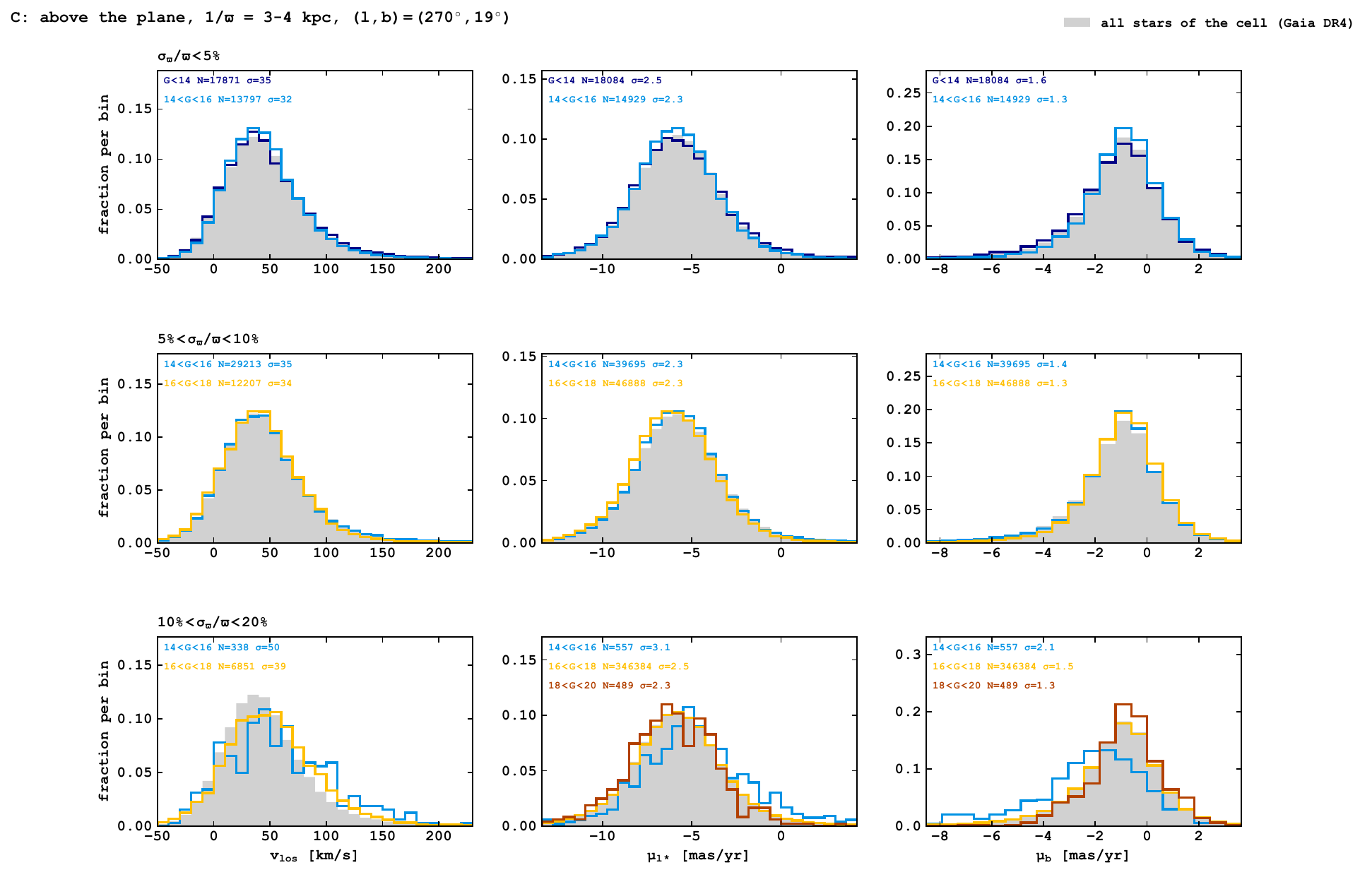}
\caption{Kinematics against magnitude in a cell C at $1/\plx=3$--4~kpc, $(l,b)=(270\degr,19\degr)$~(see Fig.~\ref{sec:app_ab} with other examples). Distributions of $v_{\rm los}$, $\mu_{l*}$ and $\mu_b$ (columns) for each magnitude flavour (coloured lines), in three ranges of the fractional parallax error inside the survey cut (rows): $\sigma_\plx/\plx<5\%$, 5--10\% and 10--20\%. A flavour appears only in the ranges that its parallaxes, including their errors, reach at this distance. Grey: all stars of the cell. Histograms are normalised per flavour; bins of 10~\kms\ in $v_{\rm los}$ and of 10~\kms\ at the cell's reference parallax in proper motion. Each panel gives the number of stars and the dispersion $\sigma$ (half the 16--84\% range) of each flavour.}
\label{fig:plxcutABC}
\end{figure*}

The model assumes that, at a given position, the true velocity distribution of the stars does not depend on their magnitude: stars of different magnitudes at the same place trace the same orbits and differ only in how precisely Gaia measures them (Fig.~\ref{fig:errors}; Sect.~\ref{sec:errmodel}). The observed distributions of the magnitude flavours~(Sect.~\ref{sec:flavours}) in one cell can still differ, because each flavour has its own errors. Figure~\ref{fig:plxcutABC} separates the two effects. It shows the distributions of each flavour in one fit cell in three ranges of the fractional parallax error, $\sigma_\plx/\plx$, so that flavours can be compared at the same error.

The errors change the observed distributions almost only through the parallax. The proper-motion errors are negligible: for the stars that pass the cut $\plx/\sigma_\plx>5$, $4.74\,\sigma_\mu/\plx$ is 0.3~\kms\ on average and below 0.6~\kms\ for 99\% of them, much smaller than the 20~\kms\ bin size. The parallax errors instead mix distances: the stars observed in the parallax range of a cell come from a range of true distances that widens with $\sigma_\plx/\plx$. Since the proper motion of a star scales with its inverse distance, and the mean velocity changes along the line of sight, the observed distributions broaden as the fractional parallax error grows. In Fig.~\ref{fig:plxcutABC}, the dispersion of the flavour $16<G<18$ grows from 2.3 to 2.5~mas\,yr$^{-1}$ in $\mu_{l*}$, from 1.3 to 1.5~mas\,yr$^{-1}$ in $\mu_b$, and from 34 to 39~\kms\ in $v_{\rm los}$, between the ranges 5--10\% and 10--20\%.

At the same fractional parallax error, the flavours agree. In the range 5--10\%, which holds most stars of the flavours $14<G<16$ and $16<G<18$, their histograms are nearly identical, with dispersions of 35 and 34~\kms\ in $v_{\rm los}$, 2.3 and 2.3~mas\,yr$^{-1}$ in $\mu_{l*}$ and 1.4 and 1.3~mas\,yr$^{-1}$ in $\mu_b$. In the most precise range, the flavours $G<14$ and $14<G<16$ agree to within 10\% in $v_{\rm los}$ and $\mu_{l*}$; the brightest stars are somewhat broader in $\mu_b$ (1.6 against 1.3~mas\,yr$^{-1}$). The differences between the flavours in a cell therefore come from their parallax errors, which the model follows for each flavour through its parallax kernel (Sect.~\ref{sec:operators}), and not from their kinematics. The cells A and B, and the other cells we inspected, show the same behaviour~(see Appendix~\ref{sec:app_ab}).

\subsection{Velocity histograms}\label{sec:histograms}

The model is compared with the data in the space where Gaia measures them. The stars are binned into 519 fit cells in parallax and position on the sky: ten shells in $\plx_{\rm c}$ between 8 and 0.1087~mas (0.125--9.2~kpc), each divided into HEALPix pixels that are split, starting from $N_{\rm side}=1$, into the four pixels of the next level ($N_{\rm side}$ doubled) for as long as each of the four keeps at least 45\,000 stars with radial velocities. Each cell has two velocity histograms: the \textit{rv plane}, $(v_{\rm los},\mu_{l*})$, of the stars with radial velocities, and the \textit{pm plane}, $(\mu_{l*},\mu_b)$, of all stars. Each plane has $30\times30$ bins of 20~\kms\ over a window of $\pm300$~\kms\ centred on the mean velocity of the cell's stars, plus one bin for the stars outside the window (0.6\% of the stars in the rv planes, 0.1\% in the pm planes). Proper motions are binned at the reference parallax of the cell, $\plx_{\rm ref}$, the geometric centre of its parallax range, so that a 20~\kms\ bin is $20\,\plx_{\rm ref}/4.74$~mas\,yr$^{-1}$ wide; the parallax of an individual star is never used to turn its proper motion into a velocity. In total there are $2\times519\times901$ bins, holding $6.0\times10^7$ stars in the rv planes and $2.4\times10^8$ in the pm planes, from $3.5\times10^3$ to $3.7\times10^6$ stars per cell.

\begin{figure*}[t]
\centering
\includegraphics[width=0.8\textwidth]{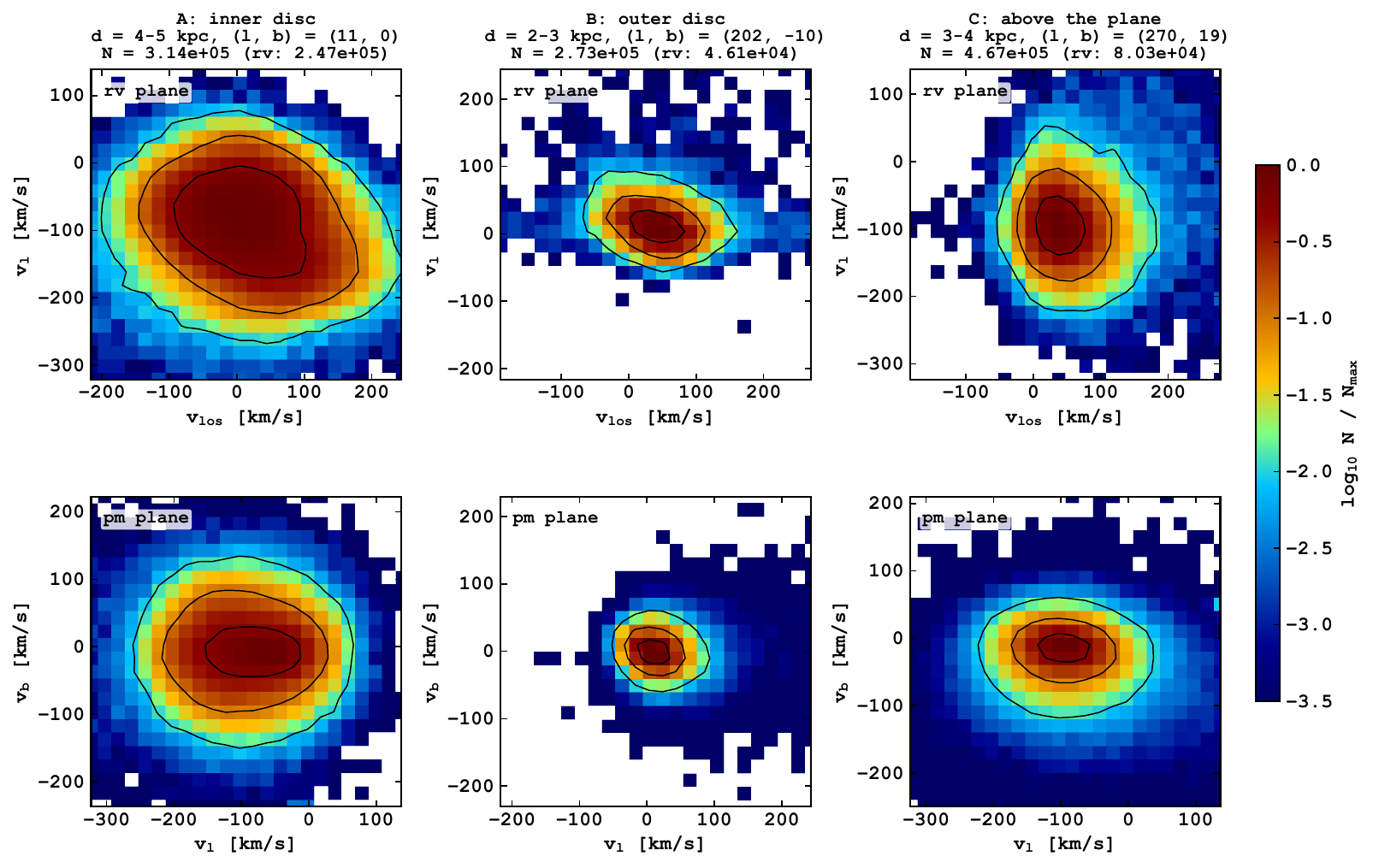}
\caption{Observed velocity distributions in three fit cells: A (inner disc, $1/\plx=4$--5~kpc, $(l,b)=(11\degr,0\degr)$), B (outer disc, 2--3~kpc, $(202\degr,-10\degr)$) and C (above the plane, 3--4~kpc, $(270\degr,19\degr)$). Top: rv plane $(v_{\rm los},v_l)$, stars with radial velocities; bottom: pm plane $(v_l,v_b)$, all stars. Velocities are heliocentric; proper motions are converted at the cell's reference parallax, $v=4.74\,\mu/\plx_{\rm ref}$. Colours show $\log_{10}$ of the counts relative to the peak of each panel; contours mark 1, 10 and 50\% of the peak. The titles give the number of stars in each cell, in total and with radial velocities.}
\label{fig:vdist}
\end{figure*}

Figure~\ref{fig:vdist} shows both planes in three cells. The distributions differ in width, orientation and mean. The inner-disc cell A is broad in both planes, the outer-disc cell B is narrow and slightly tilted in the rv plane, and cell C, above the midplane towards $l=270\degr$, is offset by about $-100$~\kms\ in $v_l$ by the reflex of the solar motion and is broader in $v_b$ than cell B. In all three, the wings reach three orders of magnitude below the peak.

These histograms are the kinematic domain of this work. They are fitted as counts (Sect.~\ref{sec:fit}) and are never deconvolved: the model predicts the counts in every bin by passing its orbits through the errors of each magnitude flavour (Sect.~\ref{sec:operators}), and every comparison between model and data is made in this space.

\section{Model}\label{sec:model}

\subsection{Overview}\label{sec:overview}

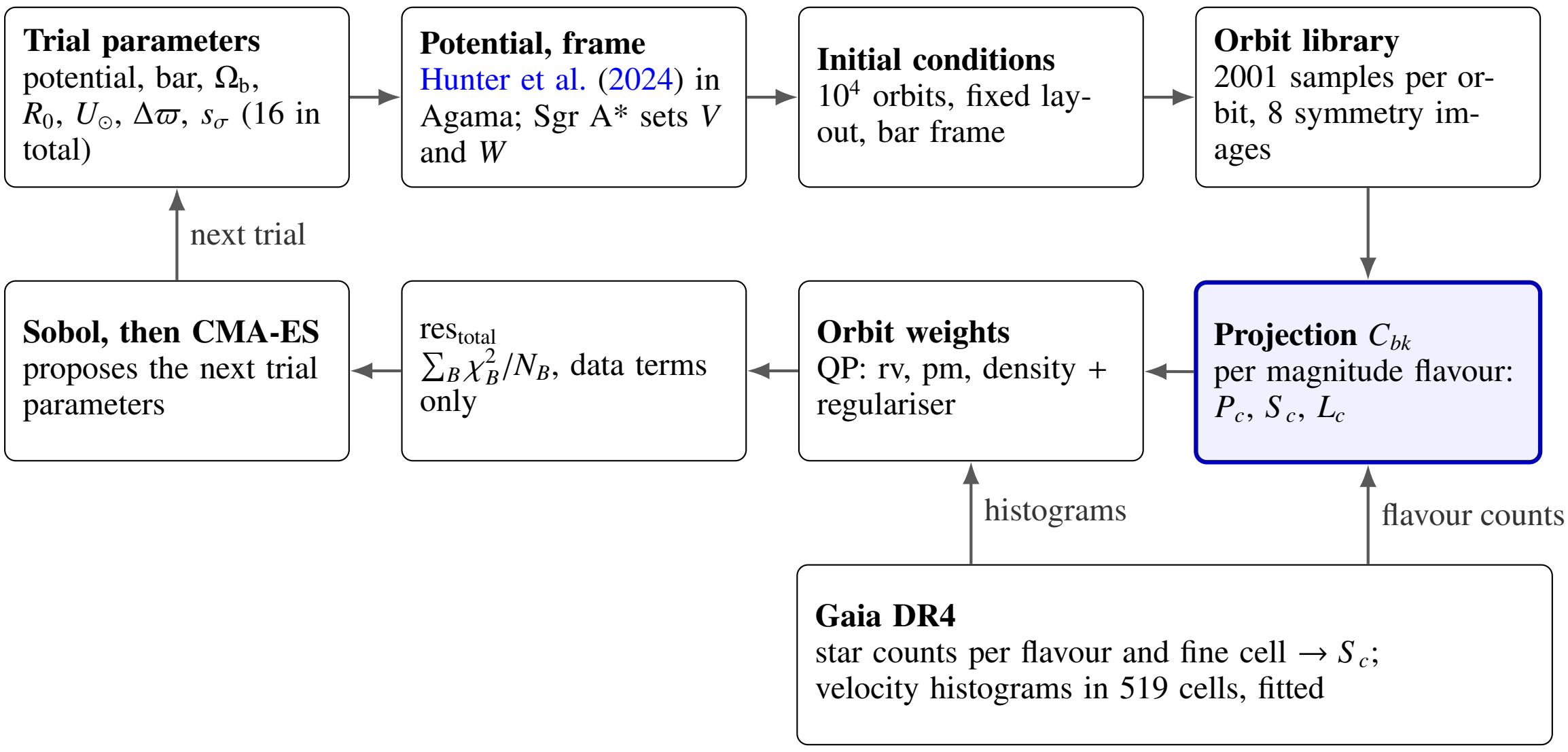
\begin{figure*}
\centering
\begin{tikzpicture}[
  box/.style={draw, rounded corners=3pt, align=left, text width=3.0cm, minimum height=1.75cm, font=\small, inner sep=5pt},
  key/.style={box, draw=blue!70!black, very thick, fill=blue!6},
  arr/.style={-{Latex[length=2.2mm]}, thick, gray!70!black},
  lbl/.style={font=\footnotesize, text=gray!40!black}
]
\node[box] (par) {\textbf{Trial parameters}\\ potential, bar, \Omb,\\ \Ro, \Usun, $\Delta\plx$, $s_\sigma$ (16 in total)};
\node[box, right=0.5cm of par] (pot) {\textbf{Potential, frame}\\ \citet{2024A&A...692A.216H} in Agama; Sgr~A* sets $V$ and $W$};
\node[box, right=0.5cm of pot] (ics) {\textbf{Initial conditions}\\ $10^4$ orbits, fixed layout, bar frame};
\node[box, right=0.5cm of ics] (lib) {\textbf{Orbit library}\\ 2001 samples per orbit, 8 symmetry images};
\node[key, below=0.9cm of lib] (ops) {\textbf{Projection $C_{bk}$}\\ per magnitude flavour: $P_c$, $S_c$, $L_c$};
\node[box, below=0.9cm of ics] (fit) {\textbf{Orbit weights}\\ QP: rv, pm, density + regulariser};
\node[box, below=0.9cm of pot] (obj) {\textbf{\restot}\\ $\sum_B \chi^2_B/N_B$, data terms only};
\node[box, below=0.9cm of par] (cma) {\textbf{Sobol, then CMA-ES}\\ proposes the next trial parameters};
\node[box, below=1.0cm of fit.south east, anchor=north, text width=7.0cm, xshift=0.3cm] (gaia) {\textbf{Gaia DR4}\\ star counts per flavour and fine cell $\to S_c$;\\ velocity histograms in 519 cells, fitted};
\draw[arr] (par) -- (pot);
\draw[arr] (pot) -- (ics);
\draw[arr] (ics) -- (lib);
\draw[arr] (lib) -- (ops);
\draw[arr] (ops) -- (fit);
\draw[arr] (fit) -- (obj);
\draw[arr] (obj) -- (cma);
\draw[arr] (cma) -- node[lbl, right] {next trial} (par);
\draw[arr] (gaia.north -| fit) -- node[lbl, right] {histograms} (fit);
\draw[arr] (gaia.north -| ops) -- node[lbl, right] {flavour counts} (ops);
\end{tikzpicture}
\caption{One trial of the SOS model and the outer loop. Gaia data enter twice: the star counts of each magnitude flavour set the mass-to-counts weights $S_c$ (Sect.~\ref{sec:errmodel}), and the velocity histograms are fitted. The highlighted projection step is where the selection function cancels.}
\label{fig:pipeline}
\end{figure*}

Each trial model is one point in a space of 16 parameters (Table~\ref{tab:priors}): 12 for the potential and the bar, 2 for the position and motion of the Sun, and 2 for the Gaia astrometry. For each trial, we
(i) build the potential and the solar frame;
(ii) draw $10^4$ orbit initial conditions in the bar frame;
(iii) integrate the orbits in the frame rotating with the bar and record where each orbit spends its time, on a density grid in the bar frame and in true phase space seen from the Sun;
(iv) project every orbit into the velocity histograms of Sect.~\ref{sec:histograms}, through the errors of each magnitude flavour (Sects.~\ref{sec:errmodel} and \ref{sec:operators});
(v) fit non-negative orbit weights to the histograms and to the trial's own stellar density (Sect.~\ref{sec:fit}). The quality of this fit is the objective of an outer search over the 16 parameters. Figure~\ref{fig:pipeline} shows the loop. Gaia data enter this loop in two places: the star counts of each magnitude flavour set how many observed stars an orbit of unit mass produces in each cell (step iv), and the velocity histograms are the data to which the orbit weights are fitted (step v).

\textit{Potential.} We use the \citet[][H24]{2024A&A...692A.216H} parameterisation of the potential, as it includes all the main Milky Way components, and has become widely used in the community, thanks to its integration in Agama \citep{2019MNRAS.482.1525V}.  Its components are a central black hole, a nuclear star cluster and a nuclear stellar disc; an X-shaped bar and a long bar, from the analytic fit by \citet{2022MNRAS.514L...1S} to the made-to-measure model of \citet{2017MNRAS.465.1621P}; thin and thick stellar discs, exponential in radius and height, with a central hole where the bar takes over; atomic and molecular gas discs; and an Einasto dark halo. We keep the nuclear components, the gas discs, the X-shaped bar and the Einasto index, $n=5.87$, of H24, and rescale the rest. The halo has two free parameters: its density in the plane at the reference radius $R_{\rm ref}=8.2$~kpc, and the radius $r_{-2}$ where its logarithmic density slope is $-2$; it is spherical. The discs have six parameters: their total surface density at $R_{\rm ref}$, the thick-disc fraction, the thin-disc scale length, the ratio of the thick- to thin-disc scale lengths, and the two scale heights. The long bar has a mass factor $f_{\rm LB}$ and a length factor $s_{\rm LB}$, which stretches it in the plane while keeping the mass fixed. The bar half-length is $\Rbar=5\,s_{\rm LB}$~kpc, so that $s_{\rm LB}=1$ gives the 5~kpc of \citet{2015MNRAS.450.4050W}, and the hole in the discs, 2.7~kpc in H24, grows in proportion. The bar angle $\phi_{\rm b}$, measured from the Sun--Galactic centre line, and the pattern speed \Omb\ complete the set. The potential rotates rigidly at \Omb; since the orbits are computed in the bar frame, $\phi_{\rm b}$ enters only the projection into the observables. The densities are defined at the fixed $R_{\rm ref}$ rather than at the fitted \Ro, so that a change of \Ro\ moves the observer without rescaling the Galaxy.

\textit{Sun and astrometry.} The Sun lies at a distance \Ro\ from the Galactic centre and $z_\odot=20.8$~pc above the plan, and moves with $(\Usun,\Vtot,\Wsun)$ relative to the Galactic rest frame. Only \Ro\ and \Usun\ are free; \Vtot\ and \Wsun\ follow from the proper motion of Sgr~A* \citep{2020ApJ...892...39R},
\begin{equation}
\Vtot = 4.74047\,\mu_{l,{\rm Sgr\,A^*}}\,\Ro, \qquad \Wsun = 4.74047\,\mu_{b,{\rm Sgr\,A^*}}\,\Ro ,
\label{eq:sgra}
\end{equation}
which gives $\Vtot=249.2$~\kms\ at $\Ro=8.2$~kpc. The two astrometric parameters are a residual parallax offset $\Delta\plx$, applied on the model side on top of the per-source correction of Sect.~\ref{sec:sample}, and a factor $s_\sigma$ that scales the catalogue parallax errors (Sect.~\ref{sec:operators}).

\textit{Orbit library.} The $10^4$ initial conditions are drawn in the bar frame with the same layout for every trial~(we test the resolution of the library in Appendix~\ref{app:hd}.): 2100 come from 15 shells of Jacobi energy in the bar region, with zero-velocity radii of 0.5--4.5~kpc and both senses of rotation, sampled as in \citet{2008MNRAS.385..647V}; shells above $0.95\,\Rcr$ are dropped. 80 come from 8 shells at 7--40~kpc for the halo. 800 are seeded by Gaia stars with $|\vec v-v_c\,\vec e_\phi|>180$~\kms, for hot orbits, and 648 are near-circular orbits, in the plane at 21 radii from 0.3 to 20~kpc and around corotation and the Lagrange points L4 and L5. The remaining $\approx6400$, the disc part, are seeded by Gaia stars with radial velocities, moved to five bar-frame azimuths (the Sun's, and 0, 45, 67.5 and $90\degr$ from the bar's major axis) and stratified in guiding radius $R_c(E)\ge3$~kpc and in the radial and vertical action fractions. The orbits are integrated with Agama in the rotating frame, for 50 circular periods and at least 3 drift periods relative to the bar, within 1--35~Gyr, and stored at 2001 equally spaced times. Each sample is replicated into eight by the symmetries of the potential: rotation by $\pi$ about the $z$ axis, reflection in the bar's major axis combined with time reversal, and reflection in the plane. For each orbit we store the fraction of its time in each cell of a folded bar-frame density grid ($R<30$~kpc in 32 logarithmic bins, 8 azimuth bins, $|z|<3$~kpc in 10 bins; 2560 cells), and its occupancy of a true-space grid in the solar frame: HEALPix $N_{\rm side}=16$ pixels, true-parallax bins of $\Delta\ln\plx=0.01$ from 0.05 to 100~mas, and bins of 2.5~\kms\ in $(v_{\rm los},v_l,v_b)$.

\begin{table*}
\caption{Free parameters and their priors.}
\label{tab:priors}
\centering
\small
\begin{tabular}{l l l l}
\hline\hline
Parameter & Description & H24 & Initial Range \\
\hline
\multicolumn{4}{l}{\textit{Dark halo}} \\
$\rho_{\rm DM}(R_{\rm ref})$ & dark-matter density in the plane at $R_{\rm ref}$ [M$_\odot$\,pc$^{-3}$] & 0.0082 & 0.006--0.017 (log) \\
$r_{-2}$ & radius where the logarithmic density slope is $-2$ [kpc] & 16.4 & 4--30 (log) \\
\multicolumn{4}{l}{\textit{Stellar discs}} \\
$\Sigma_\star(R_{\rm ref})$ & thin- plus thick-disc surface density at $R_{\rm ref}$ [M$_\odot$\,pc$^{-2}$] & 50.4 & 15--53 \\
$f_{\rm thick}$ & thick-disc fraction of $\Sigma_\star(R_{\rm ref})$ & 0.68 & 0.02--0.7 \\
$R_{\rm d}$ & thin-disc scale length [kpc] & 2.0 & 1.7--2.8 \\
$R_{\rm d,thick}/R_{\rm d}$ & ratio of the thick- to thin-disc scale lengths & 1.4 & 0.6--2.0 \\
$h_{\rm thin}$ & thin-disc scale height [kpc] & 0.30 & 0.20--0.40 \\
$h_{\rm thick}$ & thick-disc scale height [kpc] & 0.90 & 0.60--1.40 \\
\multicolumn{4}{l}{\textit{Bar}} \\
$f_{\rm LB}$ & long-bar mass, in units of H24 & 1 & 0.003--1 (log) \\
$s_{\rm LB}$ & long-bar length factor; $\Rbar=5\,s_{\rm LB}$~kpc & 1 & 0.5--1.2 \\
$\phi_{\rm b}$ & bar angle from the Sun--Galactic centre line [deg] & 25.2 & 20--35 \\
\Omb & pattern speed [\kmskpc] & 37.5 & 28--56 \\
\multicolumn{4}{l}{\textit{Sun}} \\
\Ro & Sun--Galactic centre distance [kpc] & -- & 8.12--8.35 \\
\Usun & solar velocity towards the Galactic centre [\kms] & -- & 5--16 \\
\multicolumn{4}{l}{\textit{Astrometry}} \\
$\Delta\plx$ & residual parallax offset [mas] & -- & $-0.03$ to 0.03 \\
$s_\sigma$ & scale factor of the parallax errors & -- & 1.0--1.5 \\
\hline
\end{tabular}
\tablefoot{Adopted parameters of the orbit superposition model. The H24 model parameters are given for reference, \citet{2024A&A...692A.216H}. Priors are uniform in the parameter, or in its logarithm where marked. Fixed: the central black hole ($4.1\times10^6$~M$_\odot$), nuclear star cluster ($6.1\times10^7$~M$_\odot$), nuclear stellar disc, gas discs and X-shaped bar of H24; the Einasto index $n=5.87$; the halo axis ratio $q=1$; $R_{\rm ref}=8.2$~kpc; $z_\odot=20.8$~pc; and the proper motion of Sgr~A*, which sets \Vtot\ and \Wsun\ from \Ro\ (Eq.~\ref{eq:sgra}).}
\end{table*}

\subsection{Orbit flavours and key assumptions}\label{sec:errmodel}

Our model contains no model of stellar populations: no isochrones, no luminosity function, no extinction map and no model of the Gaia selection function. We rely on the empirically motivated assumption that the magnitude of a star matters only for how precisely Gaia measures it. 

Since the magnitude of a star fixes its errors to within about 25\%, we divide the stars into five ranges in $G$, with edges at 14, 16, 18 and 20~mag (dotted lines in Fig.~\ref{fig:errors}), and call each range a magnitude flavour, labelled $c=1,\dots,5$ from the brightest. Here the five flavours are the same stars on the same orbits, which differ only in how precisely Gaia measures them, so that each flavour has its own distributions of parallax and velocity errors, its error kernels (Sect.~\ref{sec:operators}), but no kinematics of its own (Sect.~\ref{sec:magkin}). In the model, every orbit therefore carries all five flavours at once, in the proportions in which Gaia observes them at each position, and the faint flavours, whose parallax errors are larger, see the same orbit only out to smaller distances (Fig.~\ref{fig:psforbit}).\label{sec:flavours}

Therefore, the model rests on one assumption with two parts:
\begin{enumerate}
\item[(A)] the Gaia errors of a star, $\sigma_\varpi$, $\sigma_\mu$ and $\sigma_{v_{\rm los}}$, are set by its apparent magnitude and its position on the sky, not by its distance; only the fractional parallax error $\sigma_\varpi/\varpi$ grows with distance, and this is what the parallax kernels follow (Sect.~\ref{sec:operators});
\item[(B)] at a given position, the true velocity distribution of the stars does not depend on their magnitude.
\end{enumerate}
To some extent, part (A) is a property of Gaia (Fig.~\ref{fig:errors}), while part (B) is a property of the Galaxy; at the same fractional parallax error, the magnitude flavours have the same observed distributions. Together they mean that stars of different magnitudes at the same position trace the same orbits, seen with different errors. We therefore treat the five magnitude flavours as tracers of the same orbits, one population that differs from the others only in its errors.

Each flavour $c$ (Sect.~\ref{sec:flavours}) has its own error kernels, measured from Gaia:
\begin{itemize}
\item \textit{Parallax errors.} For each flavour and each HEALPix $N_{\rm side}=2$ pixel $p$, the distribution of $\sigma_\plx$ is stored as 8 equal-probability quantiles, $\sigma_{c,q}(p)$. They are measured on the random sample without the parallax cut (Sect.~\ref{sec:sample}), so they include the stars that fail $\plx_{\rm c}/\sigma_\plx>5$; the model applies this cut itself (Eq.~\ref{eq:psf}). 
\item \textit{Proper-motion and line-of-sight velocity errors.} For each flavour and fine cell $j$ (HEALPix $N_{\rm side}=8$ pixels times four parallax sub-bins per shell), $\sigma_{\mu,c}(j)$ and $\sigma_{v,c}(j)$ are the root-mean-square measured errors of the fitted stars in that cell.
\end{itemize}

The mixture of flavours is neither a free parameter nor a property of an orbit. It is taken from the Gaia counts at each observed position. In fine cell $j$, flavour $c$ receives the weight
\begin{equation}
S^s_c(j) = \frac{N^s_c(j)}{M_c(j)}, \qquad M_c(j) = \sum_{e}\, \rho_\star(e)\,V(e)\,P_c(j\mid\plx_e,p_e),
\label{eq:flavourweight}
\end{equation}
where $N^s_c(j)$ is the number of Gaia stars of flavour $c$ in cell $j$ in sample $s$ (all stars for the pm plane, stars with radial velocities for the rv plane), and $M_c(j)$ is the trial's stellar mass, $\rho_\star V$ summed over true-space volume elements $e$, carried into cell $j$ through the parallax kernel of flavour $c$ (Eq.~\ref{eq:psf}). $S^s_c$ thus converts solar masses into Gaia stars of flavour $c$. An orbit passing through cell $j$ is split over the flavours in these proportions, so an orbit running from the bulge to the Sun has a different flavour mixture at every point. Three properties follow:
\begin{enumerate}
\item If the orbit weights rebuild the trial's stellar density, the model predicts exactly the observed number of stars of each flavour in every fine cell. The counts then carry no information about the orbits; what is fitted is the velocity distribution at each position, with the errors of the stars actually observed there.
\item Everything that sets how many stars of each flavour Gaia sees at a position cancels: the luminosity function, extinction, crowding, the scanning law, and the selection of the radial-velocity sample, which has its own counts $N^{\rm rv}_c$.
\item The parallax cut is not a selection to be corrected for. It is part of the flavour kernels, so the faint flavours, which lose more stars to it, receive correspondingly larger weights $S_c$.
\end{enumerate}
Since the errors of the fitted stars are small compared with the velocity bins, a different mixture changes the predicted histograms mainly through the parallax kernel. The adopted approach, hence, allows us to avoid dealing with the stellar population parameters or the choice of the tracer population, while naturally incorporating a direct match to the Gaia observations.

\subsection{Observation operators}\label{sec:operators}

The operator $C_{bk}$ gives the expected number of Gaia stars in histogram bin $b$ per unit mass on orbit $k$. An entry $e$ of the orbit's true-space grid has true parallax $\plx_e$, sky pixel $p_e$ and true heliocentric velocity $\vec v_e$, and orbit $k$ spends a fraction $f_k(e)$ of its time there. For each magnitude flavour, the entry passes through three steps.

\begin{figure*}[t]
\centering
\includegraphics[width=0.8\textwidth]{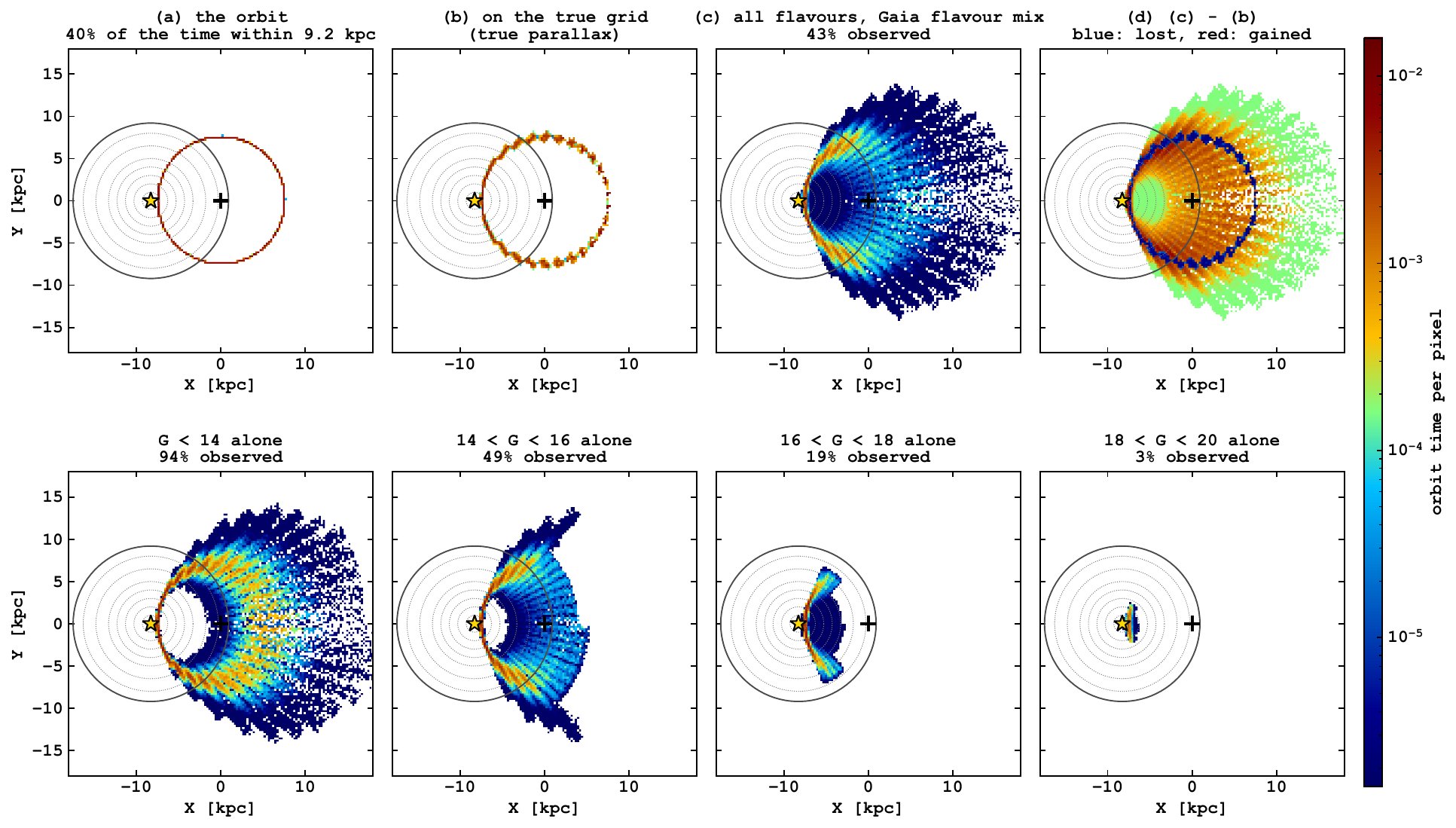}
\caption{One example circular orbit through the parallax kernels of the magnitude flavours, shown face-on~(a). (b) Its time on the true grid (HEALPix $N_{\rm side}=16$ pixels times true-parallax bins), placed at the true parallax. (c) The same after the parallax kernels and the cut $\plx/\sigma_\plx>5$, placed at the observed parallax. The flavours are mixed in proportion to the Gaia counts of the fitted sample in each fine cell.
(d) Difference (c)$-$(b) on a symmetric logarithmic scale: blue where time is lost, red where it is gained, green near zero. Stars on the far side of the orbit are observed only if their parallax scatters upwards, so they appear nearer than they are. Bottom: the kernel of each flavour alone, without flavour weights, with the fraction of the orbit's time observed. Colours give the fraction of the orbit's time per $0.25\times0.25$~kpc pixel. Dotted circles: parallax-shell boundaries; solid circle: the 9.2~kpc limit of the fitted sample.}
\label{fig:psforbit}
\end{figure*}

(i) The parallax kernel gives the probability that a star of flavour $c$ at true parallax $\plx$ is observed in fine parallax bin $j$, with edges $\plx_j^{\rm lo}<\plx_j^{\rm hi}$, and passes the cut $\plx/\sigma_\plx>5$:
\begin{equation}
\begin{aligned}
P_c(j\mid\plx,p) &= \frac{1}{8}\sum_{q=1}^{8}\left[\Phi(u^{\rm hi}_{q}) - \Phi(u^{\rm lo}_{q})\right], \\
u^{\rm hi}_{q} &= \frac{\plx_j^{\rm hi}-\plx-\Delta\plx}{s_\sigma\,\sigma_{c,q}}, \\
u^{\rm lo}_{q} &= \frac{\max(\plx_j^{\rm lo},\,5\,s_\sigma\,\sigma_{c,q})-\plx-\Delta\plx}{s_\sigma\,\sigma_{c,q}},
\end{aligned}
\label{eq:psf}
\end{equation}
where $\Phi$ is the normal cumulative distribution and $\sigma_{c,q}=\sigma_{c,q}(p)$. The factor $s_\sigma$ allows for catalogue parallax errors that are too small, as found for the formal uncertainties of earlier releases \citep{2021MNRAS.506.2269E} and of DR4 \citep{2026arXiv261202792F}; its uniform prior on [1.0, 1.5] covers underestimates of up to 50\%. Figure~\ref{fig:psforbit} shows what the kernels do to a circular orbit at $R=7.5$~kpc that passes 0.8~kpc from the Sun. Each flavour alone sees the orbit out to a different distance: the flavour $G<14$ observes 94\% of its time, the flavour $18<G<20$ only 3\%, all within about 1~kpc of the Sun. Mixed in proportion to the Gaia counts, the flavours observe 43\% of the orbit's time. The kernels spread the orbit along each line of sight, and the stars on its far side are observed only if their parallax scatters upwards, so they appear nearer than they are.

(ii) The flavour weight $S^s_c(j)$ of Eq.~(\ref{eq:flavourweight}) turns mass into Gaia stars.

(iii) The velocity kernel $L_c(b\mid\vec v,j)$ moves the star into the velocity bins of the fit cell that contains fine cell $j$. Proper motions are computed at the true parallax, $\mu=\plx\,v_t/4.74$. Along each axis, the true-grid bin is convolved with a Gaussian of width $\sigma_{\mu,c}(j)$ or $\sigma_{v,c}(j)$ and integrated analytically over the fit bins; stars that fall outside the window go to the overflow bin. Since the fit converts proper motions at the reference parallax of the cell (Sect.~\ref{sec:histograms}), a star at true parallax $\plx$ appears with the tangential velocity $v_t\,\plx/\plx_{\rm ref}$: the main velocity error of a fitted star is its parallax error, not its proper-motion error (Sect.~\ref{sec:magkin}).

Together,
\begin{equation}
C_{bk} = \sum_e f_k(e)\sum_c\sum_j P_c(j\mid\plx_e,p_e)\,S^s_c(j)\,L_c(b\mid\vec v_e,j),
\label{eq:operator}
\end{equation}
with $s$ the sample of the plane that bin $b$ belongs to, and the model counts are $m_b=\sum_k w_k\,C_{bk}$. 

\begin{figure*}[t]
\centering
\includegraphics[width=0.8\textwidth]{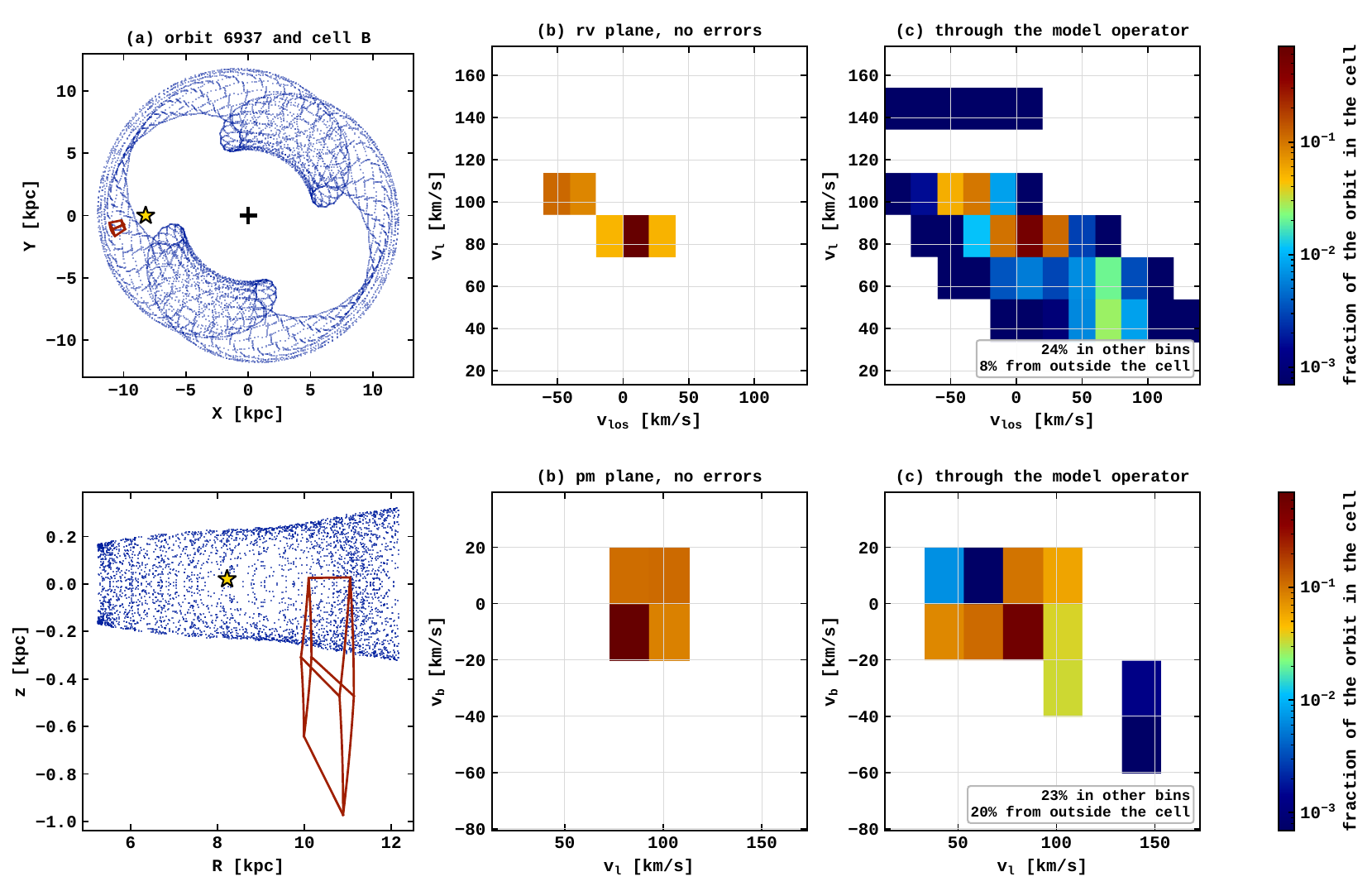}
\caption{One library orbit in the fit space~(Fig.~\ref{fig:vdist}). (a) horseshoe orbit around the Lagrange points L4/L5 of the bar shown face-on (top) and in $R$--$z$ (bottom), with the cell (red) and the Sun (star). (b) Its histograms in the cell's rv plane (top) and pm plane (bottom) without errors: the orbit's time inside the cell, at its true velocities, with the flavour weights of the model. (c) The same through the model's operator: parallax kernel of each magnitude flavour, flavour weights and proper-motion kernel. Both are normalised to unit sum in the window and binned in the 20~\kms\ bins of the fit. The operator spreads the orbit over neighbouring bins and brings in parts of the orbit from outside the cell.}
\label{fig:kernel}
\end{figure*}

Figure~\ref{fig:kernel} shows the operator for one orbit of the library in one fit cell. Without errors, the orbit occupies a few bins of each plane. Through the operator, about a quarter of its predicted counts fall in bins that are empty without errors, and 8\% (rv plane) and 20\% (pm plane) come from parts of the orbit outside the cell, brought in by the parallax errors. The data are fitted with these predicted histograms, but not with the true velocities of the orbits.

The density block compares the orbit-weighted mass in the 2560 cells of the density grid with the trial's own stellar density (bar and stellar discs) in those cells. This is a self-consistency constraint, not a fit to star counts. Orbits that spend less than $10^{-3}$ of their time in the fitted bins and cells are dropped.

\subsection{Fitting}\label{sec:fit}

\textit{Orbit weights.} The weights $w_k\ge0$ minimise
\begin{equation}
J(\vec w) = \sum_{B\in\{{\rm rv},\,{\rm pm},\,\rho\}} \mu_B\,\frac{\chi^2_B}{N_B} + \eta\,\lambda_{\rm unit}\,\vec w^{\sf T} Q\,\vec w,
\label{eq:objective}
\end{equation}
\begin{equation}
\chi^2_B = \sum_{b\in B}\frac{(d_b-m_b)^2}{\sigma_b^2},
\label{eq:chi2}
\end{equation}
with $\mu_B=1$ for all three blocks and $N_B$ the number of bins of block B: $N_{\rm rv}=N_{\rm pm}=519\times901=467\,619$ and $N_\rho=2560$. The regulariser couples orbits that are neighbours in a space of five orbit properties: the logarithm of the mean radius $\langle R\rangle$, the signed circularity $\lambda_z$, the ratios $X/\langle R\rangle$ and $Z/\langle R\rangle$ as proxies for the radial and vertical actions, and $\langle\cos2\phi\rangle$ for the alignment with the bar, each scaled by its 16--84\% half-range. $Q=D\,L\,D$, where $L$ is the Laplacian of the 10-nearest-neighbour graph in this space, and $D$ is diagonal with the local density of orbits, $\propto d_{10}^{-5}$ from the distance to the tenth neighbour, normalised to its median and clipped to 0.05--20; the penalty therefore favours a smooth distribution function rather than equal weights. $\lambda_{\rm unit}=\vec w_0^{\sf T}P\,\vec w_0/\vec w_0^{\sf T}Q\,\vec w_0$, with $\vec w_0$ the unregularised solution and $P$ the normal matrix of the data terms, makes $\eta$ relative to the data term; we fix $\eta=10^{-3}$. The problem is a quadratic programme, solved with cvxopt\footnote{\url{https://cvxopt.org}}.

The objective of the outer search is the data-only sum
\begin{equation}
\restot=\sum_{B}\frac{\chi^2_B}{N_B}
\label{eq:restot}
\end{equation}
at the regularised weights.

\textit{Rerun noise.} The objective is itself noisy, because the library is a finite sample of orbits: two libraries built for the same trial potential with the same layout of initial conditions, but with different Gaia stars as seeds of the disc and hot orbits, give different values of \restot. We measured this scatter by refitting three models of our first searches five times each with identical parameters and an independent random choice of the seed stars, which changes about 7200 of the $10^4$ initial conditions. The pooled standard deviation of \restot\ over these refits, $\tau=0.225$, is the rerun noise of a single model, and it is the only scale with which we compare models: two fits of the same parameters differ by $\sqrt{2}\,\tau$, and the mean \restot\ of $k$ models, drawn independently, scatters by $\tau/\sqrt{k}$ (Sects.~\ref{sec:blind}--\ref{sec:params}). Within a search, all trials use one fixed ranking of the seed stars, so $\tau$ measures how much \restot\ depends on the particular library rather than the scatter between neighbouring trials, which share most of their orbits.\label{sec:tau}

\textit{Parameter search.} The parameters are searched in a unit cube spanning the prior box (Table~\ref{tab:priors}), with the logarithmic parameters in $\log_{10}$. The priors contain the published estimates where these exist (Table~\ref{tab:literature}). Before any orbit is integrated, a trial must pass wide acceptance criteria on its axisymmetric part at $R_{\rm ref}$: $v_c=210$--255~\kms, ${\rm d}v_c/{\rm d}R=-5$ to 3~\kmskpc, $\Vtot-v_c(\Ro)=4$--22~\kms, $K_z(1.1~{\rm kpc})/2\pi G=50$--90~M$_\odot$\,pc$^{-2}$, a total midplane density of 0.06--0.14~M$_\odot$\,pc$^{-3}$ and $v_{\rm esc}=450$--650~\kms; a mass of $(1.5$--$2.2)\times10^{10}$~M$_\odot$ in the bar box of \citet{2017MNRAS.465.1621P} and of $(1.4$--$2.8)\times10^{11}$~M$_\odot$ within 20~kpc; and $1\le\Rcr/\Rbar\le2$. These remove only clearly unrealistic potentials of the Milky Way. The last one ties \Omb\ to the bar length, so that a fast bar is allowed only with a short one. 

\section{Results}\label{sec:results}
\subsection{A blind search}\label{sec:blind}

Each search begins with a Sobol design, a scrambled low-discrepancy sequence \citep{1967USSRCMMP...7...86S,1998JCompl..14..466O} that covers the 16-dimensional prior much more evenly than the same number of independent random draws, without the clusters and empty regions such draws leave, and which we generate with \texttt{scipy.stats.qmc}, replacing every point that violates the constraints on the potential by the next point of the sequence. 

Once a large number of Sobol phase trials have been completed, the search continues from its best models using the Covariance Matrix Adaptation Evolution Strategy~\citep[CMA-ES,][]{2001EvCo....9..159H, 2016arXiv160400772H}\footnote{\url{https://github.com/CMA-ES/pycma}}. The CMA-ES is a derivative-free, randomised algorithm for solving hard, non-linear, and non-convex continuous optimisation problems. It draws a population of candidate solutions from a multivariate normal distribution each generation and learns pairwise dependencies between the full set of the optimisation parameters and stretches or rotates the search distribution along promising directions. CMA-ES performs well on ill-conditioned, noisy, non-smooth functions, and it does not require gradient calculations.

We first look at the results of the blind parameter search, involving only the Sobol-only phase.
The left column of Fig.~\ref{fig:basins} pools the \res{design}{model}{n} models of the \res{design}{model}{nrunsword} designs, in which all 16 parameters are drawn at random over the prior, so that in any range of \Omb\ the other 15 parameters are random as well and the best single model of that range depends mostly on the luck of the draw; we follow instead the mean \restot\ of the \res{design}{model}{stat} models in a sliding window of $\pm\res{design}{model}{half}$~\kmskpc. This mean has two minima, at $\Omb\approx\res{design}{slowmin}{omega}$ and \res{design}{fastmin}{omega}~\kmskpc, which lie \res{design}{slowmin}{dresown} and \res{design}{fastmin}{dresown} above the best model of the designs, while between them it rises to \res{design}{saddle}{dresown} at \res{design}{saddle}{omega}~\kmskpc\ and beyond 51~\kmskpc\ it rises again. The two minima lie \res{design}{slowmin}{depth} (slow) and \res{design}{fastmin}{depth} (fast) below the ridge, that is \res{design}{slowmin}{depthsig} and \res{design}{fastmin}{depthsig} times the rerun noise of a mean of \res{design}{model}{k} models, $\tau/\sqrt{\res{design}{model}{k}}=\res{design}{model}{noise}$ (Sect.~\ref{sec:fit}). Neither minimum depends on which models happened to be drawn, since the upper edge of the bootstrap band reaches \res{design}{slowmin}{bandhi} at the slow and \res{design}{fastmin}{bandhi} at the fast minimum, below the lower edge of \res{design}{saddle}{bandlo} on the ridge.

The lower left panel splits the same models into the three data blocks, which already indicate a non-monotonic landscape of the residuals. Therefore, the initial Sobol designs point to two possible solutions for the pattern speed, a slow and a fast one, separated by a ridge on which a search that starts between them may cross in either direction. At this point, it is not obvious whether other parameters would show a split, but the \Omb\ indicates this the most. To keep the outcome from depending on the seed, we split the search into two regions with ranges that overlap across the ridge, $\Omb=26$--43~\kmskpc\ for the slow and 39--56~\kmskpc\ for the fast region, and optimise each of them separately (Sect.~\ref{sec:basins}).

For the best-fit parameter search, we adopted a population of 24 trials within a single CMA-generation, which we ran up to 35-40 generations; in practice, 10-20 generations is sufficient to map the minimum in our parameter space. However, such a search does not settle on one pattern speed, because in each of our \res{design}{model}{nrunsword} designs, which differ only in their seed, the \res{design}{start}{ntop} best models are split almost evenly between the two sides of $\Omb\approx\res{design}{saddle}{omega}$~\kmskpc, with \res{design}{start}{nslowlo} to \res{design}{start}{nslowhi} of them below it. CMA-ES then starts from their rank-weighted mean at $\Omb=\res{design}{start}{omlo}$--\res{design}{start}{omhi}~\kmskpc, between two groups of good models, and the range of \Omb\ in which it settles is decided by the random draws of its first generations, that is, by the seed, more than by the data. In other words, once the CMA phase falls into a valley, it is difficult to escape, especially once it has moved away from its edges. We therefore set the CMA phase aside and looked at what the Sobol designs alone say about the pattern speed.

\subsection{The two bar regime searches}\label{sec:basins}

\begin{figure*}[t]
\centering
\includegraphics[width=0.9\textwidth]{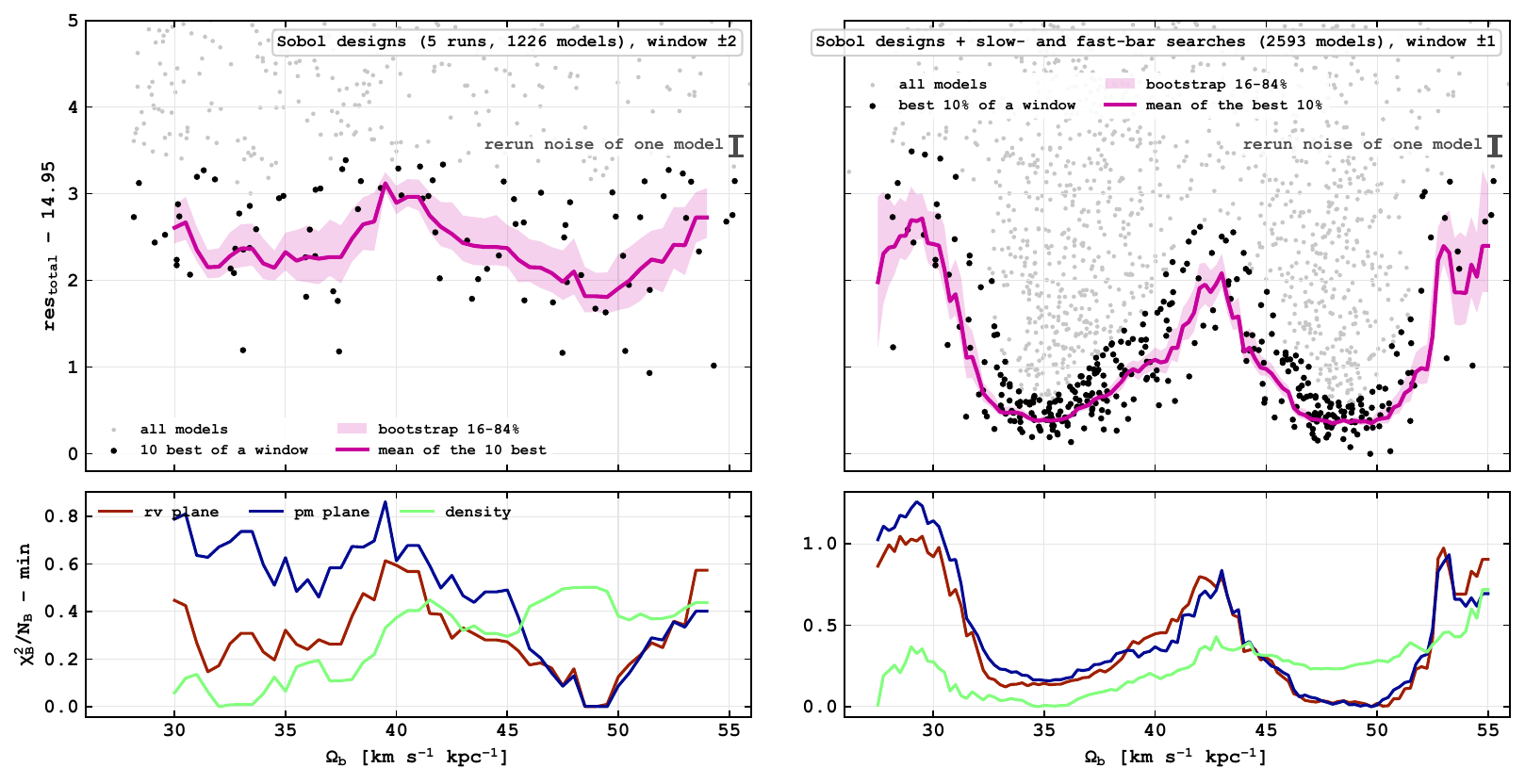}
\caption{The fit quality against the bar pattern speed. Left: the Sobol designs over the whole range, \res{design}{model}{n} models from \res{design}{model}{nruns} runs with independent seeds, with all 16 parameters drawn at random over the prior; in moving windows of $\pm\res{design}{model}{half}$~\kmskpc, every \res{design}{model}{step}~\kmskpc, the mean \restot\ of the \res{design}{model}{stat} models (line; band: bootstrap 16--84\%) and the models among the \res{design}{model}{stat} of any window (black). Right: the Sobol designs of the left column pooled with the two regional searches, $\Omb=26$--43 and 39--56~\kmskpc\ (\res{pooled}{model}{n} models; the Sobol models with which the searches start are counted once); in moving windows of $\pm\res{pooled}{model}{half}$~\kmskpc, every \res{pooled}{model}{step}~\kmskpc, the mean of the \res{pooled}{model}{stat} of the models of each window, and the models among them. Top: \restot\ relative to the best model of all runs (the same in both columns); grey: all models. Bottom: the same models of each window split into the three data blocks, $\chi^2_B/N_B$ of the block minus the minimum of its curve. Grey bar at the right is the rerun noise of \restot\ for a single model, $\tau=\res{all}{tau}{val}$, to scale.
}
\label{fig:basins}
\end{figure*}

Each regional search starts from the models of the first Sobol design that fall in its range of \Omb\ and continues with CMA-ES (Sect.~\ref{sec:fit}); so far, the slow search holds 1203 
and the fast one 1093 
models, the imported Sobol models included. The top-right panel of Fig.~\ref{fig:basins} pools them with all the Sobol designs in the left panel, 2593 
models in all. Because CMA-ES concentrates its models near the minimum it finds, the searches place many more models near their minima than elsewhere, up to \res{pooled}{model}{winmax} per window of $\pm\res{pooled}{model}{half}$~\kmskpc\ against \res{pooled}{saddle}{n} on the saddle between them, so we follow the mean of the \res{pooled}{model}{stat} of the models in each window, since a fixed number of models would favour the densely sampled windows.

With all parameters optimised, both minima deepen, by \res{pooled}{slowmin}{deepen} and \res{pooled}{fastmin}{deepen}, and the mean of the \res{pooled}{model}{stat} reaches \res{pooled}{slowmin}{dres} above the best model at $\Omb=\res{pooled}{slowmin}{omega}$~\kmskpc\ and \res{pooled}{fastmin}{dres} at \res{pooled}{fastmin}{omega}~\kmskpc, while the saddle between them, at \res{pooled}{saddle}{omega}~\kmskpc, stays at \res{pooled}{saddle}{dres}. The two landscapes are therefore equally deep, and the saddle lies \res{pooled}{saddle}{depth} above them, at least \res{pooled}{saddle}{depthtau} times the rerun noise of a single model. The bottom right panel of Fig.~\ref{fig:basins} clearly shows that the presence of two solutions is dictated not just by a global objective but also by each density and kinematic block individually. A library of 4x the resolution gives the same picture at a noise of about 0.06 (Appendix~\ref{app:hd})

\begin{figure*}[!ht]
\centering
\includegraphics[width=\textwidth]{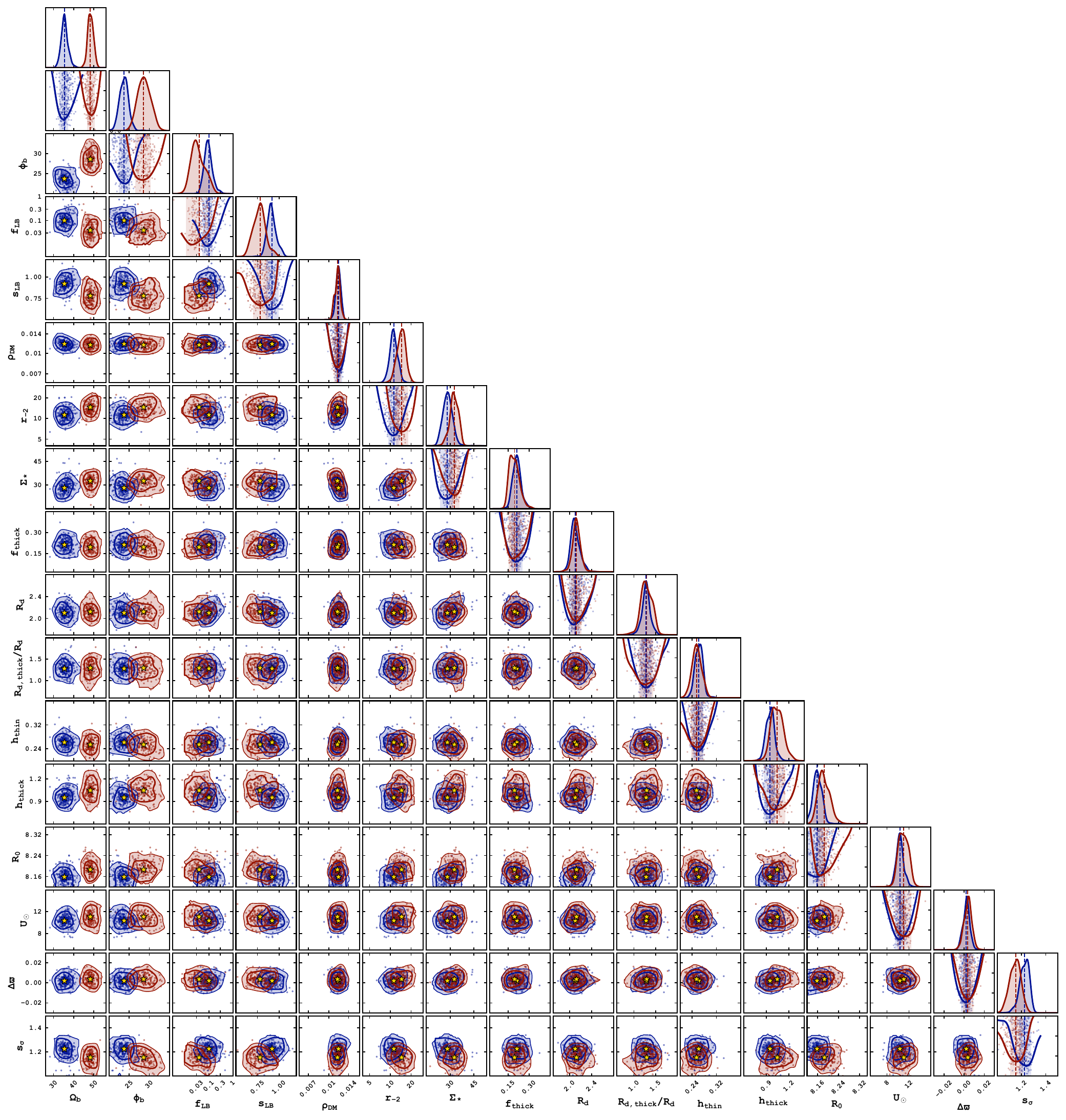}
\caption{The 16 free parameters of the two bar regime searches, slow (blue, $\Omb=26$--43~\kmskpc) and fast (red, 39--56~\kmskpc), from profiles of \restot\ (Sect.~\ref{sec:params}); $\Delta\restot$ is \restot\ minus the best model of the region, and $\tau=\res{all}{tau}{val}$ the scatter of \restot\ among refits of the same models with independent draws of the initial conditions. Lower triangle: the two-dimensional profiles, the mean $\Delta\restot$ of the best 10\% of the models in boxes of $\pm8$\% of both axis ranges, with contours at $1.15\,\tau$ and $3.0\,\tau$ above its minimum (68 and 95\%); dots: the models of largest weight $w=\exp(-\Delta\restot/\tau)$; stars: the reported values, the means of the models within $\res{all}{near}{mult}\,\tau$ of the best of each parameter space. Diagonal: the one-dimensional profiles, $\Delta\restot$ of the models (dots) and the smoothed mean of the best 10\% of them in sliding windows of $\pm6$\% of the axis range (line), from 0 to 1.5; shading and dotted line: the 68\% interval, where the profile lies within $\tau/2$ of its minimum; dashed lines: the reported values. Upper diagonal: the distribution of the models weighted by $w$, which shows where the searches placed their good models.
}
\label{fig:corner}
\end{figure*}

\subsection{Parameters of the two solutions}\label{sec:params}

Figure~\ref{fig:corner} and Table~\ref{tab:params} give the best-fit parameters of the two solutions. We take the values and their uncertainties from the models of each regional search, with the rerun noise $\tau$ as the only scale. The single best model of a region is the luckiest of many noisy fits: the \restot\ of two models differ by $\sqrt{2}\,\tau$ from the rerun noise alone, so the models within $\res{all}{near}{mult}\,\tau=\res{all}{near}{val}$ of the best cannot be told apart from it. As the value of each parameter, we therefore report the mean of these models, \res{slow}{model}{nbest} in the slow and \res{fast}{model}{nbest} in the fast solution.

In order to estimate the uncertainties, we use profiles of the residuals. The profile of a parameter is the lowest \restot\ reached at each of its values, with all other parameters optimised. We estimate it from the models themselves, as the mean \restot\ of the best 10\% of the models in sliding windows of $\pm6$\% of the parameter's range, smoothed with a Gaussian of 5.6\% of the range (diagonal of Fig.~\ref{fig:corner}). Treating $\exp(-\Delta\restot/\tau)$ as a pseudo-likelihood, that is $\chi^2_{\rm eff}=2\,\Delta\restot/\tau$, the 68\% interval of a parameter is where its profile lies within $\tau/2$ of its minimum ($\Delta\chi^2_{\rm eff}=1$). Derived quantities get profiles and intervals in the same way. In two dimensions, the profile is the mean of the best 10\% of the models in boxes of $\pm8$\% of both axis ranges, and the contours of Fig.~\ref{fig:corner} enclose the regions within $1.15\,\tau$ and $3.0\,\tau$ of its minimum, the 68 and 95\% regions for two parameters ($\Delta\chi^2_{\rm eff}=2.30$ and 5.99). A parameter whose profile stays within $\tau/2$ of its minimum over a wide range is not constrained within its region.

The two solutions differ in \res{both}{model}{ndisjointword} of the 16 parameters (\res{both}{model}{disjoint}), with 68\% intervals that do not overlap. Interestingly, the bar length and the long-bar mass agree within their intervals, $\Rbar=\res{slow}{Rbar}{range}$ against \res{fast}{Rbar}{range}~kpc and $f_{\rm LB}=\res{slow}{fLB}{range}$ against \res{fast}{fLB}{range}.
Besides the pattern speed, $\Omb=\res{slow}{omega}{range}$ against \res{fast}{omega}{range}~\kmskpc, this is the bar angle: the slow solution prefers $\phi_{\rm b}=\res{slow}{phib}{range}\degr$, the fast one \res{fast}{phib}{range}$\degr$.  The location of resonances follows from \Omb: corotation lies at \res{slow}{Rcr}{range} against \res{fast}{Rcr}{range}~kpc, the OLR at \res{slow}{ROLR}{range} against \res{fast}{ROLR}{range}~kpc. Two more parameters differ, although their intervals overlap: the slow halo is more concentrated, $r_{-2}=\res{slow}{rm2}{best}$ against \res{fast}{rm2}{best}~kpc (\res{slow}{rm2}{range} and \res{fast}{rm2}{range}), at the same local density, \res{both}{rhoDM}{range}~M$_\odot$\,pc$^{-3}$, and the slow solution scales the catalogue parallax errors up more, by a factor of \res{slow}{ssig}{best} against \res{fast}{ssig}{best} ($s_\sigma=\res{slow}{ssig}{range}$ against \res{fast}{ssig}{range}). All other parameters agree between the solutions. The stellar discs have a local surface density of \res{both}{Sigstar}{range}~M$_\odot$\,pc$^{-2}$, a thick-disc fraction of \res{both}{fthick}{range} at $R_{\rm ref}$ (\res{both}{fthicktot}{range} of the disc mass), $R_{\rm d}=\res{both}{Rd}{range}$~kpc, $R_{\rm d,thick}/R_{\rm d}=\res{both}{RdRatio}{range}$ and scale heights of \res{both}{hthin}{range} and \res{both}{hthick}{range}~kpc. The Sun lies at $\Ro=\res{both}{R0}{range}$~kpc and moves at $\Usun=\res{both}{Usun}{range}$~\kms, and the residual parallax offset lies within \res{both}{dplx}{range}~mas. The derived circular speed at $R_{\rm ref}$, \res{both}{vc}{range}~\kms, the surface density within 1.1~kpc of the plane, \res{both}{Sig11}{range}~M$_\odot$\,pc$^{-2}$, and the mass within 20~kpc, $(\res{both}{M20}{range})\times10^{11}$~M$_\odot$, agree as well.

How reliable are the uncertainties? The ends of the intervals lie in well-sampled parts of the profiles: each window there holds at least 45 models, and more than 90\% of the best of them come from the CMA phase.  Two caveats remain. First, an empirical profile can come out too high but never too low: where a search did not optimise the other parameters, the profile rises too early and the interval is too narrow. Second, the intervals describe the neighbourhood of the minima that our searches found. Earlier, independent searches of the same regions, over $\Omb=28$--41 and 41--56~\kmskpc\ with their own Sobol starts, ended \res{slowcheck}{model}{dtau}\,$\tau$ (slow) and \res{fastcheck}{model}{dtau}\,$\tau$ (fast) above our minima, at different disc and bar parameters: for example $\Sigma_\star=\res{slowcheck}{Sigstar}{best}$ and \res{fastcheck}{Sigstar}{best}~M$_\odot$\,pc$^{-2}$, $\phi_{\rm b}=\res{slowcheck}{phib}{best}\degr$ (slow), and $f_{\rm LB}=\res{fastcheck}{fLB}{best}$ with $\Ro=\res{fastcheck}{R0}{best}$~kpc (fast). These solutions lie outside our 68\% intervals in \res{slowcheck}{model}{noutside} and \res{fastcheck}{model}{noutside} parameters but within about $2\tau$ of our minima, and, if better sampled, they might come closer. The formal uncertainties are therefore likely underestimated, above all for the parameters that trade off within the discs and the bar ($\Sigma_\star$, $f_{\rm LB}$, $\phi_{\rm b}$, $R_{\rm d}$, the scale heights and \Ro), and they do not include systematic errors, such as those of the library resolution, the layout of the orbit initial conditions or the sample selection.

\subsection{Comparison with published values}\label{sec:literature}

\begin{figure*}[t]
\centering
\includegraphics[width=\textwidth]{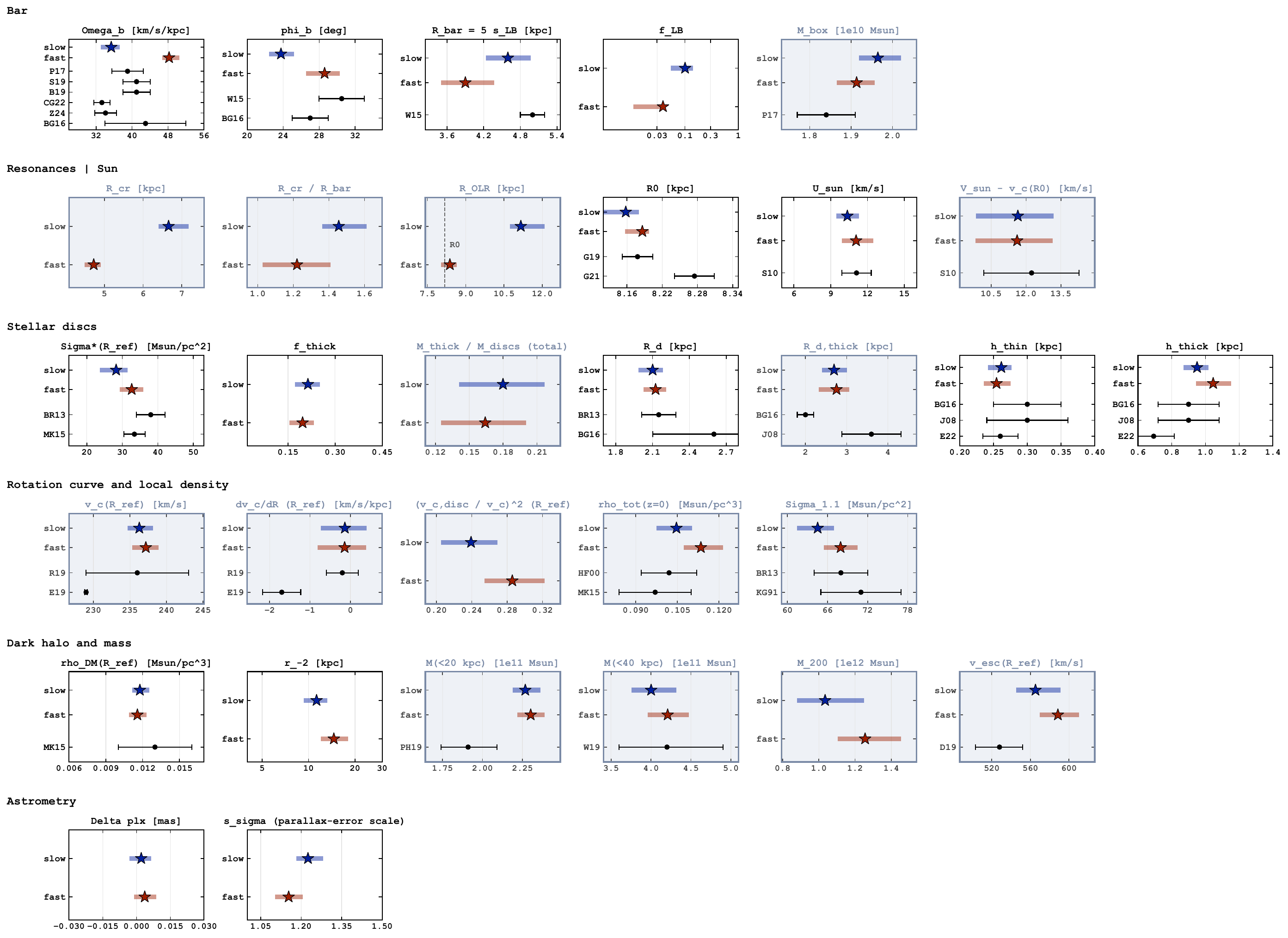}
\caption{The two solutions against published values, one panel per quantity, grouped as in Table~\ref{tab:literature}. Stars: the reported values of the slow (blue) and the fast (red) solution, the means of the models within $\res{all}{near}{mult}\,\tau$ of the best; bars: the 68\% profile intervals (Sect.~\ref{sec:params}). Black: published values with their quoted errors, statistical and systematic combined where both are given, shown only where the quantity is defined as in our model.
White panels: fitted parameters, whose horizontal range spans the priors of the two searches; tinted panels with a blue-grey frame: derived quantities of the potential, not fitted directly, whose horizontal range is that of the values shown. References as in Table~\ref{tab:literature}.}
\label{fig:literature}
\end{figure*}

Figure~\ref{fig:literature} and Table~\ref{tab:literature} compare the two solutions with published values, for the fitted parameters and for derived quantities of the potential. 
\begin{itemize}
\item \textit{Pattern speed.} The slow solution, $\Omb=\res{slow}{omega}{best}$~\kmskpc, agrees with the dynamical model of the bulge and bar of \citet{2017MNRAS.465.1621P}, $39.0\pm3.5$~\kmskpc, and with the kinematics of the bar region, $34.1\pm2.4$~\kmskpc\ \citep{2024MNRAS.533.3395Z}, and lies $\res{slow}{omega}{sigCG22}\sigma$ \res{slow}{omega}{dirCG22} $33.3\pm1.8$~\kmskpc\ \citep{2022MNRAS.512.2171C}. The fast solution, \res{fast}{omega}{best}~\kmskpc, lies $\res{fast}{omega}{sigP17}\sigma$ above \citet{2017MNRAS.465.1621P}, $\res{fast}{omega}{sigZ24}$ and $\res{fast}{omega}{sigCG22}\sigma$ above the measurements in the bar region, and $\res{fast}{omega}{sigS19}\sigma$ above $41\pm3$~\kmskpc\ \citep{2019MNRAS.488.4552S,2019MNRAS.490.4740B}; it is consistent only with the broad $43\pm9$~\kmskpc\ of \citet{2016ARA&A..54..529B}.
\item \textit{Bar.} The fast bar angle, \res{fast}{phib}{best}$\degr$, lies within the 28--33$\degr$ of \citet{2015MNRAS.450.4050W}; the slow one, \res{slow}{phib}{best}$\degr$, lies below it and $\res{slow}{phib}{sigBG16}\sigma$ below the $27\pm2\degr$ of \citet{2016ARA&A..54..529B}. Both bars are shorter than the 5~kpc of \citet{2015MNRAS.450.4050W}, \res{slow}{Rbar}{best} and \res{fast}{Rbar}{best}~kpc, and both bar-box masses, \res{slow}{Mbox}{best} and $\res{fast}{Mbox}{best}\times10^{10}$~M$_\odot$, lie \res{both}{Mbox}{sigP17}$\sigma$ above that of \citet{2017MNRAS.465.1621P}.
\item \textit{Sun.} Both solutions place the Sun at $\Ro=\res{both}{R0}{bestrange}$~kpc, in agreement with the $8.178\pm0.026$~kpc of \citet{2019A&A...625L..10G} and \res{both}{R0}{sigG21}$\sigma$ below the $8.275\pm0.034$~kpc of \citet{2021A&A...647A..59G}. \Usun\ and the tangential solar motion relative to the circular speed, \res{both}{Usun}{bestrange} and \res{both}{Vsun}{bestrange}~\kms, agree with \citet{2010MNRAS.403.1829S}.
\item \textit{Discs and local density.} The local stellar surface density, \res{both}{Sigstar}{bestrange}~M$_\odot$\,pc$^{-2}$, agrees with \citet{2015ApJ...814...13M} and lies \res{both}{Sigstar}{sigBR13}$\sigma$ below \citet{2013ApJ...779..115B}; the thin-disc scale length, \res{both}{Rd}{bestrange}~kpc, matches the $2.15\pm0.14$~kpc of \citet{2013ApJ...779..115B} and lies \res{both}{Rd}{sigBG16}$\sigma$ below the $2.6\pm0.5$~kpc recommended by \citet{2016ARA&A..54..529B}. The thick-disc scale length, \res{both}{Rdthick}{bestrange}~kpc, lies between the $2.0\pm0.2$~kpc of \citet{2016ARA&A..54..529B} and the $3.6\pm0.7$~kpc of \citet{2008ApJ...673..864J}, \res{both}{Rdthick}{sigBG16}$\sigma$ above the former and \res{both}{Rdthick}{sigJ08}$\sigma$ below the latter. The scale heights, \res{both}{hthin}{bestrange}~kpc for the thin and \res{both}{hthick}{bestrange}~kpc for the thick disc, agree with the recommended $0.30\pm0.05$ and $0.90\pm0.18$~kpc of \citet{2016ARA&A..54..529B} and with \citet{2008ApJ...673..864J}. The thin disc also agrees with the $0.260\pm0.026$~kpc that \citet{2022MNRAS.511.3863E} derived from Gaia EDR3, while the thick disc lies \res{both}{hthick}{sigE22}$\sigma$ above their $0.69\pm0.12$~kpc. The surface density within 1.1~kpc agrees with \citet{2013ApJ...779..115B} and \citet{1991ApJ...367L...9K}, and the total midplane density, \res{both}{rho0}{bestrange}~M$_\odot$\,pc$^{-3}$, lies \res{both}{rho0}{sigHF00}$\sigma$ above \citet{2000MNRAS.313..209H} and \res{both}{rho0}{sigMK15}$\sigma$ above \citet{2015ApJ...814...13M}.
\item \textit{Rotation curve.} The circular speed at $R_{\rm ref}$, \res{both}{vc}{bestrange}~\kms, agrees with the masers \citep{2019ApJ...885..131R} and lies above \citet{2019ApJ...871..120E}; both rotation curves are flat, ${\rm d}v_c/{\rm d}R=\res{both}{dvcdR}{bestrange}$~\kmskpc, as in \citet{2019ApJ...885..131R}, rather than declining as in \citet{2019ApJ...871..120E}.
\item \textit{Halo and mass.} The local dark-matter density, \res{both}{rhoDM}{bestrange}~M$_\odot$\,pc$^{-3}$, agrees with \citet{2015ApJ...814...13M}, and the mass within 40~kpc, \res{slow}{M40}{best} and $\res{fast}{M40}{best}\times10^{11}$~M$_\odot$, with \citet{2019ApJ...873..118W}. The mass within 20~kpc, \res{slow}{M20}{best} and $\res{fast}{M20}{best}\times10^{11}$~M$_\odot$, lies \res{slow}{M20}{sigPH19} and \res{fast}{M20}{sigPH19}$\sigma$ above \citet{2019A&A...621A..56P}, and the escape speed at $R_{\rm ref}$, \res{slow}{vesc}{best} and \res{fast}{vesc}{best}~\kms, \res{slow}{vesc}{sigD19} and \res{fast}{vesc}{sigD19}$\sigma$ above \citet{2019MNRAS.485.3514D}; the more concentrated slow-bar halo is closer to both.
\item \textit{Astrometry.} The residual parallax offset, \res{both}{dplx}{bestrange}~mas, shows that the per-source correction of DR4 leaves little to fit. The error scale, \res{both}{ssig}{range}, matches perfectly external estimates of the DR4 parallax uncertainties~\citep{2026arXiv261202792F}.
\end{itemize}
Neither bar solution is excluded by these measurements. The slow solution agrees better with the pattern speeds measured in the bar region and with the mass and escape speed of the Galaxy, but its bar angle is lower than published; the fast solution agrees with the published bar angle and puts the OLR near the Sun, but its pattern speed lies above the measurements from the bar region. We further discuss the tension between the two in Sect.~\ref{sec:discussion}.

\section{Discussion}\label{sec:discussion}

Using, for the first time, a single self-consistent model that fits 16 parameters of the potential, the bar, the Sun and the astrometry simultaneously to the Gaia DR4 data, we recovered most of the parameters of the gravitational potential of the Milky Way, its stellar density components, local kinematics, and some additional constraints with very high accuracy, and, more importantly, in a fully self-consistent way.  However, one result of this work is puzzling, because a model fitted to the full Gaia DR4 kinematics and to its own self-consistent density cannot tell apart a slow bar and a fast bar: the slow solution at $\Omb=\res{slow}{omega}{range}$~\kmskpc\ and the fast solution at \res{fast}{omega}{range}~\kmskpc\ fit the data equally well, within the rerun noise (Sect.~\ref{sec:basins}). The ambiguity has a long history that goes back to the Hipparcos data, whose bimodal local velocity distribution led \citet{1999ApJ...524L..35D, 2000AJ....119..800D} to a fast bar, with $\Omb\approx53$~\kmskpc\ and the outer Lindblad resonance just inside the solar circle, where our fast solution puts it as well, and for more than a decade the Hercules stream was read as the signature of such a bar \citep[e.g.][]{2014A&A...563A..60A}. Studies of the inner Galaxy then measured the pattern speed more directly, from the dynamics of the bulge and bar \citep{2017MNRAS.465.1621P}, from a bar long enough to need corotation beyond 5~kpc \citep{2015MNRAS.450.4050W} and from the proper motions of stars in the bar region \citep{2019MNRAS.488.4552S,2019MNRAS.490.4740B,2022MNRAS.512.2171C}, and since then a slow bar has become the standard picture \citep{2016ARA&A..54..529B,2025NewAR.10001721H}, with the Hercules stream reinterpreted as stars orbiting around its Lagrange points \citep{2017ApJ...840L...2P}. The local velocity space still admits both solutions; however, since the radial and azimuthal gradients of the moving groups in Gaia DR3 can be matched by a slow and by a fast bar alike \citep{2024A&A...686A..92B}, our two solutions may be the same degeneracy seen in the whole kinematic sample. Whether it reflects the information content of the data or the limitations of the model is not clear, and below we discuss what a stationary orbit-superposition model cannot describe directly.

Before turning to the pattern speed, we note that the two solutions agree on a property of the bar that departs from the standard picture of the inner Galaxy, in which the boxy/peanut bulge continues into a thin long bar with a half-length of about 5~kpc, found from the counts of red-clump stars by \citet{2015MNRAS.450.4050W} and built into the made-to-measure model of \citet{2017MNRAS.465.1621P} and into the potential of H24. Our bars are shorter, with $R_{\rm bar}=\res{slow}{Rbar}{range}$~kpc in the slow and \res{fast}{Rbar}{range}~kpc in the fast solution, and their long bars keep only \res{fast}{fLB}{best} and \res{slow}{fLB}{best} of the long-bar mass of H24, while the mass in the bulge box of \citet{2017MNRAS.465.1621P}, which is dominated by the fixed X-shaped bar, agrees with theirs within \res{both}{Mbox}{sigP17}$\sigma$ (Sect.~\ref{sec:literature}). The short bar of the fast solution is partly imposed by our acceptance criterion $R_{\rm cr}\ge R_{\rm bar}$, since its corotation lies at \res{fast}{Rcr}{range}~kpc, but the slow solution, whose corotation at \res{slow}{Rcr}{range}~kpc would allow a bar of 5~kpc, still prefers a short and light one, so that the kinematics themselves do not require much of the mass that the star counts place along the bar between about 4 and 5~kpc. This agrees with dynamical estimates that put the extent of the orbits trapped in the bar at 3.5--4~kpc, from the orbital frequencies of APOGEE and Gaia stars \citep{2023MNRAS.520.4779L}, from the kinematics of long-period variables in the bar region \citep{2024MNRAS.533.3395Z} and from the radial-velocity field of Gaia DR3 \citep{2024MNRAS.528.3576V}. \citet{2023MNRAS.520.4779L} found an overdensity of stars beyond the trapped orbits, out to 4.8~kpc, which they related to a spiral arm attached to the end of the bar. In simulations, a bar connected to a spiral arm can appear up to twice as long as it is \citep{2020MNRAS.497..933H}, and the Gaia DR3 velocity field is reproduced best by a bar of about 3.6~kpc in the process of disconnecting from a spiral arm \citep{2024MNRAS.528.3576V, 2025A&A...701A..88M}. We therefore suggest that the outer part of the long bar seen in the star counts marks the junction of the bar with the inner spiral arms rather than a part of the bar made of trapped orbits, so that a model with a bar and without spiral arms, such as ours, does not need its mass to reproduce the kinematics.

One of the limitations of our approach is common to all steady-state models, because our model is in equilibrium in the frame of the bar whereas the disc of the Milky Way is not~\citep{2018Natur.561..360A,2018MNRAS.479L.108K}. Such features enter the fit only through the orbit weights, which absorb them in ways that we do not control. The spiral arms are the most important case, because they perturb the distribution function strongly enough to create ridges and moving groups of their own, including a Hercules-like stream, alone or together with a bar of various pattern speeds \citep{2018MNRAS.481.3794H,2019MNRAS.490.1026H}, and they leave chemical and kinematic signatures in the same places as the bar resonances \citep{2022A&A...663A..38K}. A model with a bar and no spiral arms may therefore fit the spiral features with bar resonances placed wherever they help, and we do not know how much of the signal that favours either fit comes from the spirals.

The second limitation is the constant pattern speed of the model, although there is now evidence that the bar of the Milky Way is slowing down. A decelerating bar sweeps its resonances outwards and drags trapped stars along~\citep{2020A&A...638A.144K}, which reproduces the offset and strength of the Hercules stream \citep{2021MNRAS.500.4710C}, records the history of the deceleration in the metallicity inside the resonance \citep{2021MNRAS.505.2412C}, carries metal-rich stars from the inner disc to the solar neighbourhood \citep{2025A&A...703A.151K} and potentially explains the two age--metallicity sequences near the Sun \citep{2025ApJ...983L..10Z}. An orbit library integrated in a bar with a constant pattern speed cannot produce these swept and trapped populations, and models with libraries integrated in a decelerating bar will do so~(Khoperskov et al., in prep.). The imprint of the deceleration on the disc kinematics is strong, so a stationary model may fit part of it with a slow and part with a fast bar, for example, with the fast solution responding to stars that were trapped when the bar rotated faster, and as long as both parts carry weight in the data, neither solution can be ruled out completely.

The pre-Gaia measurements, biased towards the solar vicinity, suggested a fast solution, while the inner disc analysis found a slower one. The picture does not appear to change with the Gaia data~\citep{2025NewAR.10001721H}. This is the combination that a bar acquires when it grows and slows down \citep{2003MNRAS.341.1179A}, and a similar trend, longer bars with lower pattern speeds, appears among the bar models that match the Gaia, APOGEE and OGLE data equally well \citep{2026MNRAS.551g1435L}. If the bar has recently grown and slowed, the stars in the bar and around its corotation, which complete an orbit in 0.12--0.17~Gyr, follow the new pattern already, so that the slow solution measures the present, instantaneous pattern speed, while the disc near the Sun, whose response to the bar is set by its resonances and builds up over several orbital periods of about 0.21~Gyr each, still carries the imprint of the earlier, faster bar that the fast solution describes.

A lag of this size cannot come from the slow, secular deceleration of the bar by the dark halo, because at the rate of $4.5\pm1.4$~\kmskpc\,Gyr$^{-1}$ estimated by \citet{2021MNRAS.500.4710C} the difference between our solutions, $\Delta\Omb\approx13$~\kmskpc, accumulates over about 3~Gyr, or 13 orbital periods at the Sun, which is long enough for the local disc to follow the bar. A lag that survives for only a few orbital periods, that is for $\lesssim0.5$--1~Gyr, instead requires the pattern speed to have changed at a mean rate of 13--26~\kmskpc\,Gyr$^{-1}$, three to six times faster than the secular estimate, together with a growth of the bar by about 0.7~kpc and an outward shift of corotation by about 2~kpc.

Two mechanisms can change a bar this quickly. The first is the coupling between the bar and the spiral arms, which makes the length, amplitude and pattern speed of the bar oscillate with periods of 60--200~Myr, so that the instantaneous pattern speed measured in the bar region departs from its mean by 10--20\%, while the velocity field near the Sun reflects the time-averaged pattern speed \citep{2020MNRAS.497..933H}. Our two values lie within $\pm15$\% of their mean of about 42~\kmskpc, although a fast solution that represents the time average would require the present bar to rotate about 27\% more slowly than that average, at or beyond the upper end of these fluctuations, and the response of the outer disc and of the solar neighbourhood to such oscillations has not been studied in these simulations. The second is an external perturbation by the Sagittarius dwarf galaxy or by the Large Magellanic Cloud. Simulations show that the infall of Sagittarius affects the bar and excites spiral arms \citep{2011Natur.477..301P}, and that fly-bys of dwarf galaxies sustain bar slowdown and growth through friction with the halo \citep{2026PASJ...78..947K}. Interestingly, an interaction with the SMC likely slowed the LMC bar until it momentarily stopped \citep{2025A&A...698L...7J, 2025A&A...703L...1A, 2024A&A...692A..40K}. Whether any satellite perturbed the Milky Way bar strongly enough in the last Gyrs to change its pattern speed by about 13~\kmskpc\ is unknown, but unlikely given the present-day masses and the distances to the satellites, unless indirectly via the DM halo tumbling~\citep{2013MNRAS.429.1949A}; we regard this possibility as speculative.

The problem can also be turned around; instead of asking which of the two solutions is correct, one can read them as a measurement of the response of the bar that is required to decouple the bar-related kinematics of the inner disc from those of the solar neighbourhood: a decrease of the pattern speed by about 13~\kmskpc, or 27\%, a growth of the bar by about 0.7~kpc and an outward shift of corotation by about 2~kpc, within the last few orbital periods at the Sun. A model with a time-dependent pattern speed $\Omb(t)$ fitted to the same data (Khoperskov et al., in prep.) could measure the amplitude and the epoch of such a change directly, and simulations of the coupling between the bar and the spiral arms and of satellite encounters could then show whether either mechanism produces a change of this size on the required time-scale.

Ultimately, chemical abundances may help where the kinematics alone is not sufficient, as they did in the stellar halo, where stars born in situ and accreted stars cannot be distinguished from each other in every kinematic space \citep{2020ARA&A..58..205H, 2023A&A...677A..90K} and are told apart by their chemistry \citep{2018Natur.563...85H,2022MNRAS.514..689B}. The bar resonances should leave chemical signatures as well, such as a flatter metallicity gradient at corotation and a wave-like pattern at the OLR \citep{2022ApJ...935...28W, 2022A&A...663A..38K}, the history of the deceleration stored inside the resonances \citep{2021MNRAS.505.2412C, 2021MNRAS.500.4710C} and a barrier to radial migration at the OLR that keeps the inner and outer discs chemically apart \citep{2015A&A...578A..58H, 2024A&A...690A.147H}. The chemistry of the disc already favours a slow bar, although indirectly, because the metallicity profile of the low-$\alpha$ disc has a plateau that ends near 7~kpc and a break at 10--12~kpc, which \citet{2024A&A...690A.147H} attribute to corotation and the OLR and which coincide with the resonances of our slow solution (\res{slow}{Rcr}{range} and \res{slow}{ROLR}{range}~kpc), while \citet{2022ApJ...935...28W} find weak evidence for a slow bar in the metallicities of the moving groups. Including the abundances, especially from 4MOST~\citep{2019Msngr.175....3D}, WEAVE~\citep{2024MNRAS.530.2688J} and SDSSV~\citep{2026ApJS..285....9S} as additional constraints in the orbit-superposition fit~\citep{2025A&A...695A.220K,2025A&A...700A..89K} would turn these indirect arguments into actual measurement and would allow the two solutions to be joined.

\section{Summary}\label{sec:conclusions}

We have fitted a self-consistent Schwarzschild model of the Milky Way to the Gaia DR4 astrometry of $2.2\times10^8$ stars, $4.8\times10^7$ of them with radial velocities, out to 9.2~kpc from the Sun. The potential, the bar pattern speed and angle, the position and motion of the Sun and two astrometric parameters, 16 in total, are fitted together in one outer search. For each trial, we fit the weights of orbits integrated in the rotating frame of the bar to pairs of velocity histograms from 519 sky cells and in parallax, and to the stellar density of the trial potential. Our main conclusions are as follows.

\begin{enumerate}
\item[-] \textit{For the first time, a single self-consistent model fitted directly to the Gaia data determines most of the gravitational potential of the Milky Way at once~(see Fig.~\ref{fig:literature}).} The model is compared with Gaia in the space of the observations and needs no stellar-population-dependent model of the selection function. This is possible because stars of different magnitudes in the same cell, with the same fractional parallax error, have the same intrinsic velocity distributions (Sect.~\ref{sec:magkin}). The magnitude ranges can therefore be treated as flavours of the same orbits, each with its own parallax and velocity error kernels measured from Gaia and weighted by the observed counts at each position. The luminosity function, extinction, and scanning law are then naturally excluded from the comparison, and the velocity histograms are fitted as counts, without deconvolution. The position and motion of the Sun, the rotation curve, the masses, scale lengths and scale heights of the thin and thick discs, the local stellar and dark-matter densities, the dark halo and the mass out to 20~kpc all come from the same fit, within narrow intervals (Table~\ref{tab:params}, Fig.~\ref{fig:corner}). They are in line with most of the published values, which previously required separate tracers, methods and assumptions (Fig.~\ref{fig:literature}). Even the split between the disc and the dark halo, which the rotation curve alone leaves largely free, is set by the kinematics from Gaia. The 5D astrometry alone therefore measures the vertical as well as the radial force across the disc, and the flattening of the mass distribution.

\item[-] \textit{The data leave the pattern speed of the bar open between a slow and a fast solution.} A slow bar with $\Omb\approx35$~\kmskpc\ and a fast bar with $\Omb\approx48$~\kmskpc\ fit the data equally well within the noise of the orbit sampling (Fig.~\ref{fig:basins}). The kinematics lean towards the fast solution and the self-consistent density towards the slow one. The two solutions differ mainly in the bar angle and in the positions of corotation and of the outer Lindblad resonance, which the fast bar places close to the Sun. Each of them agrees with a different set of published estimates: the slow one with the pattern speeds measured in the bar region, and the fast one with the earlier estimates from the local velocity distribution and with the recommended bar angle. Both prefer a bar that is shorter and much lighter than the long bar of the star counts, which suggests that the outer part of the long bar marks its junction with the inner spiral arms. The two solutions may therefore be the way a stationary model fits a bar that has relatively recently grown and slowed down. In this picture, the inner disc, with its short orbital periods, already follows the present slow pattern, while the disc near the Sun still carries the imprint of an earlier, faster bar. Such a change would have to be faster than the secular slowdown of the bar by the dark halo, and it could come from the coupling of the bar with the spiral arms or, more speculatively, from a perturbation by a satellite. Models with a time-dependent pattern speed fitted to the same data, together with chemical abundances from large spectroscopic surveys, may distinguish between these interpretations.

\end{enumerate}

The general idea of the Schwarzschild method presented in this work is not specific to the Milky Way, since it needs only a stellar sample with resolved three-dimensional motions and well-characterised errors. It can therefore be applied to the Magellanic Clouds and $\omega$-Centauri, where Gaia and HST proper motions are now combined with large spectroscopic samples. Within the Milky Way, near-infrared proper motions make the bulge and the bar accessible to the same analysis, and the same holds for nearby globular clusters and the core of the Sagittarius dwarf galaxy. As the proper-motion samples from HST, JWST and future missions such as Roman grow, the brightest dwarf spheroidal galaxies, including Sculptor, Draco and Fornax, will follow. In all these systems, departures from equilibrium will have to be taken into account, but once they are, the method can give a new and detailed view of their internal dynamics.

\begin{acknowledgements}
S.K. acknowledges support from the Deutsche Forschungsgemeinschaft under the grant KH~500/2-1. \\
This work has made use of data from the European Space Agency (ESA) mission \textit{Gaia} (\url{https://www.cosmos.esa.int/gaia}), processed by the \textit{Gaia} Data Processing and Analysis Consortium (DPAC, \url{https://www.cosmos.esa.int/web/gaia/dpac/consortium}). Funding for the DPAC has been provided by national institutions, in particular the institutions participating in the \textit{Gaia} Multilateral Agreement. 
\end{acknowledgements}

\bibliographystyle{aa_url}
\bibliography{sos_refs}

\appendix

\section{Sample selection}\label{app:sample}

The Gaia DR4 \texttt{gaia\_source} table~\citep{2026arXiv261206191G} contains $\approx2.0\times10^9$ sources with high-quality astrometry and photometry, from which the sample was selected with the query below, which returns the astrometry, photometry, radial velocities and quality indicators used in this Appendix (the catalogue was downloaded in two passes with identical selections and random\_index windows, and is the same as the result of this single query):
{\footnotesize
\begin{verbatim}
SELECT g.source_id, g.random_index,
  g.ra, g.dec, g.l, g.b, g.parallax,
  g.parallax_error, g.pmra, g.pmra_error,
  g.pmdec, g.pmdec_error, g.parallax_pmra_corr,
  g.parallax_pmdec_corr, g.pmra_pmdec_corr,
  g.tentative_parallax_bias, g.ruwe,
  g.astrometric_gof_al, g.ipd_frac_multi_peak,
  g.ipd_frac_odd_win, g.phot_g_mean_mag,
  g.bp_rp, g.unreliable_g_photometry,
  g.radial_velocity, g.radial_velocity_error,
  g.external_apparent_grvs, g.rv_nb_transits,
  g.rv_renormalised_gof, a.duplicated_source,
  r.rv_chisq_pvalue
FROM gaiadr4.gaia_source AS g
LEFT JOIN gaiadr4.all_source_astrometry AS a
  USING (source_id)
LEFT JOIN gaiadr4.all_source_rvs AS r
  USING (source_id)
WHERE g.astrometric_params = 95
  AND g.unreliable_astrometry = 'False'
  AND (g.unreliable_g_photometry = 'False'
       OR g.unreliable_g_photometry IS NULL)
  AND g.phot_g_mean_mag IS NOT NULL
  AND g.ruwe < 1.2
  AND g.parallax + 0.1 > 5 * g.parallax_error
\end{verbatim}
}
\noindent The query keeps the six-parameter single-star solutions of the core astrometric pipeline whose astrometry is not flagged as unreliable~\citep{2026arXiv261203167H}, which also excludes the non-single-star, source-environment and crowded-field solutions, for which the flag is not set. It requires a reliable $G$ magnitude, RUWE~$<1.2$, deliberately looser than the final selection, and a parallax signal-to-noise ratio above 5 with a margin of 0.1~mas, so that the exact cut below can be made with any parallax zero point, and it returns $273\,171\,344$ stars. The random sample used to model the parallax selection (Sect.~\ref{sec:errmodel}) comes from the same table with the same conditions except the parallax cut, in 12 random\_index windows with $1.2\times10^7$ stars, and every cut below that involves neither the parallax nor the radial velocity is applied to it as well.

The fitted sample is defined by the following cuts, and Table~\ref{tab:sample} gives the number of stars after each of them.
\begin{itemize}
\item \textit{Parallax.} Each parallax is corrected for the tentative parallax bias of DR4, $\plx_{\rm c}=\plx-Z$ with $Z=$~\texttt{tentative\_parallax\_bias}~\citep{Lindegren2026}, and we require $\plx_{\rm c}/\sigma_\plx>5$, while a residual offset $\Delta\plx$ is fitted on the model side.
\item \textit{Single-star astrometry.} RUWE~$<1.15$, which for the $\approx700$ along-scan observations of a DR4 source corresponds to \texttt{astrometric\_gof\_al}~$\lesssim5.5$~\citep{2026arXiv261203167H}.
\item \textit{Duplicated sources (A1).} \texttt{duplicated\_source}~$=0$.
\item \textit{Close pairs and blends (A2, A3).} \texttt{ipd\_frac\_multi\_peak}~$\le2$ and \texttt{ipd\_frac\_odd\_win}~$\le5$, that is, no more than 2\% of the transits with a double-peaked image and 5\% with truncated or conflicting windows, since close pairs are the main cause of spurious parallaxes~\citep{2026arXiv261202792F}.
\item \textit{Poor astrometric fits (A4).} \texttt{astrometric\_gof\_al}~$\le3$, a stricter version of the RUWE cut.
\item \textit{Faint stars in crowded fields (A5).} All stars with $18\le G<20$ within $|l|<30\degr$, $|b|<10\degr$ are removed. In this region, the fraction of stars with $\plx_{\rm c}/\sigma_\plx<-5$ relative to those with $\plx_{\rm c}/\sigma_\plx>5$, a measure of the spurious solutions among the selected ones, is 2.1\% at $18\le G<20$ and 24\% at $G\ge20$, against 8\% at $G\ge20$ elsewhere in the plane and below 0.1\% at $G<18$ everywhere. The cut depends only on position and magnitude, so it is part of the selection that the model reproduces.
\item \textit{Radial velocities.} A star keeps its radial velocity if $\sigma_{v_{\rm los}}<20$~\kms, if $G_{\rm RVS}^{\rm ext}\le15$ (R1; the faint radial velocities have errors of $\approx10$~\kms\ and an outlier fraction of at least 5\%~\citep{2026arXiv261205093S}), and if it is not variable in velocity (R2; not all of \texttt{rv\_nb\_transits}~$\ge10$, \texttt{rv\_chisq\_pvalue}~$<0.01$ and \texttt{rv\_renormalised\_gof}~$>4$), and stars that fail these cuts stay in the sample without a radial velocity.
\item \textit{Distance range.} $0.1087\le\plx_{\rm c}<8$~mas, the range of the parallax shells (Sect.~\ref{sec:histograms}).
\end{itemize}

\begin{table}
\caption{Number of stars after each selection step.}
\label{tab:sample}
\centering
\small
\begin{tabular}{lrr}
\hline\hline
Step & All stars & With RV \\
\hline
Query (catalogue rows) & 273\,171\,344 & \\
$\plx_{\rm c}/\sigma_\plx>5$, RUWE~$<1.15$, reliable $G$ & 241\,754\,554 & 61\,084\,548 \\
A1 duplicated source & 241\,005\,139 & \\
A2 multi-peak images & 234\,592\,580 & \\
A3 odd windows & 232\,520\,296 & \\
A4 \texttt{astrometric\_gof\_al}~$\le3$ & 224\,434\,668 & \\
A5 faint stars in crowded fields & 218\,716\,881 & 57\,189\,462 \\
R1 $G_{\rm RVS}^{\rm ext}\le15$ & & 49\,231\,863 \\
R2 no RV variability & & 48\,913\,288 \\
$0.1087\le\plx_{\rm c}<8$~mas (fitted) & \textbf{217\,919\,909} & \textbf{48\,313\,274} \\
\hline
\end{tabular}
\tablefoot{The radial-velocity column counts the stars with $\sigma_{v_{\rm los}}<20$~\kms. Without radial velocity: 169\,606\,635 stars in the fitted sample. Cuts A1--A5 are also applied to the random sample used for the parallax selection.}
\end{table}

\section{Additional figures}\label{sec:app_ab}
\begin{figure*}[t]
\centering
\includegraphics[width=\textwidth]{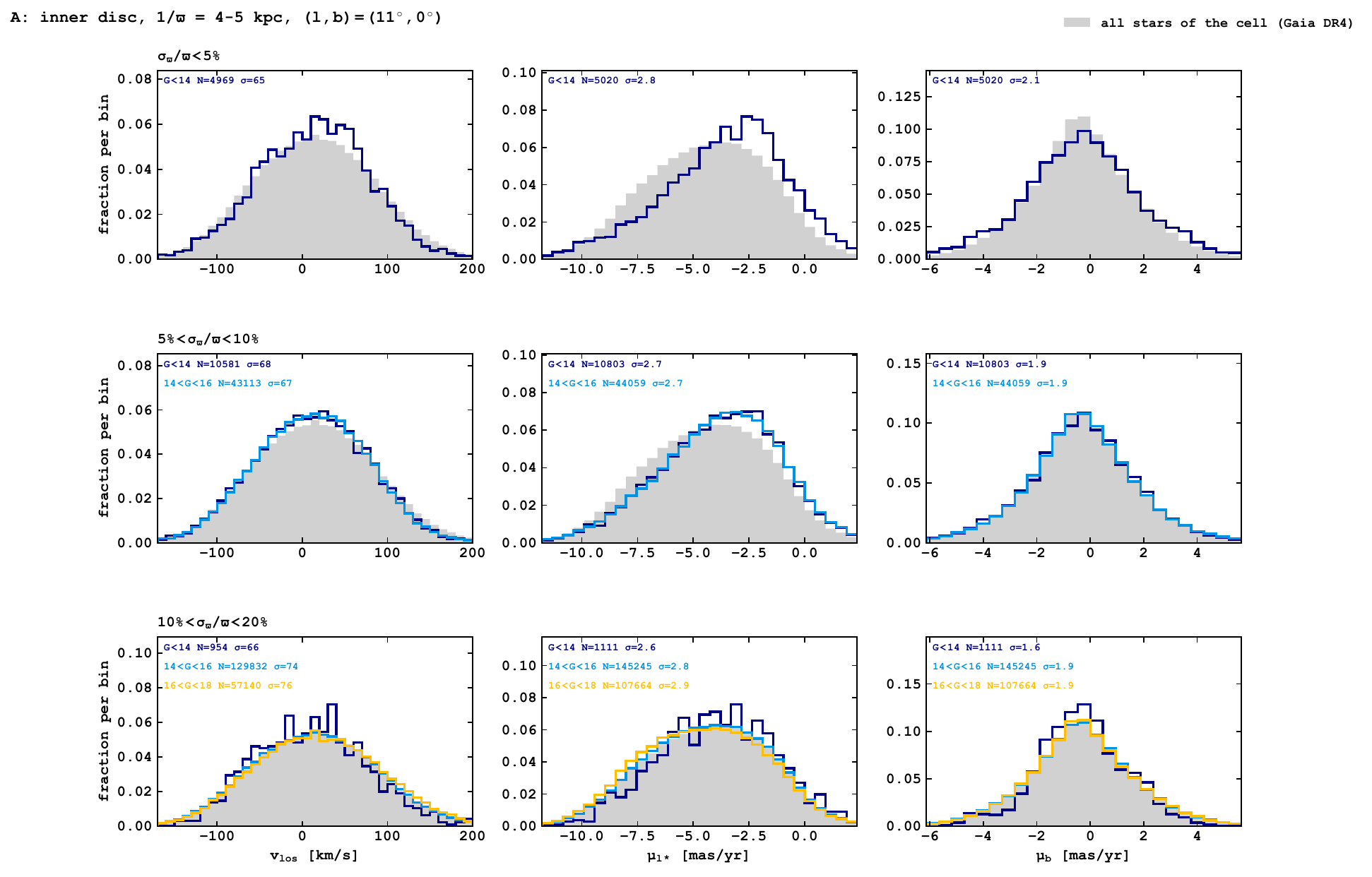}
\includegraphics[width=\textwidth]{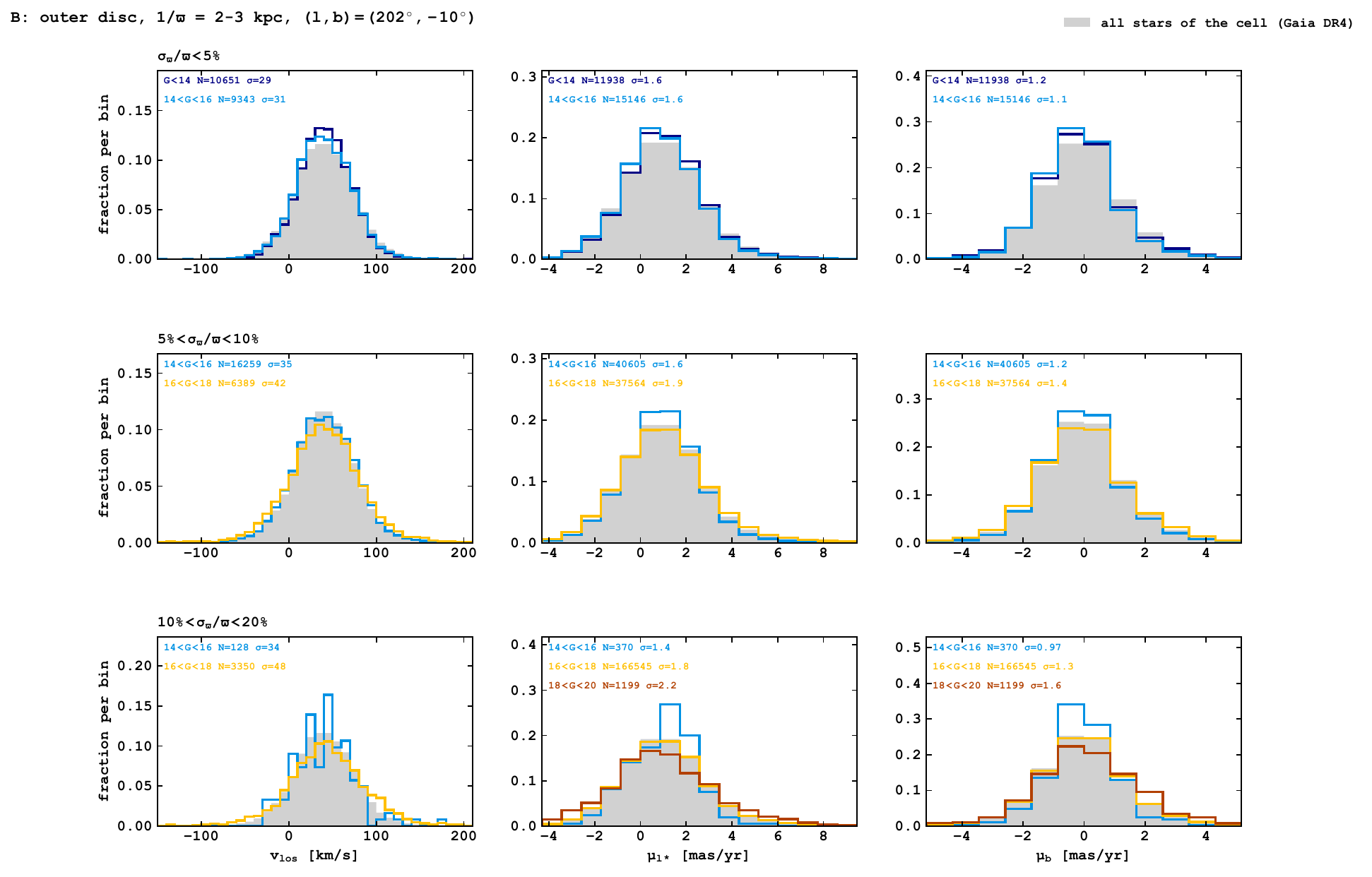}
\caption{Same as in Fig.~\ref{fig:plxcutABC} but for other cells.}
\label{fig:plxcutABC_appendix}
\end{figure*}

Figure~\ref{fig:plxcutABC_appendix} repeats the test of Sect.~\ref{sec:magkin} for the cells A and B of Fig.~\ref{fig:vdist}. In cell A, the flavours that share a range of fractional parallax error agree within about 4\% in all three velocity components, as in cell C, while in cell B the flavour $16<G<18$ is 15--20\% broader than $14<G<16$ in the range 5--10\%, which reflects a dependence of the kinematics on parallax uncertainty, artificially mixing populations at different true distances~(see Sect.~\ref{sec:errmodel} for details).

\section{Comparison of solutions}
Table~\ref{tab:params} lists the 16 fitted parameters and the derived quantities of the slow and the fast solution, each with its reported value, the mean of the \res{slow}{model}{nbest} and \res{fast}{model}{nbest} models within $\res{all}{near}{mult}\,\tau$ of the best model of each regional search, and its 68\% interval from the empirical profile (Sect.~\ref{sec:params}). Table~\ref{tab:literature} compares the reported values with published estimates, as discussed in Sect.~\ref{sec:literature}. 

\begin{table*}
\caption{Parameters of the two solutions.}
\label{tab:params}
\centering
\begin{tabular}{l r c r c}
\hline\hline
 & \multicolumn{2}{c}{Slow solution} & \multicolumn{2}{c}{Fast solution} \\
Parameter & value & 68\% & value & 68\% \\
\hline
\csname @@input\endcsname figs/tab_params_dr4.tex 
\hline
\end{tabular}
\tablefoot{Value: the mean of the models within $\res{all}{near}{mult}\,\tau$ of the best low-resolution model of each regional search (\res{slow}{model}{nbest} and \res{fast}{model}{nbest} models). 68\%: the interval where the profile of the quantity lies within $\tau/2$ of its minimum (Sect.~\ref{sec:params}). Above the line: the 16 fitted parameters; below it: derived quantities. $f_{\rm thick}$ is the thick-disc share of the stellar surface density at $R_{\rm ref}=8.2$~kpc, $M_{\rm thick}/(M_{\rm thin}+M_{\rm thick})$ the share of the total disc mass. $\Sigma_{1.1}=K_z(1.1~{\rm kpc})/2\pi G$; $v_c$ at $R_{\rm ref}$ in the axisymmetric part of the potential.}
\end{table*}

\begin{table*}
\caption{Parameters of the two solutions and published values}
\label{tab:literature}
\centering
\small
\begin{tabular}{l r r >{\raggedright\arraybackslash}p{9.5cm}}
\hline\hline
Quantity & Slow solution & Fast solution & Published \\
\hline
\csname @@input\endcsname figs/tab_literature_dr4.tex 
\hline
\end{tabular}
\tablefoot{The reported values of each solution (Table~\ref{tab:params}); the ranges are in Table~\ref{tab:params}. Derived quantities at $R_{\rm ref}=8.2$~kpc in the axisymmetric part of the potential. References: P17, \citet{2017MNRAS.465.1621P}; S19, \citet{2019MNRAS.488.4552S}; B19, \citet{2019MNRAS.490.4740B}; CG22, \citet{2022MNRAS.512.2171C}; Z24, \citet{2024MNRAS.533.3395Z}; BG16, \citet{2016ARA&A..54..529B}; W15, \citet{2015MNRAS.450.4050W}; G19, \citet{2019A&A...625L..10G}; G21, \citet{2021A&A...647A..59G}; S10, \citet{2010MNRAS.403.1829S}; BR13, \citet{2013ApJ...779..115B}; MK15, \citet{2015ApJ...814...13M}; R19, \citet{2019ApJ...885..131R}; E19, \citet{2019ApJ...871..120E}; HF00, \citet{2000MNRAS.313..209H}; KG91, \citet{1991ApJ...367L...9K}; PH19, \citet{2019A&A...621A..56P}; W19, \citet{2019ApJ...873..118W}; D19, \citet{2019MNRAS.485.3514D}; J08, \citet{2008ApJ...673..864J}; E22, \citet{2022MNRAS.511.3863E}.}
\end{table*}

\section{Rotation curve}
\begin{figure*}
\centering
\includegraphics[width=\textwidth]{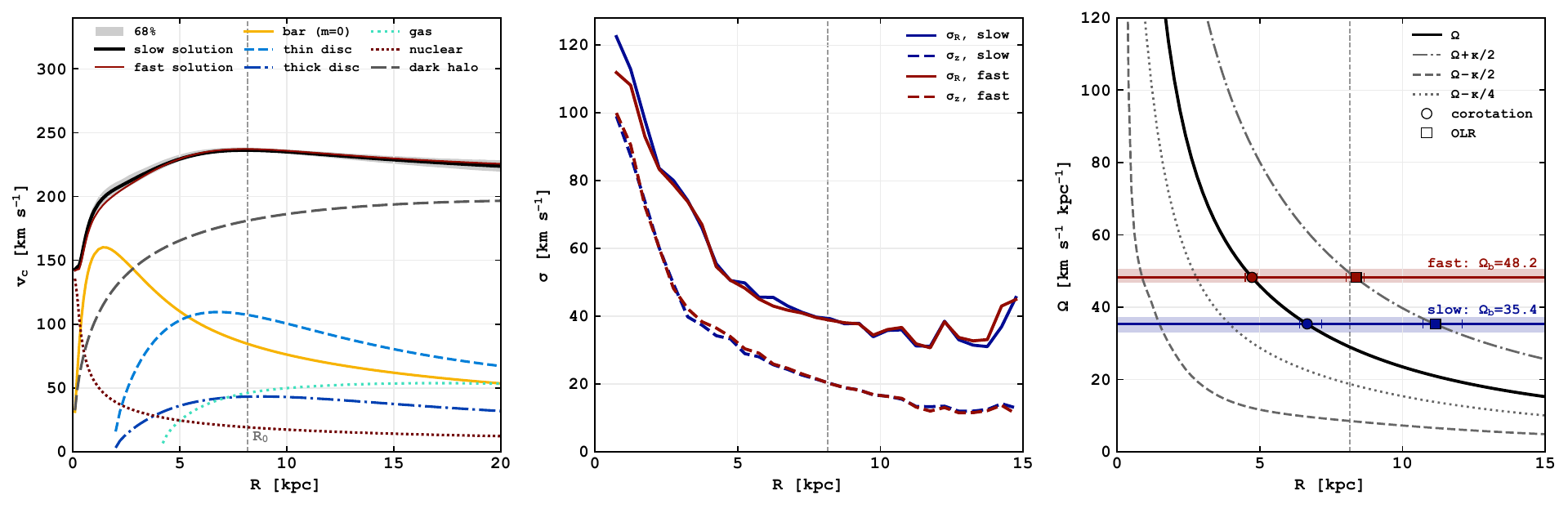}
\caption{Rotation curve, velocity dispersions and bar resonances of the two solutions. Left: the circular velocity in the plane of the axisymmetric part of the potential of the slow solution (black line, $\sqrt{\langle v_c^2\rangle}$ of the models within $\res{all}{near}{mult}\,\tau$ of its best model), its 68\% profile interval at each radius (grey band, Sect.~\ref{sec:params}) and the contributions of the bar (all bar components, azimuthally averaged), the thin and thick stellar discs, the gas, the nuclear components (central black hole, nuclear star cluster and nuclear stellar disc) and the dark halo, with the total of the fast solution as a thin red line. Middle: the radial (solid) and vertical (dashed) velocity dispersions at $|z|<0.5$~kpc of the best models of the slow (blue) and fast (red) solutions. Right: the angular frequencies $\Omega$, $\Omega\pm\kappa/2$ and $\Omega-\kappa/4$ of the slow solution, the pattern speeds of the two solutions (horizontal lines, with their 68\% intervals shaded) and their corotation (circles) and outer Lindblad resonance (squares) with 68\% intervals (Tables~\ref{tab:params} and \ref{tab:literature}). 
}
\label{fig:vcirc}
\end{figure*}

Figure~\ref{fig:vcirc} shows the circular velocity of the axisymmetric part of the potential, the velocity dispersions and the orbital frequencies of the two solutions. Their rotation curves differ by less than 2~\kms\ beyond 4~kpc, stay within 232--237~\kms\ between 6 and 12~kpc and decline to 224--226~\kms\ at 20~kpc, and the dark halo dominates $v_c^2$ beyond 4--6~kpc and provides 55--59\% of it at $R_{\rm ref}$. Because the standard library contains few cold orbits with guiding radii beyond about 14~kpc, the dispersions of its models rise spuriously in the outer disc. The dispersions shown here therefore come from the best model of each solution refitted in the high-resolution library of Appendix~\ref{app:hd}.

\section{Library resolution}\label{app:hd}
\begin{figure}
    \centering
    \includegraphics[width=\linewidth]{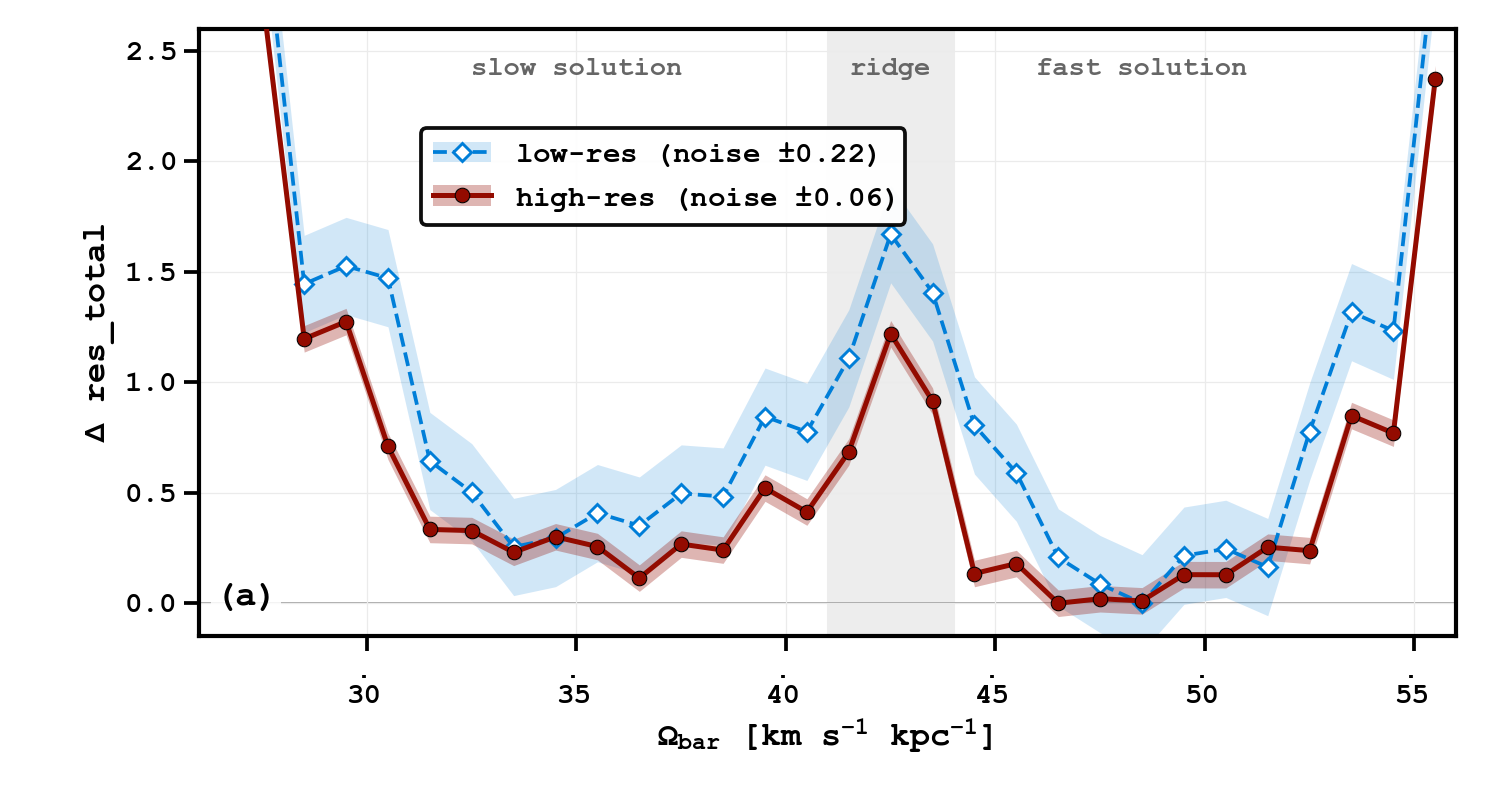}
    \caption{Fit quality against the bar pattern speed at two library resolutions. In bins of 1~\kmskpc, \restot\ of the best low-resolution model of each bin ($10^4$ orbits with 2001 samples; open diamonds, dashed) and of its high-resolution refit ($2\times10^4$ orbits with 8001 samples; filled circles, solid), each relative to its own minimum.}\label{fig:hdprofile}
\end{figure}

To test whether the resolution of the orbit library affects the profile in pattern speed, we refitted the best low-resolution model of every 1~\kmskpc\ bin of \Omb\ between 26 and 55~\kmskpc, 78 models in all, with a library of $2\times10^4$ orbits sampled at 8001 points each, twice the number of orbits and 4x the samples of the default library (Sect.~\ref{sec:overview}), which lowers the rerun noise of a single model from $\tau=0.225$ to about 0.06. Figure~\ref{fig:hdprofile} shows that the high-resolution profile keeps the shape of the low-resolution one, with a slow floor at $\Omb\approx31$--39~\kmskpc\ and a fast floor that widens down to $\Omb\approx44$~\kmskpc, and that the slow floor lies only 0.11 above the fast one. 

\end{document}